%% file: main.tex
\documentclass{fairmeta}

\usepackage[utf8]{inputenc}
\usepackage[T1]{fontenc}
\usepackage{amsmath,amssymb,amsfonts}
\usepackage{url}
\usepackage{xurl}
\usepackage{array}
\usepackage{rotating}
\usepackage{tikz}
\usetikzlibrary{arrows.meta,positioning,calc,patterns,shapes.geometric}

\setcitestyle{numbers,square,comma,sort&compress}

\newcommand{\winkingface}{%
  \raisebox{-0.18ex}{%
    \begin{tikzpicture}[x=0.42em,y=0.42em,line width=0.05em,line cap=round]
      \draw (0,0) circle (1);
      \fill (-0.37,0.32) circle (0.115);
      \draw (0.18,0.34) -- (0.56,0.34);
      \draw (-0.47,-0.26) .. controls (0,-0.74) .. (0.47,-0.26);
    \end{tikzpicture}%
  }%
}

\begin{document}

\title{How Software Will Get So Reliable With Proof}

\author[1,\dagger]{Mark Harman}
\author[1]{Sacha-\'Elie Ayoun}
\author[1]{Maya Bechler-Speicher}
\author[1]{Pascal Kesseli}
\author[1]{\'Akos Hajdu}
\author[1]{David Pichardie}
\author[1]{Azalea Raad}
\author[1]{Robert Rusch}
\author[1]{Opale Sj\"ostedt}
\author[1]{Martin Trojer}
\author[1]{Zheng Zhao}
\author[1]{Peter O'Hearn}

\affiliation[1]{FAIR at Meta}
\contribution[\dagger]{Mark Harman is the main author and corresponding author. All other authors made equal contributions.}


\abstract{%
This paper shows how prevalent program proof and testing complement one another to dramatically enhance software.
Our theoretical foundations are
couched in the terminology of soundness and completeness, with direct counterparts in bug detection precision and recall.
Prevalent proof also opens exciting new opportunities for software engineering.
We give initial results for genetic improvement, deep parameter optimisation and slicing to illustrate the transformative effects of formal proof on these software engineering techniques. 
Specifically, for the FastLZ compression utility, we were able to construct a proved space of 584 billion parameter settings using provable deep parameter optimisation,
within which we obtained proved settings that yield 4.2\% additional compression. 
Proof-preserving pre-post conditioned slicing deleted 39\% of the code, all of which turned out to be semantically bound to performance characteristics rather than functionality.
However, despite the considerable power of formal proof,
we also show how testing is needed more than ever to overcome its remaining limitations.
We highlight four semantic gaps that proof cannot reach but testing can.
As a consequence, bugs may remain in production despite the presence of a certified formal proof, 
thereby necessitating further testing.
We conclude with open problems for the research community setting out the exciting new research agenda of 
verification and testing for this rapidly emerging era of prevalent proof.
}

\date{\today}
\correspondence{Mark Harman}
\metadata[Keynote]{Written to accompany the keynote given by Mark Harman at the
49th International Conference on Software Engineering (ICSE 2027), Dublin.
The title is an homage to Tony Hoare's keynote ``How did software get so reliable
without proof?'', delivered at ICSE 1996 and FME 1996~\cite{hoare:icse96,hoare:how},
31 years earlier.}
\metadata[Keywords]{agentic AI, automated testing, verification, software engineering, genetic improvement, deep parameter optimisation, program, slicing.}

\maketitle

\input{sections/introduction}
\input{sections/testing-radicalised}

\input{sections/proof-radicalised}
\input{sections/testing-and-proof}

\input{sections/open-problems}

\input{sections/related-work}
\input{sections/initial-proof-of-concept-results}

\input{sections/conclusion}



\bibliographystyle{assets/plainnat}
\bibliography{slice}

\end{document}

%% file: sections/introduction.tex
\section{Introduction}
\label{sec:introduction}


The central thesis of this paper is that software engineering is about to undergo a significant transformation due to the prevalence of program proofs.
We investigate in detail the interplay between software testing and verification.
We believe this is a highly exciting and opportune time for software engineering, machine learning and programming languages research communities.
In this paper we seek to lay out open problems and challenges for this brave new world that has such ``prevalent proofs'' in it.

For many decades, progress in automated program verification has been slow. 
Slow progress seemed endemic 
due to the huge uphill task of formalizing proofs of important theorems about programs, and mechanically checking that they hold.
For many decades, early pessimism~\cite{demillo:social} was apparently being borne out by practice: proofs took gargantuan effort (with concomitant costs), 
made formal proof claims considerably longer than the code about which they were concerned, and typically yielded the answer `unverified', due to the prevalence of bugs in production code.
There were a few notable exceptions, for example 
the seL4 microkernel~\cite{klein2009sel4}, 
the FSCQ file system~\cite{chen2015fscq}, 
the CertiKOS concurrent kernel~\cite{gu2016certikos}, 
and, of course, CompCert~\cite{leroy2009formal}. 

\newpage
However,  the prevailing view in the software engineering  community was that considerably more research and development was required before formal proof would hit mainstream software engineering practice, if, indeed, it ever {\em could}.
Fortunately, all of these hitherto reasonable pessimistic assumptions have been challenged 
by the advent of large language models and the concurrent maturing of real world proof checking technologies.
Existing systems are suddenly more amenable to formal proofs.

Specifically, long formalizations pose no challenge to language models.
This means we can direct agents to use language models to generate long proofs, in formal languages, such as Lean.
Once we have a proposed proof generated by a language model/agent 
we can automatically check this using a trusted checker, such as the Lean kernel.
Finally, agents can use automated testing and counterexample generation (from formal proof checkers), to incrementally weed out bugs, until a formal statement of correctness becomes provable.

As a result, many difficult and time-consuming proof obligations for non-trivial real world systems have recently been discharged with relatively low cost and ease.
For example, 
on bit-manipulation-heavy Rust code~\cite{kakishita2026verifying},
using Verus~\cite{leblanc2025power,chen2025atmosphere},
and using Lean
~\cite{cutler2024cedar}.
Lean has also been advocated as a formal testing\footnote{In practicing software engineering circles, the term `verification' has often been used to mean `testing'. 
In this paper we want to draw a sharp distinction between the two, 
since they are very different, as we see in Section~\ref{sec:PandT}.}~technique
~\cite{cherny2026sdklean}.

The upsurge in activity and success clearly suggests that many previously-thought-challenging program verification goals already reside within our grasp, while  many others lie only just beyond our current reach.
We therefore find ourselves standing at a rare and important inflection point in the development of the Software Engineering discipline.
We can expect formal proof to play a much more significant role. 
This new role for proof will have far-reaching implications for the research community.

As practicing software engineers, the authors can attest to the tremendous industrial practitioner buzz of  activity surrounding proof checkers and the opportunities they bring when  combined with language models.
We do not want the software engineering research community to miss 
the enormous opportunity before it.

Clearly, in order to be able to make proof prevalent, we first will have  to clear out all of the existing bugs.
Therefore, in the journey towards prevalent proof, we can expect a tsunami of bugs to be discovered and fixed.
We already see the early signs of the coming global fix-a-thon:
attempts to formalize proof have recently been reported to be a very effective way of uncovering bugs~\cite{klein2009sel4,bornholt:s3-shardstore}.
Essentially, the proof process will uncover all of those bugs that have hitherto evaded unit testing.
Given the increasing security implications of rapid advances in AI~\cite{ncsc:ai-cyber-threat-2027,gtig:agentic-threat-2026,fang:llm-one-day-exploits}, this `big bug bash' cannot come too soon.

The recent accelerated pace of change has been daunting, both for researchers and practitioners, primarily driven by the rapid and dramatic impact of agentic software development. 
We want to acknowledge the stress that this has placed on software engineers over the past four years. 
In Section~\ref{sec:testing-radicalised}, we report on the way that this rapid transformation has already challenged and disrupted our own 
approaches to software engineering. 
We focus on the way it forced us to change our approach,  long-held underpinning assumptions and  philosophy regarding  automated software testing.

Specifically, at Meta, we have been moving from `hardening' test generation to `catching' test generation~\cite{mhpohss:harden}.
This shift has been undeniably disruptive.
It required us to rethink testing from the ground up.
We had to re-develop much of the test infrastructure to accommodate the new styles of automated test generation.
However, the transformation has come with significant additional benefits.
For example, the reformulation ameliorates many previously long-standing problems, such as the Equivalent Mutant Problem~\cite{yjmh:analysis} and the Oracle Problem~\cite{ebetal:oracle} as well as more recent concerns over perceived `AI slop'~\cite{baltes:ai-slop-developers,baltes:ai-slop-commons,afroz:ai-ddos-oss,miklian:thats-ai-slop}.

The increasingly widespread use of formal verification will likely occasion a further transformation of software testing that will prove to be at least as disruptive, but even more beneficial.
We believe that increasing the uptake of formal proof and counter example generation will 
change the role of software testing. The uptake of practical proof will open up many more opportunities for testing and verification to work together.
In this paper we explore and codify the ways in which testing and verification work together. 
This has been a long-cherished goal~\cite{rmhetal:fortest-survey,Gaudel:testing,mhetal:facs-special-fortest},
but needs rethinking for a world of prevalent proof. 
In such a world, a natural question is: \\

\begin{quote}
    ``{\it What is the remaining role for Software Testing?}''
\end{quote}

\mbox{}\\
We believe software testing has an even brighter future ahead of it than its past.
In the past, the community has been forced to over rely on software testing as a stopgap for an unsatisfactory situation: We were able to prove little more than relatively few, relatively small systems with comparatively enormous effort.
The advent of prevalent proof will have a natural and beneficial focusing effect on software testing practice and research. 
We will be able to more clearly articulate the strengths of testing, 
now that it will no longer be needed as an attempt to cover (inherently inadequately), the {\em entire} `bug attack surface'. 

In particular, testing techniques will need to be developed that focus specifically on those aspects of the overall software `assuredness statement' that {\em no} proof can address. 
Testing can tackle the inherent gaps that proof cannot reach such as model, fidelity, specification, and intention gaps. Where any of these gaps remain, there can be bugs despite formal proof.
In the paper, we define and analyze these gaps showing how testing, in general, and mutation testing in particular, have an important role to play that is entirely complementary to program proving.
We also show that temporal gaps can emerge over time leading to new model, fidelity, specification and intention gaps, needing continual vigilance and testing.
We conclude with a set of problems and challenges for the software engineering research community, highlighting how existing work, and research areas naturally lend themselves to these challenges.

\noindent
The primary contributions of this paper are as follows:

\noindent
{\bf 1. A combined theory of testing and verification:}
We introduce a theory in which testing and verification are combined, clarifying which
failures each can find and which each can exclude (Section~\ref{sec:testing-and-proof}).
The theory allows us to connect precision and recall with soundness and completeness.
We use the theory to clarify exactly the class of bugs that can be excluded by proof 
and to highlight four gaps, and one mechanism by which they open over time.
These are gaps that allow bugs in production, even when a proof is certified.

\noindent
{\bf 2. Open problems for the research community:}
We set out problems and challenges for the software engineering research community (Section~\ref{sec:open-problems}).

\noindent
{\bf 3. Initial proof-of-concept results:}
We report FastLZ evidence for proof-preserving genetic improvement and deep parameter optimisation inside a proved space (Section~\ref{sec:initial-proof-of-concept-results}).

%% file: sections/testing-radicalised.tex
\section{How Agentic Development  Has Already Disrupted Testing}
\label{sec:testing-radicalised}

In this section, we describe how the development of language models challenged long-held fundamental assumptions we had about the nature of software testing, and the role of automated software testing.
We also describe how the subsequent development of agentic AI further challenged our revised assumptions.

We first describe the current state of deployment and how this necessitated a pivot from `Hardening' to `Catching'~\cite{becker2026jitcatching,thummala:jittesting-scale}.
We then briefly review the chronology, showing how feedback and reflection challenged our assumptions 
and pushed our automated test generation  deployment in new directions.

\subsection{How Language Models and Agentic AI Challenged Fundamental Assumptions about Automated Test Generation}
\label{sec:pivot}
Our current deployment of automated unit testing is 
based on Just-in-Time Catching Tests (JiTTests) generation~\cite{becker2026jitcatching,meta:jittesting-death,thummala:jittesting-scale}.
However, we arrived at this deployment through a journey that moved from traditional structural coverage (which we call hardening), 
through mutation which targeted particular issues of concern,
and on to JiTTesting.
In particular, there was a {\em crisis} moment that prompted a pivot from hardening-based test generation  
to catching-based test generation in February 2025.
This crisis was only  realized because of the success of automated hardening test generation.

For decades, we (and the broader community~\cite{anand2012automated}), had based unit test generation on the principle that we generate tests that {\em pass} at generation time.
These passing tests land into the code base and protect it against future bugs.
However, it was never possible to do this at sufficient scale to cover {\em all} the important structural properties of interest; every statement, every branch, every data flow path, etc.
Clearly, as we extend further, this coverage goal approaches exhaustive testing, although it can never reach it.
This also applies if we are using covering array generation~\cite{luo:autoccag}.

One might be forgiven for thinking the problem was resource based, given the computational effort required for such extensive testing. 
However, there is a  more fundamental problem which, once stated, becomes obvious.
Because traditional hardening test generation has simply sidestepped the Oracle Problem~\cite{ebetal:oracle}, we do not know that
some future failure of a hardening test genuinely catches a bug; most likely such a failure does not.
We have been able to ``kick this issue into the long grass'' 
for decades because of the poor coverage achieved:

Sometimes, tests fail and catch bugs and we get excited and there is a fix.
A true positive.
Many times, tests fail 
and do not catch bugs.
As a result the tests either get deleted or must themselves be fixed.
These test failures are false positive failures.
False positive  failures simply detect changes that were intended.
We never expected to be able to solve the Oracle Problem.
There was a preponderance of false positives, with only occasional true positives.
At low scales, the occasional true positive (bug catch) was worth the also occasional
(though generally more frequent) irritation of false positive test failures.

However, at increasing scale, the disproportionate number of false positives becomes increasingly burdensome, until it reaches a crisis point.
A simple thought experiment reveals our crisis moment: 

\begin{quote}
{\it
    Imagine you have hardening tests that cover {\em every} feature of a software system that you could possibly care about.
What happens to the next pull request?
}
\end{quote}

Of course, the  answer is that some, perhaps many, tests likely fail; there is a red signal from the continuous integration system on {\em every proposed change to executable code}. 
There is also frustration.
Significant frustration at scale.
Engineers' velocity becomes impeded (not a situation they are likely to tolerate for long). 
After a short while, since this happens with every pull request that changes the behaviour of executable code, 
testing is simply ignored by practicing engineers.
We then find that we have arrived at a situation where we have {\em no} automated testing.

We did not need to reach the actual crisis point. 
The thought experiment was sufficient to see the future outcome.
This was a chastening experience considering that comprehensive automated testing was a goal 
for which we had been striving for so many years.
The limit of monotonically increasing coverage achievement would be gridlock and abandonment; 
a kind of `success failure'.

The problem lay {\em not} so much in the goal of  coverage {\it per se}, 
but in the goal of generating {\em hardening} tests: 
expecting to land a test into the code base now,
in the hope that it could  prove to be a `good' test for {\em all} possible future changes.

Hardening test generation  cannot, by definition,  
`know' what future changes may come:  changes in requirements, even the oracle itself may shift 
(without any code changes), because the real world model shifts.
The crisis loomed because we  were seeking to generate {\em hardening} tests.
This led to our shift from hardening to catching.

In the remainder of the section, we briefly describe this journey with pointers to the literature, explaining what was achieved at each stage, and how each partial achievement 
motivated us to move to the next step.
In this way, the development of technology: first language models, and then agentic AI, 
drove these changes.
Ultimately, we believe that our sometimes painful journey has helped us to push automated test generation into a more durable, practical and future-proof place.
Our `journey'  could best be summed up by Gloria Steinem's famous aphorism (wittily  adapted from The Bible [John 8:32]): 

\begin{quote} 
``{\it The truth will set you free,\\
  but first it will piss you off.}''~\cite{steinem2019truth}
\end{quote}

\subsection{Chronology of Changing Ideas on Automated Unit Test Generation and What Was Learnt at Each Stage}
It was very clear from the November 30th 2022 `ChatGPT moment'~\cite{openai-introducing-chatgpt-2022}, 
that language models were going to have an enormous impact on software engineering, especially, initially on software testing~\cite{alshahwan:software}. 
Early research contributions focused on using the models `out of the box' with considerable success. 
Results were encouraging, even for this simple-minded approach and with relatively immature language models~\cite{mhetal:LLM-survey}. 

Inspired by this potential,  we built a pipeline for test generation called TestGen-LLM~\cite{mhetal:TestGen-LLM}. 
At the time, models were highly prone to hallucination and agentic formulations were in their infancy. 
We built a  test generation workflow as a pipeline involving tool calls to build and run tests and to assess their line coverage, thereby
enabling the overall workflow to have an `assured' outcome~\cite{mhetal:intense24-keynote}. 

The idea was that, through this pipeline, the overall language model calls embedded within the workflow would yield software engineering artefacts that were {\em guaranteed} to improve on the overall system. 
This was achievable in the case of software testing because of the monotonic nature of test coverage. 
That is, we could be sure that any additional test that added coverage was, by construction, not equivalent to any of the original code. 
We could also be sure it was free of hallucination because it built and passed.
We were, therefore, guaranteed to provide {\em some}  added value to the overall test effort.

Of course, line coverage is an especially {\em weak} test adequacy criterion~\cite{mike:icse17}, and  our goal was very humble: merely to ensure no hallucination, and some evidence for software improvement. 
Testing made a natural starting point for code generation because we could automatically assess and thereby {\em assure} these modest guarantees.
The impact of the work was to alleviate some of the burden on software engineers writing tests.
By  2024 standards, this impact was significant, yielding human competitive results~\cite{mhetal:LLM-survey}.
It was one of the first examples of language-model-generated code landing in production at scale in the sector.

Our 2024  report on the TestGen-LLM deployment attracted considerable attention, including an
independent open-source reimplementation
and follow on work~\cite{qodo-testgen-llm-oss-2024}.
The TestGen-LLM approach was deployed throughout the company the following year.
However, only two years later (at the time of writing) the entire approach has become largely obsolete and is being replaced by ``Just in Time Catching'' (JiTTesting).
This is an instance of the rapid pace of the field; a technique that was arguably ahead of its time in 2024 and a `first' for  software engineering,   
had become redundant within a mere two years.

As with other early techniques focussed on LLM-based  code generation~\cite{siddiq_exploring_2023,liu-evaluating-llm-regression-2026,ouedraogo-test-smells-2026,ouedraogo-humanizing-2026}, 
there were concerns about the overall quality of some generated tests, 
but there was a more fundamental problem: coverage-based hardening.

Structural code coverage has always proved to be a seductive software testing criterion.
Because it is easy to measure and monotonically increasing it has been widely adopted~\cite{anand2012automated}.
Nevertheless, structural coverage is also highly gameable. 
Worse, it has very patchy evidence for effectiveness, certainly at coverage levels below full adequacy~\cite{mike:icse17,inozemtseva2014coverage, gopinath2014code,kletal:taicpart09,hutchins:siemens-suite,gligoric:comparing}.
It has been widely known for some time that mutation testing provides much better fault revelation~\cite{mike:icse17}.
However, there were potent challenges to the deployment of mutation testing at scale; the large number of mutants and the equivalent mutant problem, for example.

By 2025, we had shifted emphasis from structural coverage to mutation-based coverage.
Once again, language models were pivotal because they allowed us to overcome these two significant challenges.
Language models enabled  us to generate highly targeted mutants, closely coupled to real faults, and realistic in nature.
This overcomes the `sheer number of mutants' problem by generating smaller numbers of highly targeted mutants. 
We also discovered that the equivalent mutant problem was largely circumvented.
We used the mutants as a means to an end; to generate unit tests. 
Unit tests required only weak mutation, with the consequence that LLM-as-judge could dismiss a surprisingly high proportion of equivalent mutants (which remain unkilled by definition) with precision and recall over 0.9~\cite{foster:mutation}.
Furthermore, because the end goal is a generated test that kills the mutant, the impact of equivalent mutants was only felt as a mild reduction in efficiency; no human engineer ever even had to look at an equivalent mutant.

Mutation adequacy was a considerable improvement on structural coverage.
Unfortunately, there was still a crucial unaddressed problem.
This problem became increasingly stark during development and deployment in 2024 with the parallel development of agentic AI.
Our initial TestGen-LLM deployment took place between October 2023 and July of 2024.

This deployment (and the workflows on which it depended) 
were somewhat `agentic' in the sense that the overall approach sought to give assurances (Assured LLMSE \cite{mhetal:intense24-keynote}).
To do this, TestGen-LLM called tools (using a hand-rolled protocol before the widespread adoption of MCP~\cite{mcp2024spec}).
We were able to augment the approach with mutation testing in October 2024 to July 2025. 
Mutation helped us to generate tests that targeted specific domains of interest (such as privacy conformance).
However, as agentic development became more widespread throughout 2025, it became clear that a fundamental rethink was required.

The scientific literature, and our own practical experience pointed to several obvious trends that were being accelerated through agentic deployment:

\noindent
{\bf 1. Tests Included Anyway:} Agents would typically generate large numbers of hardening unit test cases with the code they generated, making the efficacy and importance of a separate test generation effort questionable.

\noindent
{\bf 2. AI Slop Perceptions:} Concerns were raised about the quality of tests generated, both by targeted workflows and increasingly through agentic deployment. 
Fortunately, we were able to address these head on with the specific additional quality assurance workflows built for test generation. However, even if perceived `slop' {\em could}  be minimized, the general perception was that tests, at least `hardening style',  were best generated along with the code they test, not as a {\em separate} test generation phase, which required further human review.

\noindent
{\bf 3. The Oracle Problem:} It became increasingly evident how our work had essentially `ducked' the Oracle Problem; when a test fails, the natural question is whether the failure reveals a bug or merely a non-buggy change.

The Oracle Problem was the most pressing concern.
We knew that tests could be generated by agents as a matter of course.
Although it became harder to justify a separate workflow specifically targeted at high-quality test generation, we were still increasingly generating more hardening tests.

However, the Oracle Problem was rapidly becoming the most pressing challenge.
For many years, we had implicitly assumed that this was simply one of the unsolvable problems of software engineering; despite seminal early work by leaders in the field, such as Elaine Weyuker~\cite{weyuker:untestable}, 
the prevailing belief was that the Oracle Problem could, at best, be ameliorated,
and generally speaking, simply had to be tolerated~\cite{ebetal:oracle}.

Fortunately, the uptake of agentic deployment also provided a route to tackle the Oracle Problem.
Engineers were increasingly vibing with their agents to generate code, and these vibes were essentially a form of partial specification or Oracle\footnote{Whereas those in the verification community tend to focus on the `Specification', 
those in the testing community tend to focus on the `Oracle', but each community tends to find that they are talking about largely the same thing. 
The `Oracle Problem' for testers is a `Specification Gap Problem' for verifiers. While the Oracle Problem has, hitherto, attracted significantly more attention from the Testing Community than the Specification Gap Problem has from the Verification Community, they are, essentially, the same problem. }.
It became important and also {\em possible} to talk about the {\em intention} of a code change and, thereby, to tackle the Oracle Problem head on.

Of course, this `code intention' information is only available when a code change is submitted, not when the hardening test is generated.
In a world where engineers are vibing their code changes, 
would they want to look at the code of a set of failing test cases?
We realized that switching from hardening to catching solved many of our problems at a stroke:-

\noindent
{\bf 1. Tests Included Anyway:} Agents could continue to generate tests, if the engineer vibing the code changes desired this.
Of course, such tests do not know the intent of the changes they will be testing so there is clearly an unequivocal and important role for a catching approach in {\em addition} to hardening.

\noindent
{\bf 2. AI Slop Perceptions:} There simply is {\em no} `AI slop' concern: Engineers do not need to {\em read} the code of the catching tests. 
Rather, we generate a signal to the engineers expressed in technical terms, couched in the language of their own code change. 
That generated signal explains  what (likely unexpected)  change occurred between  master and pull request in a single paragraph.  
As a result, it takes mere seconds for an agent (human or machine) to dismiss a  false positive. 
Furthermore, with the intention in hand, automation can dramatically reduce such false positive rates~\cite{becker2026jitcatching}.
There surely can be no better arbiter of test `quality' than the answer to the question: ``Does the test catch a real bug?''

\noindent
{\bf 3. The Oracle Problem:} The Oracle Problem seems inherently unsolvable when attempted at hardening time.
At catching time it becomes simply a case of correctly elucidating intent. 
An automated test generation technology merely needs to compute the difference between the stated intent and actual code behaviour, a much more tractable problem.

We also considered deploying false positive detection technology as a sequel to hardening tests, but 
 it was more efficient  to switch from hardening to catching.
The switch allowed us to gather immediate information on whether we could tackle the Oracle Problem.
It reduced false positives to an acceptable level.
It gave engineers realistic signal from test cases.
The positive outcome for that research agenda suggests that any deployment of hardening test generation should be accompanied by the twin development of false positive detection technology.

That is, there is nothing {\em inherently wrong} with hardening tests: 
Provided that there is a subsequent technology to process test failures, we do not encounter the problems we witness with traditional hardening deployment.
Subsequent false positive filtration will ensure hardening gives the engineer signal in the same way that our `catching' test generation does.
Catching simply adds to this, the fact that the tests were {\em specifically} generated for the engineer's code change, not possibly several months or years previously based on a much older world view.

The remaining work for the JiTTesting agenda~\cite{becker2026jitcatching} 
lies in pushing it further left, from pull request submission time to code generation time.
In this way, it becomes an instance of an actor-critic framework~\cite{konda2003actor}, 
in which code generation and test generation operate as a competitive co-evolutionary process.

Once the testing process is tightly bound to agentic code generation, the false positive problem becomes even less pernicious; human engineers' time is never wasted considering false positives, only machine time.
That type of feedback loop provides excellent data for subsequent model training, which can further improve the overall process.

By computing the directly expressed intention we also clarify what might be missing from this intention.
Both agents and humans can suffer from lack of full context.
For example, consider tightly regulated environments, or complex distributed systems.
In these environments, the engineer may still lack full context to understand the implications of their changes and the constraints under which they must operate.
The gap between what the stated intention {\em is} and what it {\em should} be, is the gap between verification and validation. 
Some of the oldest questions in Software Testing~\cite{myers:testing}, thereby remain as open challenges:

 \begin{quote}
      {\it Verification asks `Are we building the system right?' (according to our specification/intention).\\ 
      Validation asks  `Are we building the right system?'\\
      (Is our specification/intention itself fit for purpose?).}
 \end{quote}

We make these observations more concrete in the next section 
where we formalize and investigate the gaps in specification and intention 
that allow bugs despite certified formal proof.

\subsubsection{What We Learnt at Each Step}

TestGen-LLM~\cite{mhetal:TestGen-LLM} introduced the first example of Assured LLM-based Software Engineering (Assured LLMSE) \cite{mhetal:intense24-keynote}. 
We believe  it was the first to report that LLM-generated code had  landed in large scale industrial production systems with {\em guaranteed assurances} for improvement over the existing code base.
However, it showed the degree of hallucination prevalent at the time.
In its evaluation on Reels and Stories products for Instagram

\noindent
{\bf 1.} Only 75\% of TestGen-LLM  test cases generated  built correctly.

\noindent
{\bf 2.} Only 57\% passed reliably.

\noindent
{\bf 3.} Only 25\% increased coverage. 

When deployed as a tool for coverage improvement, only 10\% of all classes to which  it was applied witnessed a coverage improvement and only 73\% of these  improvements were accepted by developers, and landed in production.
At the time, this was a considerable success. 
However, two years later, almost {\em all} generated tests build and pass reliably and also increase coverage.  
These generated tests are routinely accepted by engineers as part of overall code development by agentic software engineering systems.

With the subsequent introduction of
ACH~\cite{foster:mutation}, we showed that we can use mutation testing to harden 
code against {\em specific} concerns. 
We found that, even when its tests do not directly tackle the specific concern of interest, 
engineers found them useful for their other benefits.
Specifically, we reported that when ACH (Automated Compliance Hardening) was applied to 7 different Meta products it

\noindent
{\bf 1.} Tackled  10,795 classes under test.

\noindent
{\bf 2.} Generated 4,660 candidate mutants (simulated privacy faults) that it `believed' to be potentially killable

\noindent
{\bf 3.} Generated  571 mutant-killing unit tests.

\noindent
{\bf 4.} Of these 571 tests, 277 would have been discarded had we chosen to focus solely on the line coverage test adequacy criterion.

This last finding demonstrated the importance of mutation testing over line coverage.
While this finding had previously been reported empirically for open source~\cite{mike:icse17}, 
the ACH paper was the first time it had been used in a widespread industrial deployment of mutation based test generation.

We found that engineers accepted 73\% of the generated tests, 
but  with only 36\% deemed relevant to the issue of concern, which was privacy in this case.
Perhaps most importantly of all we found that the widely-studied equivalent mutant problem~\cite{off_pan96,tian2024large,madeyski2013overcoming,rhmhsd:mutation}
was largely overcome:
No engineer ever had to see an equivalent mutant.
Furthermore, we were able to achieve
equivalent mutant detection precision  and recall of 0.95 and  0.96 respectively, 
by combining an LLM-as-judge with simple pre-processing.

In 2025/2026 we moved from hardening to (just in time) catching (aka `Catching JiTTests').
Our deployment of Catching JiTTests has since been reported in full~\cite{becker2026jitcatching},
together with two accompanying industrial reports~\cite{meta:jittesting-death,thummala:jittesting-scale}.
Because such tests are meant to fail, the central engineering problem is not test generation (which has now become almost trivial) 
but {\em false positive} suppression. 
This is addressed by an ensemble of rule-based and
LLM-based assessors, followed by human review at the aggregate level.

Analysing 22,126 generated tests, the code-change-aware methods improved candidate catch
generation by a factor of 4 over hardening tests, and by a factor of 20 over
coincidentally failing tests, while the assessors reduced human review load by
70\%~\cite{becker2026jitcatching}.
In deployment, 589 engineers at Meta, 64\% of those contacted, 
engaged with the resulting
reported bugs, which they assessed as genuinely actionable at a true positive rate of
60\%~\cite{thummala:jittesting-scale}.
In the first half of 2026 the approach played a key role in catching 74 serious privacy SEVs at the diff stage, before
the code landed, lowering the overall occurrence of privacy SEVs\footnote{A SEV (from `severity', as in SEV1, SEV2, \ldots) is a production incident that is deemed sufficiently severe to require a follow-up review process~\cite{pagerduty:severity-levels,atlassian:severity-levels}.
Managing such incidents in large online services is itself an active research area~\cite{lou:incident-analytics,chen:intelligent-incident}.
Thus preventing the kind of bugs that lead to SEVs has a far greater impact than preventing bugs more generally.} by 20\% over that
period~\cite{thummala:jittesting-scale}.

These results demonstrated that
Catching JiTTests can be computed at scale, and when they are combined with targeting on risky changes, 
they proved to be a very effective way of preventing serious bugs from landing into production.
The results  also demonstrated the capability and suitability of this approach for a world in which code is 
largely generated through agentic software engineering.

\subsection{Wider Uptake of the ACH Approach}
\label{sec:wider-uptake-ach}
The ACH approach, and the catching work that
followed it, have already been taken up by several other projects and organisations beyond Meta.
Specifically, we have found ten publicly available tools, workflows and/or evaluations
that explicitly credit ACH, {\em Harden and Catch}, or Just-in-Time Catching Test
Generation, with different developers finding different parts of the work useful.

BMAT states that the mutation-testing pillar of its quality evaluation,
for a showcase covering 22 projects and 2,960,173 lines, is ``inspired by Meta's ACH''~\cite{bmat:showcase-ach}.
The LiteLLM mutation-testing workflow was described by its creators as being ``modeled on Meta's ACH prompt template''~\cite{scriptorium:litellm-ach}.
The `Ordeal' Python package brings in Meta's ACH for mutation validation as part of a Python chaos-testing toolkit~\cite{teilomillet:ordeal},
while OpenCode Swarm cited ACH in the issue proposing the opt-in mutation-testing checker~\cite{zaxbyhub:opencode-swarm-mutation}.

Our work on catching has been taken up in the Vitest implementation~\cite{martin:catching-jit-vitest},
in a Ruby tool whose method ``follows Meta's catching JiT tests''~\cite{meganemura:jitcatch-ruby},
in JiTCatch, the creators of which say it was ``modelled on Becker et al.''~\cite{waqar:jitcatch},
and in the tool `Socratic', which was also ``inspired by two complementary research directions'', including {\em Harden and Catch} and the Meta catching paper~\cite{shogo1222:socratic},

FlowAI says it ``adapts Meta's Intent-Aware JiTTests pipeline'' into its review process~\cite{korchasa:flowai},
while {\tt jittest} says that its ``name and challenge derive from this work''~\cite{jittest:verifier}.

We are delighted that the work has already proved inspirational to many other developers, projects and teams, and we hope to see further development of these ideas.
The shift from hardening to catching is a profound one and does require significant rethinking and redesign of test infrastructure.
Therefore,  it is encouraging that so many organisations and individuals have already undertaken that significant step.
We look forward to reading about and learning from more of these practical deployments and developments, as well as from uptake and further research in the scientific literature.
We believe our initial results merely scratch the surface and will be excited to see what comes next, in terms of both research and practice.

%% file: sections/proof-radicalised.tex



%% file: sections/testing-and-proof.tex
\section{Testing and Verification; Better Together}
\label{sec:testing-and-proof}
\label{sec:PandT}

Over the next few years, verification will  become widespread. 
Proof construction and checking are both suddenly relatively easy compared to the previous 40+ years.
What will be the implications of such prevalent proof for software engineers, and software engineering research?
What would be the remaining role of software testing in such a world of prevalent proof?

In this section, we outline an optimistic view of the future of software engineering, in which proofs are prevalent, and in which testing plays an even more important role.
Specifically, most effort for practicing software engineers, and also the research community has implicitly tackled the world in which proof was {\em not} prevalent, nor believed likely to be prevalent in our lifetime.
Testing had to cover the enormous `attack surface' of potential software bugs.
Much of the research, either explicitly or implicitly, focused on trying to cover this enormous attack surface.

Prevalent proof will lead to significant intellectual development of the latent potential for interplay between testing and verification.
We hope that this will lead to greater collaboration between the two techniques and the communities that have developed them.
In this section, we explore these relationships and new opportunities for research on software testing, as a complementary equal partner of software verification.
We show how prevalent proof creates the need for this partnership.

There has been some traditional animosity between communities focused on Testing and those focused on Formal Methods
\cite{glass-proof-correctness-wars}, with notable contributions from leading computer scientists including Turing awardees ~\cite{demillo:social,dijkstra:pamphlet}. 
Fortunately, there was a significant subsequent rapprochement, with Hoare's magnanimous  keynotes~\cite{hoare:icse96,hoare:how} and more measured reflection that followed~\cite{paulson-revisiting-demillo-2025,asperti-social-processes-2009,gelman-proofs-correctness-2023}.
Like all human disagreements, entrenched positions advocated by sector leaders tend to have a polarizing effect~\cite{lord-biased-assimilation-1979,kahan-cultural-cognition-consensus-2011} compounding natural and inherent confirmation biases~\cite{kappes-confirmation-bias-2020}. 

It will be a great pity if the previous chequered histories of the Testing and Formal Methods communities were  to inhibit collaboration.
This paper was authored by researchers and practitioners from both communities and their intersection, and reports collaborative work undertaken by the authors, bringing together testing and verification. 
We hope our results, enthusiasm and optimism will be shared and extended by others.

\subsection{Definitions of Testing and Verification}

We define testing as

\begin{quote}
    {\it any activity that reveals bugs.}
\end{quote} 

And we define  verification as 

\begin{quote}
    {\it any activity that claims the absence of a class of bugs.}\footnote{To 
    simplify, we assume that any qualifications on the proof that constrain what it claims 
    can be captured by constraining the class of bugs that we claim cannot occur.}
\end{quote}

This distinction is important because, for example, when an engineer uses a formal technique, such as Lean, with the aim of making a proof and, instead, finds counter examples, then this activity is really (formal) testing; an activity that reveals bugs.
It does not prove their absence.
Once all such bugs have been found and fixed, it would be possible to use the same Lean infrastructure to provide a formal correctness proof. 
At that point, testing finally gives way to verification.
However, unless and until {\em all} bugs have been found and fixed, any activity (even a formally-based activity) is testing, {\em not} verification.

As can be seen from this distinction, verification activity  often starts out as testing activity. 
This is one natural way in which testing and verification combine and support one another;
Huang, Meyer and Oriol, for example, turn the counterexamples produced by failed proof attempts
into automatically generated tests~\cite{huang:tests-and-proofs-cacm}.
There is no reason to confine oneself to formal  testing techniques during the pure testing phase; 
we can use all of the test techniques developed over the past decades.

Furthermore, perhaps surprisingly to many advocates of formal methods, 
there is also no reason to {\em cease} testing activity once a  formal proof has been delivered.
After all,  Dijkstra's famous aphorism:

\begin{quote}
    ``{\it Program testing can be used to show the presence
          of bugs, but never to show their absence!}''~\cite{dijksra:aphorism}
\end{quote}

has the equally obvious companion observation (made by one of the authors of this paper):

\begin{quote}
    ``{\it Testing is the {\em only} technique that can find bugs in a previously proved correct program}~\winkingface{}''~\cite{harman2018liveicse}
\end{quote}

\label{sec:testing-will-always-be-needed}
\label{sec:gaps}

In the remainder of this section we investigate this second observation in more detail.
We describe four kinds of {\em static gap} in what
can be achieved with proof alone, and one {\em temporal} mechanism by which any of the static gaps can open wider over time.
Each gap can be (and has been) tackled using testing.
We clarify the
relationship between testing and verification in terms of precision and recall, and
equivalently in terms of soundness and completeness. 
We conclude with a simple example, the `prime example' (Section~\ref{sec:prime-example}), 
that illustrates all four static gaps and the temporal mechanism.

These gaps are the  areas where software testing remains important; arguably more important than ever before.
We summarise them and then describe each in more detail in the sections that follow.

\noindent
{\bf 1. Model gap:} 
The ultimate concrete abstraction is the production execution. 
Everything else is a model of that execution, expressed at a more abstract level.
There will always be details about the production execution that we do not observe.
Clearly, any details lost by that abstraction cannot form part of any proof claim.
The model gap allows bugs in production concerning precisely those things we cannot discuss in the proof, because the detail has been `abstracted away'.

\noindent
{\bf 2. Fidelity gap:} The proof is conducted in a formal notation.
Unless the program is written in that same formal notation, 
then there must be a
translation from the program (or programming language) into the formal notation.
As we shall see, there are various levels of fidelity of translation, each of which can allow different kinds of bugs despite proof.

\noindent
{\bf 3. Specification gap:} The specification, as written, may not capture exactly what was intended.
Gaps between intention and specification can allow bugs despite proof.

\noindent
{\bf 4. Intention gap:} 
Even when the specification, as written, perfectly captures intention, the intention may be incorrect in itself.
Incorrect intentions can also allow bugs despite proof.

\noindent
{\bf 5. Temporal gap:} 

The temporal gap is not a fifth kind of gap. 
Rather, it is a mechanism by which any of the four static gaps above can open  wider.
Suppose there is a day when we have climbed four of the most challenging mountains of verification: 
we have modeled behaviour at a sufficient level of concreteness, have perfect fidelity in our translation into formal notation
(or we are writing code in a fully formal notation).
Suppose further that we have managed to avoid both specification and intention gaps.
If we have a proof of correctness, then there can be no bugs on that day. 
The next day is another story.
Over time what is acceptable in production changes. 
The code may also change.
These changes  can open up any of the four static gaps.

\subsection{Many Research Communities Are Needed to Help Fill These Gaps}
Each of these gaps can be tackled by further Software Engineering research.
Indeed, many of the well-established sub-communities within the overall software engineering research community have well-developed techniques and approaches that are applicable and form strong foundations for further research and development.
Table~\ref{tab:gap-communities} maps the four gaps, and the temporal mechanism by which they open, to the research communities that have work that is most closely related to tackling them.
We aim for Table~\ref{tab:gap-communities} to be inclusive not exclusive; the rows are indications of connections, but there are many more research communities with much to say (and do) regarding these gaps.
 The insights and research work have never been more needed, impactful and important.

Modeling and performance clearly have relevance to the model gap, 
while those focussed on verification and the relationship between 
programming languages,  
analysis 
and 
semantics 
undertake work of direct relevance to the  fidelity gap.
The requirements community, specification and human-factors researchers have work that is directly relevant to the specification and intention gaps. 
Finally, for the temporal gap, research communities focussed on  
software evolution, release engineering and self-adaptive systems and others 
clearly will have work that can help identify when these gaps open wider
and help to close them when they do.

Software testing appears in every row in Table~\ref{tab:gap-communities}, 
since testing  remains the (only) instrument that can reach the bugs each gap allows, 
once formal proof certificates have been produced.
This does not, of course, mean that the problems are all solved.
Far from it.
We look to all of these communities and especially to the testing community to help fill these gaps.
As program proof becomes more prevalent, the attack surface (for bugs and malicious actors) will tend to relocate to these gaps.

\begin{table*}[t]
\centering
\caption{The four gaps and the temporal mechanism by which they open, with an indicative subset of research communities that are relevant.}
\label{tab:gap-communities}
\scriptsize
\resizebox{\textwidth}{!}{%
\begin{tabular}{@{}lll@{}}
\toprule
Gap & Research communities & Relevance \\
\midrule
Model & Modeling; performance; runtime verification; software testing & What the model keeps, measures and misses \\
Fidelity & Verification; programming languages; program analysis; software testing & Soundness of translations and semantics \\
Specification & Requirements; specification and contracts; human factors; software testing & Specs and oracles that capture intent \\
Intention & Requirements; specification and contracts; human factors; empirical studies; software testing & Eliciting and validating true intent \\
Temporal & Evolution and maintenance; release engineering; self-adaptive systems; software testing & Drift in code, dependencies and production \\
\bottomrule
\end{tabular}
}
\end{table*}

\subsection{The Model Gap}
\label{sec:model-gap}

The map (our abstract model in which we construct a proof) is not the territory (the fully concrete details of production behaviour).
There will still be bugs where misalignments can be found between the map and the territory.
Testing can  explore the relationship between the map and the territory.
After all, this is how science has {\em always} proceeded: theorems  are continuously attacked by testing (empirical observations), and occasionally, they need revision as a result of this testing activity.
Why should it be any different for software?

The model is an abstract interpretation~\cite{cousot:transform,cousot:abstract}
of production behaviour.
If something is important about production
behaviour, then the model needs to include it.
Production is the ultimate base case of a chain of abstract interpretations; 
it is the most concrete case possible.
It includes everything that is possible to observe about the execution of the system in production.
This is conceptually infinite, 
and ultimately it reaches right down into physical reality.
Questions about what is observable, when we pursue the abstraction chain, ultimately become questions about the nature of physical reality, including the current frontiers of quantum mechanics. 
As a result, no model can ever be constructed at this level.

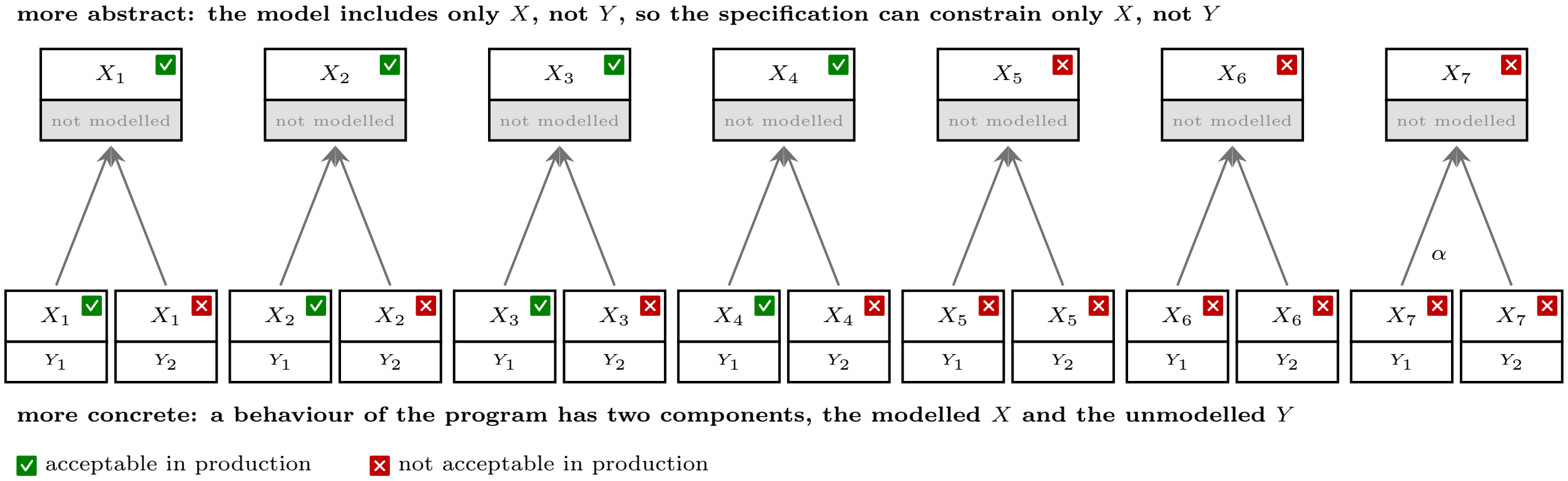
\begin{figure*}[t]

\tikzset{
  ok/.pic={\fill[green!50!black,rounded corners=0.5pt] (-0.115,-0.115) rectangle (0.115,0.115);
           \draw[white,line width=0.7pt,line cap=round,line join=round]
                (-0.055,0.01) -- (-0.012,-0.052) -- (0.062,0.055);},
  no/.pic={\fill[red!75!black,rounded corners=0.5pt] (-0.115,-0.115) rectangle (0.115,0.115);
           \draw[white,line width=0.7pt,line cap=round]
                (-0.05,-0.05) -- (0.05,0.05) (-0.05,0.05) -- (0.05,-0.05);}
}
\centering
\resizebox{\textwidth}{!}{%
\begin{tikzpicture}[font=\scriptsize]
\def\CW{1.15}\def\AW{1.6}\def\PI{2.55}\def\UH{0.58}\def\LH{0.46}
\def\AY{4.30}\def\CY{1.55}
\foreach \i/\n/\ok in {0/{X_1}/1,1/{X_2}/1,2/{X_3}/1,3/{X_4}/1,4/{X_5}/0,5/{X_6}/0,6/{X_7}/0}{
  \pgfmathsetmacro\gx{\i*\PI}
  \pgfmathsetmacro\ax{\gx + (2*\CW+0.1-\AW)/2}
  \draw[thick,fill=white] (\ax,\AY+\LH) rectangle (\ax+\AW,\AY+\LH+\UH);
  \node at (\ax+\AW/2,\AY+\LH+\UH/2) {$\n$};
  \draw[thick,fill=black!12] (\ax,\AY) rectangle (\ax+\AW,\AY+\LH);
  \node[black!45,font=\tiny] at (\ax+\AW/2,\AY+\LH/2) {not modelled};
  \ifnum\ok=1 \pic at (\ax+\AW-0.18,\AY+\LH+\UH-0.18) {ok};
  \else       \pic at (\ax+\AW-0.18,\AY+\LH+\UH-0.18) {no}; \fi
  \foreach \j/\w/\cok in {0/{$Y_1$}/\ok,1/{$Y_2$}/0}{
    \pgfmathsetmacro\cx{\gx + \j*(\CW+0.1)}
    \draw[thick,fill=white] (\cx,\CY+\LH) rectangle (\cx+\CW,\CY+\LH+\UH);
    \node at (\cx+\CW/2,\CY+\LH+\UH/2) {$\n$};
    \draw[thick,fill=white] (\cx,\CY) rectangle (\cx+\CW,\CY+\LH);
    \node[font=\tiny] at (\cx+\CW/2,\CY+\LH/2) {\w};
    \ifnum\cok=1 \pic at (\cx+\CW-0.17,\CY+\LH+\UH-0.17) {ok};
    \else        \pic at (\cx+\CW-0.17,\CY+\LH+\UH-0.17) {no}; \fi
    \draw[-{Stealth},thick,black!55]
      (\cx+\CW/2,\CY+\LH+\UH+0.06) -- (\ax+\AW/2,\AY-0.06);
  }
}
\node[anchor=west,font=\scriptsize\bfseries] at (0,5.72) {more abstract: the model includes only $X$, not $Y$, so the specification can constrain only $X$, not $Y$};
\node[anchor=west,font=\scriptsize\bfseries] at (0,1.16) {more concrete: a behaviour of the program has two components, the modelled $X$ and the unmodelled $Y$};
\node[anchor=west,font=\scriptsize] at (0,0.60)
  {\tikz[baseline=-0.5ex]\pic{ok}; acceptable in production \qquad
   \tikz[baseline=-0.5ex]\pic{no}; not acceptable in production};
\node[font=\scriptsize] at (16.3,3.0) {$\alpha$};
\end{tikzpicture}
}

\caption{The model is an abstract interpretation with respect to which a specification is written.
Production denotes some more concrete interpretation.
In this case, we illustrate the model gap by showing the production contains additional elements $Y_i$  not
mentioned at the more abstract model level. 
Proofs at the model level therefore cannot refer to these more concrete elements, and this allows bugs in production, 
despite a formal proof being correctly discharged at the model level.
}
\label{fig:abstraction}
\end{figure*}

Figure~\ref{fig:abstraction} illustrates the abstraction process and how this can lead to modeling gaps.
The abstract model says nothing about the $Y$ component 
of the more concrete production behaviours.
It cannot distinguish them, resulting in false negatives (behaviour that is not acceptable in production, yet is accepted by the proof).
As we shall see this does not mean that the model is unsound at the {\em abstract} level, but it {\em is} unsound at the more concrete production level.

\subsection{The Fidelity Gap: Overall Assurance and Semantic Fidelity}
\label{sec:fidelity-gap}

The fidelity gap is the gap between the code as executed in production and the formal model of this code as reasoned about by proof.
Typically, we will have to translate from the code in production to the formal model, which may involve a compilation process, and an interpreter to define the semantics of the source code in the target formal notation. Where there is a formal semantics for the language in which production code is written, the compilation process may be avoided.

This gives rise to an overall set of levels of semantic maturity.
The overall level of assurance that a system will not exhibit a bug  depends upon the degree of semantic maturity with respect to which the proof is constructed.
It also depends on the degree of testing that has been used to discharge the remaining assurance obligations that lie beyond the remit of proof.

The translation process may further abstract, adding an additional modeling step. 
However, it can only produce interpretations that are more abstract than the model defines.
That is, within the abstraction level that the model defines. 
However, clearly it can never allow the formal notation to observe something not captured by the model abstraction.
This is why we distinguish fidelity gaps from model gaps:

\begin{quote}
A sound abstraction can only ever prevent us from proving something that is {\em true}.
It can never allow us to prove something that is {\em false}.
A fidelity gap {\em can} make the guarantee we believe the proof gives us about production behaviour false
(even though the theorem proved about its formal translation remains true).
Only a soundness bug in the proof checker itself can make the certificate itself false.
\end{quote}

Table~\ref{tab:assurance-grid} summarises these levels of semantic fidelity maturity.
Ideally, we would always choose to work at the highest level of maturity.
The highest maturity is better because we  have a certified semantics that is widely believed by the community to capture the formal semantics of the programming language in which the code is written. Proofs can then be constructed with respect to this certified semantics.
Unfortunately, with a few notable exceptions~\cite{compcert2020separate}, there are few widely accepted formal semantics for practical programming languages.

In the absence of such a certified semantics, the next best thing available to us, is to define a translation between programs in the language and a more formal notation for which formal proof is possible.
For example, we might define a compiler from C++ or from Python  to Lean.
We conduct the proofs in terms of the Lean version of the code, and we hope that these proofs extend to the original source language.
The overall assuredness in such a situation relies upon the degree to which we have tested the translation process.

Provided we have an explicit translation artefact between a source program or a source programming language, and the target formal version or formal language, and provided the fidelity of that artefact is itself assured, we have a `{\em grounded}' approach to semantic fidelity.
There are two ways in which we might  translate from source language into a formal notation, such as Lean, in order to implement a grounded semantics: `{\em General}' and `{\em Special}'. 
In the `general' grounded approach we have defined a compiler to perform the translation, so the translation is automated and checkable, and our testing can use all of the techniques associated with compiler and conformance testing~\cite{kdetal:automated,su:dynamic,chen:compiler-testing-survey}.
A `special' translation is bespoke and therefore cannot be automated and checkable in that sense; its grounding rests instead on testing the translation against the artefact it models.
However, when we have only a single program about which we seek to reason, 
we may choose to use a more `bespoke' translation (a `special' translation) between the program of interest and the formal notation.

A special translation may be more able to take advantage of the specific nature of the code, may not need all of the machinery of general translation, and thereby may make it easier to prove correct.
However, the degree to which we can apply assuredness techniques to the special translation, will tend to be a subset of those available to the general translation.
For example, with the general translation, we can use metamorphic mutation testing, fuzzing of compiler inputs, and where decompilation is available, we can use round-trip commutative translation to expose bugs.

Also, in the case of general translation with a compiler, we have many other options available as well as proof. 
Many of the problems and challenges we list in Section~\ref{sec:open} are only possible when we have such a general compiler between the source language and the formal language.

When we do not have any translation between the source program about which the proof is ultimately concerned, and the formal language in which the proofs are conducted then we use the term `ungrounded'.
This may be developed by a human or by a machine, but there is no fundamental difference in the level of fidelity. 
It might be that with better training and reinforcement of good techniques  vibe-ungrounded  
semantic fidelity may prove superior to human-ungrounded.
However, we currently set these at the same level since the `jury is out' on this question.

In practice, we might start with lower fidelity, for example,  
to quickly eliminate existing bugs along the journey towards higher fidelity and fully formal proof certification.
Currently, few languages have certified formal semantics, and even those that do  cover only subsets of the language.
With this in mind, and with the pressing need to tackle security challenges in an AI-enabled world, 
we are likely to need to focus on general-grounded fidelity as the highest practically achievable fidelity.
While we will concurrently strive to improve the semantic landscape for all languages, 
this does mean that there will be a pressing need for techniques to test general-grounded fidelity, 
since this will be one of the primary technical gaps that could be closed by further research.

Finally, if there is no formal representation of the source program, then there can be no universal claims made through proof.
However, if we now look at the three right-most columns (which are associated with testing), it is precisely this `none' level of fidelity at which  most of the testing effort has taken place.
That is, there is no formal model of the code under test, we simply execute the code as best as we can in order to try and reveal bugs.
Despite the obvious inferiority of this approach over other alternatives, where they are available, this has proved surprisingly effective over many decades~\cite{hoare:icse96}.

Moving up from the bottom row on the testing side of the table, 
we come to a slightly more mature version of testing where we have {\em some} 
model of the expected behaviour. 
As with proof, this can be grounded in a compiler (to provide either a general or special translation between the system that is executed and the model). 
In the world of testing, the distinction between these different kinds of model is less important than it is for verification because, with testing, we already admit the requirement to discharge further tests to establish the relationship between the model and the code that is actually executed. 

Indeed, through compiler  conformance testing we already acknowledge this requirement, 
because the compiler itself is a translation between one model of the executed system and another.
Compilers are very well understood and well tested. 
Nevertheless, that has not prevented new bugs being uncovered using new Testing techniques in very widely used and therefore well tested compilers~\cite{su:dynamic}.

As with the proof side of the table, on the testing side it would be better to have a general compilation process that expresses the relationship between the model and the lower level representation of the system. 
Finally, although this has not been widely practised in the testing community, the advent of prevalent proof may see a world in which more widely accepted certified high fidelity semantics become available for high-level programming languages. 
At that time, it may be possible to move testing to a more formal footing 
in which tests that reveal failures are guaranteed to correspond to failures in production through such high fidelity semantic models.

The ability to test the actual engineering artifact in its execution environment makes software engineering  unique among all engineering disciplines. 
We are able to test the actual system rather than a simulation of a model of that system  (as other engineering disciplines are forced to do).
By contrast, software engineers, uniquely use a cyber-{\em{cyber}} digital twin rather than a cyber-physical digital twin~\cite{jaetal:ease21-keynote}.
This has been one of the primary drivers of the uptake of Search Based Software Engineering~\cite{mh:fase10-keynote}.
It will also be a significant driver for the effectiveness of hybrid proof and testing technologies.

Indeed, through the theory and practice  of digital twins~\cite{yu:digital-twin-review}, techniques developed for testing and verification of software systems will also carry over to  engineering systems, other than those from the software engineering domain.
Hitherto, those working on cyber-physical digital twins have had to rely solely on testing just like software engineers.
For example, when using a cyber-physical digital twin of a chemical plant, one first has to model the underlying chemistry and physics, and the mechanical engineering properties of the plant itself.
Only then can we simulate these in a software system (the twin).
In order to ensure the fidelity of the simulation to the real physical engineering plant, software testing has been used.
In a world of prevalent proof, we can expect cyber-physical digital twins to be radically transformed in the same way that software engineering will be by proving properties at the model level.

Testing must also be applied to the mechanisms and infrastructure used to construct proofs 
because the proof checker itself can contain bugs.
For example, in July 2026, an AI-assisted search produced a `sorry-free' (aka `believed to be correct'\footnote{Lean uses a `sorry' axiom for proofs that cannot be checked.}) Lean `disproof' of the Collatz conjecture, concerning whether the Syracuse sequence always terminates at the natural number one~\cite{canavesi2021collatznetwork}. 
The `disproof' exploited a soundness bug in the Lean kernel.
While this bug was quickly fixed, it did occasion further hardening work on the kernel, not to mention a certain amount of understandable soul-searching~\cite{demoura2026postmortem}.
The Lean community has undertaken much work aimed at verifying  the checker itself. 
For example, Lean4Lean is an external verifier for Lean 4, written in Lean~\cite{hajdu2024lean4lean}.

This is a long-standing problem, stretching back at least 2000 years to the Roman Empire:

\begin{quote}
  `{\it Quis custodiet ipsos custodes?} (loosely: `Who shall check the checkers?') ~\cite{juvenal2004satires}
\end{quote}

This challenge of `meta correctness checking' is well known and widely addressed within the formal verification community. 
For example, 
the MetaCoq project implements Coq's kernel type checker inside Coq,  proving it correct against a formal specification.
This initiative, itself, was a response to the observation that approximately one critical bug per year had previously been found in the kernel \cite{sozeau2020metacoq}.
With all this history in mind, it seems  eminently and evidently prudent to apply testing (at the highest levels of adequacy, and with the greatest amount of effort) to any remaining unproved aspects of the kernels upon which software engineering ultimately ends up relying.

\newcommand{\bh}{\discretionary{-}{}{-}}
\newcommand{\lvl}[1]{\texttt{#1}}
\newcommand{\tmk}[1]{\tikz[remember picture,overlay]\node[inner sep=0pt](#1){};}

\begin{table*}[t]
\centering
\caption{Verification assurance fidelity. Rows are levels of semantic fidelity, strongest
first. Each level allows universal claims (established by proof) and existential
claims (established by testing). 
Remaining obligations accumulate as we move
down the table. }
\label{tab:assurance-grid}
\label{tab:fidelity}
\label{tab:cert}
\scriptsize
\renewcommand{\arraystretch}{1.25}
\setlength{\tabcolsep}{3pt}
\begin{tabular}{@{}>{\raggedright\arraybackslash}p{1.75cm} ||>{\raggedright\arraybackslash}p{2.65cm} >{\raggedright\arraybackslash}p{2.85cm} |>{\raggedright\arraybackslash}p{2.70cm} >{\raggedright\arraybackslash}p{2.70cm} >{\raggedright\arraybackslash}p{2.70cm}@{}}
\toprule
\textbf{Semantic Fidelity Maturity Level} &
\tmk{a}\textbf{With universal claim through proof} &
\textbf{Remaining obligations for complete assurance} &
\tmk{b}\textbf{With existential claim through testing} &
\textbf{What an existential passing test assures} &
\textbf{What an existential failing test assures} \\
\midrule

\lvl{5. cert} &
\lvl{proof\bh cert} &
Specification validation; axioms and unverifiable third-party or lower-level API calls &
\lvl{test\bh cert} &
The explored executions genuinely conform; nothing about unexplored executions &
A genuine bug, directly. The counterexample transfers to the source without replay,
because the semantics is certified \\

\midrule[0.02em]
\lvl{4. general\bh grounded} &
\lvl{proof\bh general\bh grounded} &
Above, plus compiler conformance: round-trip differential tests over as large a corpus
as possible, fuzzed to extend reach &
\lvl{test\bh general\bh grounded} &
Conformance of the explored executions, bounded by how far the grounding evidence
reaches &
A bug, once replay confirms it is not an artefact of the compiler or the grounding \\

\midrule[0.02em]
\lvl{3. special\bh grounded} &
\lvl{proof\bh special\bh grounded} &
Above, plus per-program equivalence by input fuzzing and differential testing;
non-degeneracy; expressiveness of the formal language &
\lvl{test\bh special\bh grounded} &
Conformance of explored executions for this one program only; nothing transfers to any
other program &
A bug in this program, once replay rules out a translation artefact \\

\midrule[0.02em]
\lvl{2. human\bh ungrounded} &
\lvl{proof\bh human\bh ungrounded} &
Above, wholly undischarged: the entire source-to-model relation is untested; model
fidelity and depth from scratch &
\lvl{test\bh human\bh ungrounded} &
Almost nothing. The model may not reflect the source, so conformance of the model says
little about the system &
A candidate bug only. Replay is essential and is the sole source of assurance \\

\midrule[0.02em]
\lvl{2. vibe\bh ungrounded} &
\lvl{proof\bh vibe\bh ungrounded} &
Above, plus evaluation of model-generation capability: what fraction of generated models
are sound and complete? &
\lvl{test\bh vibe\bh ungrounded} &
Nothing of substance &
A candidate bug. Replay is essential; the false alarm rate is governed by model
quality \\

\midrule[0.02em]
\lvl{1. none} &
\tmk{c}\emph{uninhabitable}: no formal statement to be universal over &
&
\tmk{d}\lvl{test\bh none} (\lvl{solely\bh tested}) &
The explored executions met the oracle, where the oracle is human expectation,
assertion or metamorphic relation, itself unvalidated &
A bug relative to that oracle. No model artefact risk, since the real system is
executed directly, but the oracle itself may be wrong \\

\bottomrule
\end{tabular}
\begin{tikzpicture}[remember picture,overlay]
\begin{scope}
  \clip ($(a)+(-0.18cm,0.45cm)$) rectangle ($(c)+(5.98cm,-2.05cm)$);
  \node[gray,opacity=0.15,font=\fontsize{26}{26}\selectfont] at ($(a)+(-0.2cm,-1.15cm)$) {$\bm{\forall}$};
  \node[gray,opacity=0.15,font=\fontsize{26}{26}\selectfont] at ($(a)+(-0.2cm,-2.6cm)$) {$\bm{\forall}$};
  \node[gray,opacity=0.15,font=\fontsize{26}{26}\selectfont] at ($(a)+(-0.2cm,-4.05cm)$) {$\bm{\forall}$};
  \node[gray,opacity=0.15,font=\fontsize{26}{26}\selectfont] at ($(a)+(-0.2cm,-5.5cm)$) {$\bm{\forall}$};
  \node[gray,opacity=0.15,font=\fontsize{26}{26}\selectfont] at ($(a)+(-0.2cm,-6.95cm)$) {$\bm{\forall}$};
  \node[gray,opacity=0.15,font=\fontsize{26}{26}\selectfont] at ($(a)+(-0.2cm,-8.4cm)$) {$\bm{\forall}$};
  \node[gray,opacity=0.15,font=\fontsize{26}{26}\selectfont] at ($(a)+(-0.2cm,-9.85cm)$) {$\bm{\forall}$};
  \node[gray,opacity=0.15,font=\fontsize{26}{26}\selectfont] at ($(a)+(1.25cm,-1.15cm)$) {$\bm{\forall}$};
  \node[gray,opacity=0.15,font=\fontsize{26}{26}\selectfont] at ($(a)+(1.25cm,-2.6cm)$) {$\bm{\forall}$};
  \node[gray,opacity=0.15,font=\fontsize{26}{26}\selectfont] at ($(a)+(1.25cm,-4.05cm)$) {$\bm{\forall}$};
  \node[gray,opacity=0.15,font=\fontsize{26}{26}\selectfont] at ($(a)+(1.25cm,-5.5cm)$) {$\bm{\forall}$};
  \node[gray,opacity=0.15,font=\fontsize{26}{26}\selectfont] at ($(a)+(1.25cm,-6.95cm)$) {$\bm{\forall}$};
  \node[gray,opacity=0.15,font=\fontsize{26}{26}\selectfont] at ($(a)+(1.25cm,-8.4cm)$) {$\bm{\forall}$};
  \node[gray,opacity=0.15,font=\fontsize{26}{26}\selectfont] at ($(a)+(1.25cm,-9.85cm)$) {$\bm{\forall}$};
  \node[gray,opacity=0.15,font=\fontsize{26}{26}\selectfont] at ($(a)+(2.7cm,-1.15cm)$) {$\bm{\forall}$};
  \node[gray,opacity=0.15,font=\fontsize{26}{26}\selectfont] at ($(a)+(2.7cm,-2.6cm)$) {$\bm{\forall}$};
  \node[gray,opacity=0.15,font=\fontsize{26}{26}\selectfont] at ($(a)+(2.7cm,-4.05cm)$) {$\bm{\forall}$};
  \node[gray,opacity=0.15,font=\fontsize{26}{26}\selectfont] at ($(a)+(2.7cm,-5.5cm)$) {$\bm{\forall}$};
  \node[gray,opacity=0.15,font=\fontsize{26}{26}\selectfont] at ($(a)+(2.7cm,-6.95cm)$) {$\bm{\forall}$};
  \node[gray,opacity=0.15,font=\fontsize{26}{26}\selectfont] at ($(a)+(2.7cm,-8.4cm)$) {$\bm{\forall}$};
  \node[gray,opacity=0.15,font=\fontsize{26}{26}\selectfont] at ($(a)+(2.7cm,-9.85cm)$) {$\bm{\forall}$};
  \node[gray,opacity=0.15,font=\fontsize{26}{26}\selectfont] at ($(a)+(4.15cm,-1.15cm)$) {$\bm{\forall}$};
  \node[gray,opacity=0.15,font=\fontsize{26}{26}\selectfont] at ($(a)+(4.15cm,-2.6cm)$) {$\bm{\forall}$};
  \node[gray,opacity=0.15,font=\fontsize{26}{26}\selectfont] at ($(a)+(4.15cm,-4.05cm)$) {$\bm{\forall}$};
  \node[gray,opacity=0.15,font=\fontsize{26}{26}\selectfont] at ($(a)+(4.15cm,-5.5cm)$) {$\bm{\forall}$};
  \node[gray,opacity=0.15,font=\fontsize{26}{26}\selectfont] at ($(a)+(4.15cm,-6.95cm)$) {$\bm{\forall}$};
  \node[gray,opacity=0.15,font=\fontsize{26}{26}\selectfont] at ($(a)+(4.15cm,-8.4cm)$) {$\bm{\forall}$};
  \node[gray,opacity=0.15,font=\fontsize{26}{26}\selectfont] at ($(a)+(4.15cm,-9.85cm)$) {$\bm{\forall}$};
  \node[gray,opacity=0.15,font=\fontsize{26}{26}\selectfont] at ($(a)+(5.6cm,-1.15cm)$) {$\bm{\forall}$};
  \node[gray,opacity=0.15,font=\fontsize{26}{26}\selectfont] at ($(a)+(5.6cm,-2.6cm)$) {$\bm{\forall}$};
  \node[gray,opacity=0.15,font=\fontsize{26}{26}\selectfont] at ($(a)+(5.6cm,-4.05cm)$) {$\bm{\forall}$};
  \node[gray,opacity=0.15,font=\fontsize{26}{26}\selectfont] at ($(a)+(5.6cm,-5.5cm)$) {$\bm{\forall}$};
  \node[gray,opacity=0.15,font=\fontsize{26}{26}\selectfont] at ($(a)+(5.6cm,-6.95cm)$) {$\bm{\forall}$};
  \node[gray,opacity=0.15,font=\fontsize{26}{26}\selectfont] at ($(a)+(5.6cm,-8.4cm)$) {$\bm{\forall}$};
  \node[gray,opacity=0.15,font=\fontsize{26}{26}\selectfont] at ($(a)+(5.6cm,-9.85cm)$) {$\bm{\forall}$};
\end{scope}
\begin{scope}
  \clip ($(b)+(-0.18cm,0.45cm)$) rectangle ($(d)+(8.50cm,-2.05cm)$);
  \node[gray,opacity=0.15,font=\fontsize{26}{26}\selectfont,rotate=-28] at ($(b)+(-0.15cm,-0.08cm)$) {$\bm{\exists}$};
  \node[gray,opacity=0.15,font=\fontsize{26}{26}\selectfont,rotate=28] at ($(b)+(0.12cm,-0.87cm)$) {$\bm{\exists}$};
  \node[gray,opacity=0.15,font=\fontsize{26}{26}\selectfont,rotate=-28] at ($(b)+(-0.1cm,-2.32cm)$) {$\bm{\exists}$};
  \node[gray,opacity=0.15,font=\fontsize{26}{26}\selectfont] at ($(b)+(-0.57cm,-4.33cm)$) {$\bm{\exists}$};
  \node[gray,opacity=0.15,font=\fontsize{26}{26}\selectfont,rotate=-15] at ($(b)+(-0.24cm,-7.17cm)$) {$\bm{\exists}$};
  \node[gray,opacity=0.15,font=\fontsize{26}{26}\selectfont,rotate=28] at ($(b)+(-0.62cm,-11.64cm)$) {$\bm{\exists}$};
  \node[gray,opacity=0.15,font=\fontsize{26}{26}\selectfont,rotate=-15] at ($(b)+(-0.23cm,-12.7cm)$) {$\bm{\exists}$};
  \node[gray,opacity=0.15,font=\fontsize{26}{26}\selectfont,rotate=15] at ($(b)+(1.4cm,-2.56cm)$) {$\bm{\exists}$};
  \node[gray,opacity=0.15,font=\fontsize{26}{26}\selectfont] at ($(b)+(1.3cm,-4.44cm)$) {$\bm{\exists}$};
  \node[gray,opacity=0.15,font=\fontsize{26}{26}\selectfont] at ($(b)+(1.01cm,-6.76cm)$) {$\bm{\exists}$};
  \node[gray,opacity=0.15,font=\fontsize{26}{26}\selectfont] at ($(b)+(0.9cm,-9.66cm)$) {$\bm{\exists}$};
  \node[gray,opacity=0.15,font=\fontsize{26}{26}\selectfont,rotate=-28] at ($(b)+(2.44cm,-0.07cm)$) {$\bm{\exists}$};
  \node[gray,opacity=0.15,font=\fontsize{26}{26}\selectfont,rotate=28] at ($(b)+(2.89cm,-1.08cm)$) {$\bm{\exists}$};
  \node[gray,opacity=0.15,font=\fontsize{26}{26}\selectfont,rotate=-28] at ($(b)+(2.33cm,-5.35cm)$) {$\bm{\exists}$};
  \node[gray,opacity=0.15,font=\fontsize{26}{26}\selectfont] at ($(b)+(2.47cm,-8.04cm)$) {$\bm{\exists}$};
  \node[gray,opacity=0.15,font=\fontsize{26}{26}\selectfont,rotate=-15] at ($(b)+(2.69cm,-10.01cm)$) {$\bm{\exists}$};
  \node[gray,opacity=0.15,font=\fontsize{26}{26}\selectfont,rotate=-15] at ($(b)+(2.42cm,-11.3cm)$) {$\bm{\exists}$};
  \node[gray,opacity=0.15,font=\fontsize{26}{26}\selectfont,rotate=-15] at ($(b)+(2.6cm,-12.66cm)$) {$\bm{\exists}$};
  \node[gray,opacity=0.15,font=\fontsize{26}{26}\selectfont,rotate=28] at ($(b)+(4.48cm,-0.13cm)$) {$\bm{\exists}$};
  \node[gray,opacity=0.15,font=\fontsize{26}{26}\selectfont,rotate=-28] at ($(b)+(4.5cm,-0.89cm)$) {$\bm{\exists}$};
  \node[gray,opacity=0.15,font=\fontsize{26}{26}\selectfont] at ($(b)+(3.83cm,-6.9cm)$) {$\bm{\exists}$};
  \node[gray,opacity=0.15,font=\fontsize{26}{26}\selectfont] at ($(b)+(3.97cm,-9.47cm)$) {$\bm{\exists}$};
  \node[gray,opacity=0.15,font=\fontsize{26}{26}\selectfont,rotate=15] at ($(b)+(4.27cm,-10.86cm)$) {$\bm{\exists}$};
  \node[gray,opacity=0.15,font=\fontsize{26}{26}\selectfont,rotate=-28] at ($(b)+(4.11cm,-13.16cm)$) {$\bm{\exists}$};
  \node[gray,opacity=0.15,font=\fontsize{26}{26}\selectfont,rotate=15] at ($(b)+(5.5cm,-1.26cm)$) {$\bm{\exists}$};
  \node[gray,opacity=0.15,font=\fontsize{26}{26}\selectfont,rotate=28] at ($(b)+(5.32cm,-5.72cm)$) {$\bm{\exists}$};
  \node[gray,opacity=0.15,font=\fontsize{26}{26}\selectfont,rotate=28] at ($(b)+(6.01cm,-7.29cm)$) {$\bm{\exists}$};
  \node[gray,opacity=0.15,font=\fontsize{26}{26}\selectfont,rotate=28] at ($(b)+(5.19cm,-8.05cm)$) {$\bm{\exists}$};
  \node[gray,opacity=0.15,font=\fontsize{26}{26}\selectfont] at ($(b)+(5.62cm,-13.14cm)$) {$\bm{\exists}$};
  \node[gray,opacity=0.15,font=\fontsize{26}{26}\selectfont,rotate=28] at ($(b)+(7.03cm,--0.16cm)$) {$\bm{\exists}$};
  \node[gray,opacity=0.15,font=\fontsize{26}{26}\selectfont] at ($(b)+(7.43cm,-2.33cm)$) {$\bm{\exists}$};
  \node[gray,opacity=0.15,font=\fontsize{26}{26}\selectfont] at ($(b)+(6.97cm,-3.82cm)$) {$\bm{\exists}$};
  \node[gray,opacity=0.15,font=\fontsize{26}{26}\selectfont,rotate=-15] at ($(b)+(6.93cm,-5.56cm)$) {$\bm{\exists}$};
  \node[gray,opacity=0.15,font=\fontsize{26}{26}\selectfont,rotate=15] at ($(b)+(6.72cm,-6.91cm)$) {$\bm{\exists}$};
  \node[gray,opacity=0.15,font=\fontsize{26}{26}\selectfont,rotate=15] at ($(b)+(6.63cm,-12.32cm)$) {$\bm{\exists}$};
  \node[gray,opacity=0.15,font=\fontsize{26}{26}\selectfont] at ($(b)+(0cm,-10.5cm)$) {$\bm{\exists}$};
  \node[gray,opacity=0.15,font=\fontsize{26}{26}\selectfont] at ($(b)+(1cm,-10.5cm)$) {$\bm{\exists}$};
  \node[gray,opacity=0.15,font=\fontsize{26}{26}\selectfont] at ($(b)+(2cm,-10.5cm)$) {$\bm{\exists}$};
  \node[gray,opacity=0.15,font=\fontsize{26}{26}\selectfont] at ($(b)+(3cm,-10.5cm)$) {$\bm{\exists}$};
  \node[gray,opacity=0.15,font=\fontsize{26}{26}\selectfont] at ($(b)+(5cm,-10.5cm)$) {$\bm{\exists}$};
  \node[gray,opacity=0.15,font=\fontsize{26}{26}\selectfont] at ($(b)+(6cm,-10.5cm)$) {$\bm{\exists}$};
  \node[gray,opacity=0.15,font=\fontsize{26}{26}\selectfont] at ($(b)+(7cm,-10.5cm)$) {$\bm{\exists}$};
  \node[gray,opacity=0.15,font=\fontsize{26}{26}\selectfont] at ($(b)+(8cm,-10.5cm)$) {$\bm{\exists}$};

\end{scope}

\node[gray,opacity=0.15,font=\fontsize{34}{34}\selectfont\bfseries,xscale=-1]
  at ($(a)+(16.43cm,-6.66cm)$) {L};
\node[gray,opacity=0.15,font=\fontsize{34}{34}\selectfont\bfseries,xscale=-1]
  at ($(a)+(-3.34cm,-6.66cm)$) {N};
\end{tikzpicture}
\end{table*}

\subsection{A Practical Tool for Lean-Based Verification and How It Tackles the Fidelity Gap}

In December 2026, we released a 
Lean-based  code-proof technology to support others wanting to use proof~\cite{meta2026codeproof}. 
This technology uses three levels of fidelity which we call `Breeze', `Flight' and `Cert'.

\begin{enumerate}

\item `Breeze' maps a program
directly into Leanified Hoare Logic~\cite{pichardie2026lhl}, with candidate specifications produced at
the same time and no assured translation artefact between production code and
model, so it is the `vibe ungrounded level' of Table~\ref{tab:assurance-grid}:
fast and effective for candidate bugs, which replay on the real code must then
settle. 

\item `Flight' uses a semantics for a particular program and checks it
against the program runtime through compiler conformance and mutation testing,
so it is `general-grounded' level fidelity according to Table~\ref{tab:assurance-grid}. 

\item  `Cert', for sequential C, rests on the
CompCert semantics  and is therefore the `cert' level fidelity according to Table~\ref{tab:assurance-grid}, 
with the frontend and the
Lean port among its remaining obligations. 
\end{enumerate}

The three modes offer a trade-off between speed and fidelity.
We will continue to develop  this technology, and will use compiler conformance testing (and research new techniques) to tackle the gaps, especially the fidelity gap.

\subsection{The Specification and Intention Gaps}
\label{sec:specification-gap}
\label{sec:intention-gap}

\begin{figure}[tp]
\centering
\begin{tikzpicture}[font=\scriptsize]
\def\Sell{(2.75,2.30) ellipse (2.55 and 1.90)}
\def\Iell{(2.55,2.35) ellipse (2.05 and 1.50)}
\def\Fell{(2.35,2.40) ellipse (1.55 and 1.10)}
\def\Rell{(5.40,2.20) ellipse (2.75 and 1.65)}
\def\Rect{(0,0) rectangle (8.4,4.6)}
\begin{scope}\clip \Rell; \fill[yellow!85,even odd rule] \Rect \Sell; \end{scope}
\begin{scope}\clip \Sell; \fill[blue!18,even odd rule] \Rect \Iell \Rell; \end{scope}
\begin{scope}\clip \Sell; \clip \Rell; \fill[blue!55,even odd rule] \Rect \Iell; \end{scope}
\begin{scope}\clip \Iell; \fill[red!22,even odd rule] \Rect \Fell \Rell; \end{scope}
\begin{scope}\clip \Iell; \clip \Rell; \fill[red!60,even odd rule] \Rect \Fell; \end{scope}
\begin{scope}\clip \Fell; \fill[green!14,even odd rule] \Rect \Rell; \end{scope}
\begin{scope}\clip \Fell; \clip \Rell; \fill[green!65] \Rect; \end{scope}
\draw[thick] \Rect;
\draw[very thick,green!45!black] \Fell;
\draw[very thick,dashdotted,blue!70!black] \Iell;
\draw[very thick,black!65] \Sell;
\draw[very thick,violet] \Rell;
\draw[ultra thick,dashed,black] (2.95,1.85) rectangle (7.50,2.50);
\node[green!40!black,font=\normalsize] at (1.15,2.80) {$\bm{F}$};
\node[blue!70!black,font=\normalsize] at (1.45,3.45) {$\bm{I}$};
\node[black!70,font=\normalsize] at (2.00,3.95) {$\bm{S}$};
\node[violet,font=\normalsize] at (6.60,3.30) {$\bm{R}$};
\node[anchor=north east,font=\normalsize,fill=white,fill opacity=0.85,text opacity=1,inner sep=1.2pt] at (7.44,2.44) {$\bm{E}$};
\foreach \n/\x/\y in {1/3.30/2.75,2/1.15/2.00,3/4.25/2.40,4/3.15/3.45,5/4.95/2.40,6/3.20/3.95,7/6.30/2.10,8/7.95/4.25}
  \node[font=\scriptsize\bfseries,fill=white,fill opacity=0.9,text opacity=1,inner sep=1.0pt] at (\x,\y) {\n};
\end{tikzpicture}
\caption{Where bugs can be found even though we have a checked proof of the specification. 
Sets of behaviours $F$, $I$ and $S$ are, respectively 
fully acceptable in production,
acceptable according to the engineers' intentions,
acceptable according to the specification as written.
$E$ is the set of behaviours that can be sampled by exploratory testing.
The four sets $F$, $I$, $S$ and $R$ are all conceptually infinite, whereas
the set $E$ is finite.
The figure shows gaps of omission that testing can find in regions labelled 3 and 5, 
and gaps that are currently not exploited by production in regions 4 and 6.
}
\label{fig:behaviour-sets}
\end{figure}
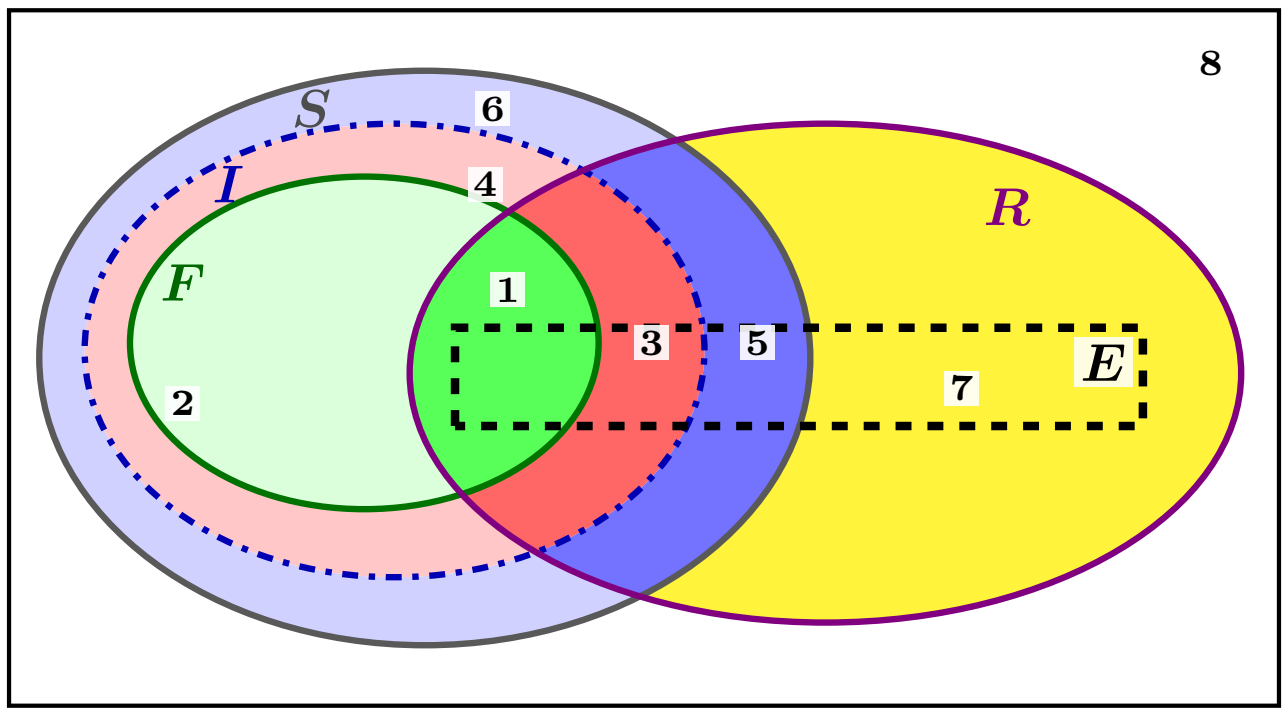

Figure~\ref{fig:behaviour-sets} illustrates the specification and intention gaps, and the bugs that they allow into production, even when there is a formal proof that has been checked.
There is a `specification gap' 
when the specification, as written, is not what the engineers intended: it may fail to
include something they wanted to include, which is an error of omission; or exclude
something they did not want to exclude, which is an error of commission; or both at once.
This gap is well known, and has been discussed in the literature (`does the spec say what we want?'~\cite{jackson2012software,lahiri:intent-formalization}).

The intention gap occurs when there is a mismatch between what is intended and what
production will, in fact, tolerate.
For example, the specification permits behaviour that production will not tolerate because
the engineer simply never {\em thought} to forbid it, which is an error of omission;
or it forbids behaviour that production would in fact have accepted, which is an error of
commission. 
To simplify the discussion we first focus solely on errors of omission in the specification (and in the intention underlying it).

We write $F$, $I$ and $S$ for the sets of {\em acceptable} behaviours,
according to production, intention and specification, respectively
and $R$, to capture the set of
behaviours the program can be  {\em observed} to exhibit. 
These four sets of behaviours partition
the overall space of behaviours into eight regions as follows.

\noindent
{\bf Regions in which there are no bugs:}
Five of the regions of behaviour contain no buggy behaviour in the current implementation. 
These are as follows:

\noindent
{\bf 1.} $F \cap R$: the program working. Behaviour it exhibits that production tolerates, and
that both the intention and the specification also permit.

\noindent
{\bf 2.} $F \setminus R$: acceptable behaviour this program never exhibits. 
A different
implementation of the same specification might produce misbehaviour, 
but it is impossible to observe this behaviour by executing the current implementation. 
Testing the program, as written, thus leaves this region unexplored. 
However, mutation testing can be used to explore it  (see Figure~\ref{fig:mutant-reach}).

\noindent
{\bf 4.} $(I \setminus F) \setminus R$: an intention gap this program does not exploit. 
No instrument, neither testing nor verification, applied to $P$ can reveal this gap.
Nevertheless, it does reflect a gap in understanding and it would be prudent to explore it.
Once again, mutation testing may be useful for that exploration. 

\noindent
{\bf 6.} $(S \setminus I) \setminus R$: a specification gap this program does not exploit.
As with the unexecuted intention gap, it may be useful to explore this gap using mutation testing, 
but it does not currently cause any bugs, by construction.

\noindent
{\bf 8.} Outside $S$ and outside $R$: behaviour the specification forbids and the program never
exhibits. 
This is arguably the only region that requires no further  attention.

\noindent
{\bf Regions in which there are bugs:}
Three of the regions allow buggy behaviours
(and two of these three allow bugs {\em even} when a proof has been certified as correct with respect to the specification). 
These are as follows:

\noindent
{\bf 3.} $(I \setminus F) \cap R$: the {\bf intention gap}: 
The specification permits misbehaviour and the intention was also, wrongly, to permit it.
This is the region that is likely to occasion the greatest level of surprise.
It is where the most potent bugs may reside, 
because they exploit precisely those behaviours that we did not even {\em believe} to be buggy 
until we encountered them in production, through testing.

\noindent
{\bf 5.} $(S \setminus I) \cap R$: the {\bf specification gap}: 
These are behaviours that we intended to forbid, but somehow the specification failed to do so.
This might be simply because a human wrote the specification and forgot to include this intended misbehaviour, or it might be because the specification was constructed by generative  AI.

\noindent
{\bf 7.} $R \setminus S$: 
This region can only contain bugs if the proof has not currently been certified correct.
Once we have a correctness proof, this is precisely the region of bugs that {\em is} excluded (so the program cannot produce this behaviour, because proof demonstrates Region 7 to be empty).
No amount of testing can exclude all bugs in this region; this is the supreme advantage of formal proof over testing for this particular class of bugs.
Therefore, this region becomes {\em empty} precisely when $R \subseteq S$, which is
also the moment when the proof goes through. 
Emptying this region of bugs, is the goal of both verification and testing, 
although in a world of prevalent proof, it is where proof reigns supreme.

In order to simplify the
Venn diagram, and with some loss of generality,
Figure~\ref{fig:behaviour-sets} considered only error of {\em omission}
in the specification and intention gaps.
That is, a scenario where the specification failed to say
that something should be excluded, so the set of permitted behaviours is too {\em large}.

Errors of {\em commission} are, of course, also possible. 
The specification  might inadvertently exclude behaviour that
production would have tolerated.
This is quite easily done.
For example, suppose we write  a specification that
fixes incidental details of one particular implementation. 
Then the resulting set of permitted behaviours is too
{\em narrow}.
Errors of omission yield {\em false negatives}:
behaviours certified to be correct according to the specification, 
yet production will not tolerate them.
An error of omission therefore allows bugs to slip through into production.
Errors of commission yield  {\em false
positives}: 
correct behaviours for which the proof will give counter examples that are false alarms.

Focussing on omission gaps\footnote{Later, 
in  Section~\ref{sec:precision-recall}, with Figure~\ref{fig:omission-commission}, 
we consider the more general case where the gaps can be errors of commission or omission  or both.
In this  general case, where the gap can arise from either or both, the gap can lead to false positives and false negatives.}, 
we can already identify the complementary nature of testing and verification.
Consider what behaviours each of testing and verification can reach. 
Everything the model can
express is reachable, in principle, both 
by proof {\em and} by testing.
Proof may miss some of what is reachable due to specification and/or intention gaps.
Testing inherently misses some part of every region in the behaviour space because it can only {\em sample}
from the (potentially infinite) set of production executions.
However, it can sample behaviours from the gap regions (which, by definition, lie beyond the reach of proof).

\subsection{The Temporal Gap}
\label{sec:temporal-gap}
The temporal gap is not a fifth kind of gap but a mechanism by which gaps open wider. 
Over time any of the four static gaps can open where it was closed, widen where it was already open, or open together with others.
We therefore speak of a `temporal model gap', a `temporal intention gap', and so on. 
A gap opened in this way cannot be closed once and for all, only re-closed, which is why it demands continuous vigilance (through testing); we need  continuous software engineering approaches~\cite{fitzgerald:continuous-se}.
In security, it has motivated requirements-driven adaptive security, in which protection must change as the system and its assets change~\cite{salehie:adaptive-security}.

A proof may have been correct, but the reality that it modelled changed since the proof landed, so the code now becomes incorrect with respect to reality, although it remains correct with respect to the proof. 
In particular, the axioms on which the proof rests will require extensive testing, to check that they fully align with reality, and equally importantly, that they {\em continue} to do so as reality changes.
This continuous testing is necessary because the world is continuously changing.

For example, a proof of correctness of code for handling interactions between European Union states could be correct on 
31st January 2020 at midnight CET. 
Yet that same code could easily become incorrect on 1st February 2020 at 1 AM CET\footnote{The Withdrawal Agreement that took the United Kingdom out of the European Union took effect
on  31st January 2020 at midnight CET~\cite{eu2020withdrawal}.}.
The code could become incorrect
without any change to the code or formal proof or any other aspect of the system; if the world changes and the software does not, then it is clearly the {\em software} that is at fault, not the {\em world} it models,  for ``nature cannot be fooled''~\cite{feynman1986personal}.
This EU example is an example of a temporal {\em intention} gap: only $F$ (what production will tolerate), has changed, 
thereby making our intention wrong when it was previously right.

A more mundane (and commonplace) example of this dependence on a changing world concerns proofs of middleware that rely on API calls to third-party software.
The organization which conducts the proof does so for code they control. 
However, that code may make calls to other code, 
owned and maintained by other organizations. 
This `third-party' code is outside the purview of the proof, by definition.

As a result, the organization seeking a correctness proof is forced to make assumptions about the behaviour of the third-party code. 
These assumptions are axioms in the proof. 
Such axioms should be the focus of extensive continuous testing. 
If the third-party organization changes the behaviour of their code (without updating the API) 
then the proof may remain correct, yet fail to {\em assure} the overall correctness of the system.

This is a temporal {\em model} gap: the third-party behaviour was never modelled, only assumed, and it is that unmodelled behaviour that has changed.
As a result, most organizations that rely on proof will also have to deploy continuous testing of third-party APIs.
This is part of the nature of the world of prevalent proof: 
we may only fully control (model, prove) our {\em own} domain, 
and we must make and continually test assumptions about its interface to the rest of the world, 
tracing which guarantees depend on each using  assumption traceability~\cite{nhlabatsi:causal-traceability}.

\subsection{How These Gaps Have Occurred in Practice}
\label{sec:gaps-in-practice}
Despite the relatively modest number of formally proved correct systems available to date, 
there have been multiple examples where software testing has complemented proof to reveal the kind of gaps described in this paper.
These examples highlight the fact that we should never confuse a `correctness proof' with `a complete assurance of correct behaviour'.
Keles also makes this point, arguing that every claim of formal verification
must come with a precise account of what is trusted, what is proven and what is not~\cite{keles:fv-not-verifiable}.

Table~\ref{tab:proof-gap-evidence} collects published
cases in which a proof was completed and a problem remained, grouped by the nature of the gap that
was responsible, in the same order in which we introduced the gaps above.

\begin{table*}[tp]
\centering
\caption{Documented cases in which a proof was completed and yet at least one of the gaps remained, grouped by the
nature of the gap responsible. 
Some of these may involve more than one gap, 
and not all of them were formally proved, 
but they do illustrate that 
the gaps we describe are possible in practice. }

\label{tab:proof-gap-evidence}
\scriptsize
\renewcommand{\arraystretch}{0.92}
\setlength{\tabcolsep}{4pt}
\setlength{\aboverulesep}{0pt}
\setlength{\belowrulesep}{0pt}
\setlength{\abovetopsep}{0pt}
\setlength{\belowbottomsep}{0pt}
\resizebox{\textwidth}{!}{%
\begin{tabular}{@{}>{\raggedright\arraybackslash}p{1.6cm} >{\raggedright\arraybackslash}p{1.8cm} >{\raggedright\arraybackslash}p{2.55cm} >{\raggedright\arraybackslash}p{2.85cm} >{\raggedright\arraybackslash}p{2.9cm} >{\raggedright\arraybackslash}p{2.6cm} >{\raggedright\arraybackslash}p{2.0cm}@{}}
\toprule
{\bf Nature of the gap} & {\bf Case} & {\bf What was proved} & {\bf What remained} &
{\bf Why that gap} & {\bf What found it} & {\bf Has it happened?} \\
\midrule
Model gap &
VIPER~\cite{kershaw:viper,mackenzie1991viper} &
In HOL, the `major state' model against the top-level functional specification; the `block model'
proof below it only partially. &
Any link from either model to the fabricated silicon, and the lowest level of the chain. &
Every object in the chain models the {\em design}, and the levels are VIPER's own. No toolchain
fix would carry to the next processor. &
Exercising the fabricated chip. &
Yes. \\
\midrule[1pt]
 &
seL4~\cite{klein2009sel4} &
Functional correctness of the C implementation against an abstract specification. &
The authors assume the correctness of the compiler, assembly code, boot code, management of
caches, and the hardware. &
Four of the five are inexpressible in the model, and what to abstract away was a choice about
this kernel. &
Subsequent testing of the real kernel. &
Yes. \\
\midrule[1pt]
 &
CompCert~\cite{compcert2020separate,yang2011csmith} &
Semantic preservation for the verified compilation passes, against a whole-program semantics. &
The rest of the compiler. Testing found previously unknown bugs in unproved parts, causing
silently incorrect code. &
The shortfall is a boundary drawn around part of one artefact. The machinery of proof was not at
fault: the proved passes were proved. &
Randomised differential testing. &
Yes. \\
\midrule[1pt]
 &
Rowhammer and GPUHammer~\cite{kim:rowhammer,lin:gpuhammer} &
Nothing was proved of the systems attacked. What matters is the assumption a proof would make:
that writing one memory location does not alter another. &
Repeated row access flips bits in adjacent DRAM rows, adversarially. Silent data corruption at
this scale is separately documented~\cite{dixit:silent-data-corruptions}. &
A memory model cannot {\em express} a flipped bit, so it is not unproved but inexpressible. The
repair is a less abstract model. &
Hardware experiment, not proof. &
Yes, for the model: the assumption is falsified in practice. We know of no published proof broken
by it {\em yet}. \\
\midrule[2pt]
Fidelity gap (proof checker) &
Lean kernel, Collatz~\cite{demoura2026postmortem} &
Apparently, a `sorry-free' Lean disproof of the Collatz conjecture~\cite{canavesi2021collatznetwork},
accepted by the kernel. &
Everything. The kernel itself had a soundness bug, so the proof established nothing. &
The content was at the right level of detail; the {\em adjudicating machinery} was wrong. The fix
repairs every Lean proof at once. &
The conclusion was implausible, which prompted investigation. An external verifier was later
built~\cite{hajdu2024lean4lean}. &
Yes. \\
\midrule[1pt]
 &
Coq kernel~\cite{sozeau2020metacoq} &
Nothing, until MetaCoq proved the type checker correct against a formal specification. &
Approximately one critical kernel bug per year had previously been found. &
The {\em proof checker itself} was unverified. The remedy generalises to every Coq development. &
Continued use and testing of the kernel. &
Yes. \\
\midrule[2pt]
Specification gap &
Anthropic and Theorem~\cite{anthropic:formal-verification-2026} &
That a program and its AddressSanitizer-instrumented counterpart behave the same, and that the
instrumented counterpart does not crash; hence no bug AddressSanitizer can expose. &
Memory safety. AddressSanitizer misses a write that leaves one buffer but stays inside the
enclosing structure, and use of a pooled temporary whose storage is still allocated. &
The formalised property {\em under}-constrains: it permits behaviour the authors did not intend
to. The intention was sound; the writing-down was weaker. &
Testing, in a subsequent independent audit of the specifications~\cite{focs:memory-safety-audit}. &
Yes. \\
\midrule[2pt]
Intention gap &
Needham-Schroeder~\cite{needham1978using} &
Nothing machine-checked. Mutual authentication was argued informally and accepted as such for
seventeen years. &
That the guarantee survives an adversary who is himself a legitimate principal. &
The threat model {\em is} the statement of intention. It characterised the adversary by its power
over the channel, not as a principal honest agents would willingly talk to. &
Lowe's interleaving of two protocol runs, in which the intruder is a user of the
network~\cite{lowe1995attack}. &
Yes, although the original analysis was informal argument, not machine-checked proof. \\
\midrule[2pt]
Temporal specification gap &
Amazon S3 ShardStore~\cite{bornholt:s3-shardstore} &
A key-value storage node, validated against reference models, under continuous feature
development. &
The continued relevance of the result: the reference models must track an evolving system, and each new version invalidates the previous validation. &
No artefact was wrong at the moment it was checked. What must hold moves. &
Reference models maintained by the engineering team itself and re-checked as the system
evolves. &
Yes, and engineered against. By contrast the European Union withdrawal example of
Section~\ref{sec:temporal-gap} is {\em hypothetical}. \\
\bottomrule
\end{tabular}
}
\end{table*}

\subsection{Precision and Recall == Completeness and Soundness}
\label{sec:precision-recall}
\label{sec:testing-reach}

In this section, we  illustrate the strong complementarity between testing and proof.
We show the connections between the concepts of precision and recall, which are
familiar to software engineers, and soundness and completeness, which are more
familiar to programming languages researchers.
With these four concepts, we can explore how each of the two techniques catches
bugs the other misses.

\noindent
{\bf Simplifying assumption about `do not know' outcomes}: 
In Subsection~\ref{sec:dnn} we consider `do not know' outcomes in more detail.
For simplicity, until then, we will assume that the instrument, whether it is testing or verification, never answers `do not know'.
When a test outcome would otherwise be a  `do not know' outcome
(either because the behaviour is never executed by any test or because it is executed but gives no outcome), 
this will be treated as deeming the behaviour to be correct.
When a verifier fails to give a correctness certificate, 
we will assume this means the behaviour is deemed incorrect 
(for every behaviour within the proof's scope, so that a single failed proof of a largely correct program raises many false alarms).
There are other possibilities, but these are the default interpretations that a practising software engineer would adopt.
That is, tests reveal faults, so when the test `does not know' we have to assume correct behaviour.
By contrast, verifiers attempt to guarantee the absence of faults,
so where no such correctness certificate exists, 
we have to assume there are still faults.

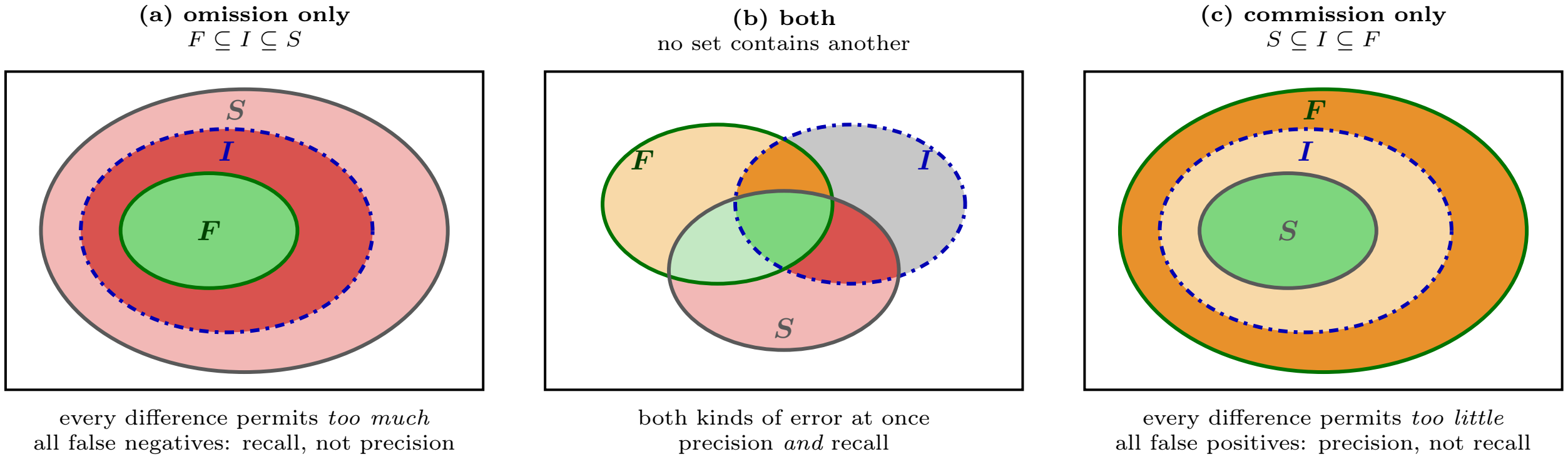
\begin{figure*}[t]
\centering
\resizebox{\textwidth}{!}{%
\begin{tikzpicture}[font=\scriptsize]
\definecolor{fneg}{HTML}{D9534F}\definecolor{fnegLt}{HTML}{F2B8B6}
\definecolor{fpos}{HTML}{E8912B}\definecolor{fposLt}{HTML}{F8D9A8}\definecolor{agree}{HTML}{7ED67E}
\definecolor{agreeLt}{HTML}{C3E8C3}
\begin{scope}[xshift=0cm]
  \def\Rf{(0,0.9) rectangle (5.4,4.5)}
  \def\Big{(2.7,2.7) ellipse (2.3 and 1.6)}
  \def\Mid{(2.5,2.7) ellipse (1.65 and 1.15)}
  \def\Sml{(2.3,2.7) ellipse (1.0 and 0.65)}
  \begin{scope}\clip \Big; \fill[fnegLt,even odd rule] \Rf \Sml; \end{scope}
  \begin{scope}\clip \Mid; \fill[fneg,even odd rule] \Rf \Sml; \end{scope}
  \begin{scope}\clip \Sml; \fill[agree] \Rf; \end{scope}
  \draw[thick] \Rf;
  \draw[very thick,green!45!black] \Sml; \draw[very thick,dashdotted,blue!70!black] \Mid;
  \draw[very thick,black!65] \Big;
  \node[font=\small\bfseries,green!25!black] at (2.3,2.7) {$\bm{F}$};
  \node[font=\small\bfseries,blue!70!black] at (2.5,3.60) {$\bm{I}$};
  \node[font=\small\bfseries,black!65] at (2.6,4.07) {$\bm{S}$};
  \node[anchor=south,align=center] at (2.7,4.62) {{\bf (a) omission only}\\$F \subseteq I \subseteq S$};
  \node[anchor=north,align=center] at (2.7,0.80) {every difference permits {\em too much}\\all false negatives: recall, not precision};
\end{scope}
\begin{scope}[xshift=6.1cm]
  \def\Rf{(0,0.9) rectangle (5.4,4.5)}
  \def\Fb{(1.95,3.0) ellipse (1.3 and 0.9)}
  \def\Ib{(3.45,3.0) ellipse (1.3 and 0.9)}
  \def\Sb{(2.7,2.25) ellipse (1.3 and 0.9)}
  \begin{scope}\clip \Sb; \fill[fnegLt,even odd rule] \Rf \Fb; \end{scope}
  \begin{scope}\clip \Sb; \clip \Ib; \fill[fneg,even odd rule] \Rf \Fb; \end{scope}
  \begin{scope}\clip \Fb; \fill[fposLt,even odd rule] \Rf \Sb; \end{scope}
  \begin{scope}\clip \Fb; \clip \Ib; \fill[fpos,even odd rule] \Rf \Sb; \end{scope}
  \begin{scope}\clip \Ib; \fill[black!22,even odd rule] \Rf \Fb \Sb; \end{scope}
  \begin{scope}\clip \Fb; \clip \Sb; \fill[agreeLt] \Rf; \end{scope}
  \begin{scope}\clip \Fb; \clip \Sb; \clip \Ib; \fill[agree] \Rf; \end{scope}
  \draw[thick] \Rf;
  \draw[very thick,green!45!black] \Fb; \draw[very thick,dashdotted,blue!70!black] \Ib;
  \draw[very thick,black!65] \Sb;
  \node[font=\small\bfseries,green!25!black] at (1.10,3.50) {$\bm{F}$};
  \node[font=\small\bfseries,blue!70!black] at (4.30,3.50) {$\bm{I}$};
  \node[font=\small\bfseries,black!65] at (2.70,1.60) {$\bm{S}$};
  \node[anchor=south,align=center] at (2.7,4.62) {{\bf (b) both}\\no set contains another};
  \node[anchor=north,align=center] at (2.7,0.80) {both kinds of error at once\\precision {\em and} recall};
\end{scope}
\begin{scope}[xshift=12.2cm]
  \def\Rf{(0,0.9) rectangle (5.4,4.5)}
  \def\Big{(2.7,2.7) ellipse (2.3 and 1.6)}
  \def\Mid{(2.5,2.7) ellipse (1.65 and 1.15)}
  \def\Sml{(2.3,2.7) ellipse (1.0 and 0.65)}
  \begin{scope}\clip \Big; \fill[fpos,even odd rule] \Rf \Sml; \end{scope}
  \begin{scope}\clip \Mid; \fill[fposLt,even odd rule] \Rf \Sml; \end{scope}
  \begin{scope}\clip \Sml; \fill[agree] \Rf; \end{scope}
  \draw[thick] \Rf;
  \draw[very thick,black!65] \Sml; \draw[very thick,dashdotted,blue!70!black] \Mid;
  \draw[very thick,green!45!black] \Big;
  \node[font=\small\bfseries,black!65] at (2.3,2.7) {$\bm{S}$};
  \node[font=\small\bfseries,blue!70!black] at (2.5,3.60) {$\bm{I}$};
  \node[font=\small\bfseries,green!25!black] at (2.6,4.07) {$\bm{F}$};
  \node[anchor=south,align=center] at (2.7,4.62) {{\bf (c) commission only}\\$S \subseteq I \subseteq F$};
  \node[anchor=north,align=center] at (2.7,0.80) {every difference permits {\em too little}\\all false positives: precision, not recall};
\end{scope}
\end{tikzpicture}
}

\caption{
Figure~\ref{fig:behaviour-sets} was restricted to errors of omission.
In this figure, we drop the set of production behaviours to focus on the three different kinds of error: omission, commission and a combination of the two.
These are the three ways in which the specification $S$, the intention $I$ and production
acceptability $F$ can intersect. 
As with
the previous version of the figure (Figure~\ref{fig:behaviour-sets}), 
the sets $F$, $I$, and  $S$ denote, respectively, 
the behaviours acceptable in production, the engineers' intention, and the specification as written.
The non-green regions denote gaps that lead to either unidentified bugs or false alarms on non-bugs.
We use colour to indicate gap severity as follows:
{\bf Green}: intended specified and accepted in production; the happy region.
{\bf Red}: False negatives. 
These are behaviours permitted by the specification, 
yet not acceptable in production.
This allows bugs into production, despite formal proof.
{\bf Amber}: false positives. 
These are behaviours, forbidden by the specification yet permitted in production.
Attempts to prove correctness according to the specification will yield false alarms, inhibiting proof, but will not allow bugs into production.
{\bf Grey}: behaviours the engineers genuinely intended to permit, 
but were not written in the specification and are not allowed by production. 
These denote misunderstandings that are currently harmless, but could become red or amber when the code changes.
{\bf White}: behaviours not permitted by specification, intention, or production.
}
\label{fig:omission-commission}
\end{figure*}

In general, specification and intention gaps can be errors of commission or omission or both.
Figure~\ref{fig:omission-commission} shows the three possibilities.
Whether we get a false positive or a false negative using the instrument of proof or testing depends on the nature of the gap:

\noindent
{\bf 1. Omission only:} we fail to exclude something important, so each set permits too much and
  $F \subset I \subseteq S$. 
  As a result of omission, proof (and also specification-based testing) can yield a {\em false negative:} a  behaviour that is
  certified correct, yet will be regarded as a bug in production. 
An omission gap therefore reduces bug recall, and any certificate issued will be {\em unsound}, if the program exhibits behaviour in the gap. 
  This  situation is depicted in
  Figure~\ref{fig:omission-commission}(a).

\noindent
{\bf 2. Commission only:} we wrongly exclude an innocent behaviour, so each set permits too little: 
  $S \subseteq I \subset F$. As a result of an error of commission, proof may lead to a {\em false positive:} a  behaviour that would not be regarded as a bug in production, yet which will prevent proof and be deemed to be a counter example according to the specification. 

  A commission gap therefore reduces precision.
If the program exhibits behaviour that the specification wrongly forbids, a certificate of correctness that should have been producible will be {\em withheld} 
  due to a bug that does not exist, so that  the verifier is 
  {\em incomplete}.
  This  situation is depicted in
  Figure~\ref{fig:omission-commission}(c).

\noindent
{\bf 3. Both:} with both errors of omission and commission in the specification, we lose both precision and recall, and the resulting verifier is neither sound nor complete,
if the program exhibits behaviour in both kinds of gap.   This  situation is depicted in
  Figure~\ref{fig:omission-commission}(b).

Proof technologies aim to be sound.
However, we need to be a little careful to clarify what we mean by soundness.
A more precise statement would be that proof technologies aim to be sound {\em at the model level}.
This means that when a claim is certified, the claim is true at the model level.
However, as we saw in the discussion on gaps, this does not mean there will be no bugs in production;
all proof technologies can be vulnerable to {\em unsoundness} at the
production level, with respect to some particular concrete interpretation.

Table~\ref{tab:levels-sound-complete} sets out what soundness and
completeness mean at the model level and the production level. 
This clarifies how each relates to recall and precision.
We can only speak of true/false positives/negatives when an instrument makes a {\em claim}.
A `positive' is a claim that the behaviour is incorrect (buggy). 
A `negative' is a claim that the behaviour is correct (no bugs).

Testing makes claims about individual executions.
A test that is executed and fails constitutes a claim that this test execution reveals a  bug (a positive). 
A test that is executed and passes constitutes a claim that the tested behaviour is acceptable (a negative).
By contrast, proof makes claims about entire sets of executions.
A correctness certificate from proof constitutes a claim that every behaviour within the proof's scope is acceptable.
It is  therefore a negative judgement on {\em every} one of the behaviours within the proof's scope.
A counterexample is a  claim that a particular behaviour is buggy (a positive).
In this way both `instruments' (testing and verification) are assessments over behaviours.
By narrowing scope to finer  granularity, we can allow proof to cover arbitrary scope.

The level of abstraction can be any model level in the chain of abstractions.
We define false positive, true positive, false negative and true negative with respect to a specific level $L$.
\begin{enumerate}
\item {\bf A false positive} at level $L$ means that an alarm has been raised on a behaviour that is entirely unproblematic at level $L$.
For proof, under our simplifying assumption (to focus on errors of omission), this includes every acceptable behaviour within the scope of a proof that fails to go through.
\item {\bf A true positive}  at level $L$ means that an alarm has been raised correctly on a behaviour that is buggy at level $L$.
\item {\bf A false negative} at level $L$ means that a behaviour that is buggy at level $L$ receives no alarm.
For testing, the behaviour was executed and the test passed, or, under our simplifying assumption, was never executed or gave no verdict; for proof, it lies within the scope of the proved correctness certificate.
\item {\bf A true negative} at level $L$ means that a behaviour that is acceptable at level $L$ receives no alarm.
For testing, the behaviour was executed and the test passed, or, under our simplifying assumption, was never executed or gave no verdict; for proof, it lies within the scope of the proved correctness certificate.
\end{enumerate}

If there are no bugs, then recall is undefined (due to division by zero). 
Recall is an information retrieval concept, and it was neither  intended nor designed  for a classification problem where the thing to be classified does not exist. 
Similarly, if there are no alarms, precision is undefined (due to division by zero).
We cannot define the precision of an instrument that never identifies a single candidate issue.

These are important observations in a world of prevalent proof 
because we might hope that there will, ultimately,  be no bugs and also consequently no alarms.
However, from a theoretical and definitional standpoint, 
these are special cases; in the limit, there will be no bugs, and that's the desired endpoint. 
Nevertheless, to reach that point we will have necessarily   passed through a sequence of states in which there {\em were} bugs and there were, consequently alarms raised.

In such states where there are bugs and alarms, we can state the correspondence between precision and recall on the one hand, and completeness and soundness on the other:
If there is at least one bug, 
then soundness corresponds to a recall of 1.0. 
If there is at least one alarm, 
then completeness corresponds to a precision of 1.0.

\subsubsection{What Happens When Testing or Proof Responds `Do Not Know'}
\label{sec:dnn}
In this subsection we now  lift the simplifying assumption (made at the start of Section~\ref{sec:precision-recall}), 
under which a test that answers `do not know'  deems  the behaviour correct, 
and a verifier that gives no certificate deems it incorrect.
Let us now consider a case where both testing and verification instruments can respond `do not know' as an outcome distinct from raising alarm or claiming a behaviour is innocent.

A `do not know' outcome is neither a positive nor a negative: it makes no claim, raising no alarm and claiming no correctness certificate.
As we show in this section, the precise relationship between precision and recall on the one hand and completeness and soundness on the other hand breaks down when we allow do not know outcomes.

For testing, every behaviour that is never executed is an implicit `do not know'.
Also, `do not know' is a possible outcome for testing when a test {\em is} executed,
but the test infrastructure that executes the test cannot return a verdict.
This may happen because, for example,
the test infrastructure is broken,
or because a test is skipped
or fails to build,
as is known to happen in practice~\cite{mhpohss:harden}.
The two differ only in their visibility to the engineer:
a test that is executed but for which we cannot return a verdict is a form of `known unknown'~\cite{rumsfeld2002unknowns}.
It can be fixed and rerun.
By contrast, engineers might not even be aware of behaviours that are never executed by any test.
Such `never executed do not know' cases are essentially a form of `unknown unknown'~\cite{rumsfeld2002unknowns}.

The `do not know' outcome is also, by design, inherently a possible outcome for any proof technology.
For proof, `do not know' is a single answer about every behaviour within the proof's scope,
and so it is a `do not know' for each and all of these behaviours.

In Information Retrieval, precision and recall are traditionally defined in terms of true and false positives and negatives~\cite{manning2008ir}.
Precision is the proportion of alarms that are correct, $TP / (TP + FP)$.
Recall is the proportion of all of the things we are trying to recall (in our case, bugs) 
that are actually recalled, and is traditionally written $TP / (TP + FN)$.

The denominator for recall is thus supposed to record the total number of bugs present.
When every behaviour is judged (i.e., there are zero  `do not know' outcomes), this total is simply $TP + FN$.
This is the normal case with information retrieval definitions.

However, a bug for which the instrument responds with `do not know' is, by its nature, 
neither a true positive nor a false negative because the instrument refuses to make any verdict.
Therefore,  once we allow the instrument to respond with `do not know', 
the simple sum $TP + FN$ no longer serves as a means of counting the number of real bugs in the system.
We therefore define the number of bugs present, $B$, to be $B = TP + FN + B_U$,
where $B_U$ is a new term introduced to denote the number of buggy behaviours 
for which the instrument responds with a  `do not know' answer.

Recall is therefore defined as $TP / B$: the proportion of bugs which are recalled, as before, but now taking into account the correct computation of the true number of bugs in the system.
There may also be correct behaviours for which the instrument answers `do not know', 
so we need a fresh term to denote these as well. 
We write $C_U$ for the number of behaviours that are correct, yet for which the instrument answers `do not know'.

Now, the denominator for precision is $TP + FP$.
It counts only the alarms that the instrument actually raises, 
so precision does not mention $C_U$.
Nevertheless, we want to have a term to define all of the important properties so we need $C_U$ as well as $B_U$.
As we shall see, in order to define completeness in the presence of `do not know' answers,
we also need  the explicit representation of $C_U$.

The six cases are as follows.
\begin{center}
\small
\begin{tabular}{@{}lccc@{}}
\toprule
 & {\bf Alarm} & {\bf Claim correct} & {\bf Do not know} \\
\midrule
{\bf Buggy} & $TP$ & $FN$ & $B_U$ \\
{\bf Correct} & $FP$ & $TN$ & $C_U$ \\
\bottomrule
\end{tabular}
\end{center}

At a fixed level of abstraction, soundness means $FN = 0$. No buggy behaviour is claimed correct.
Completeness means $FP + C_U = 0$. Every correct behaviour is claimed correct, with none alarmed and none left as `do not know'.

For both instruments (testing and verification),
a `do not know' outcome on an acceptable behaviour will reduce completeness,
and on a buggy behaviour will reduce recall.
Nevertheless, a `do not know' outcome will contribute neither false positives nor false negatives for the
given level of abstraction at which the claim is (not) made.

For testing, sampling therefore shows up as `do not know', not as false negatives: a test suite
with a correct oracle makes no false claims about the executions it runs, but leaves most
behaviours unjudged, and it is these unjudged bugs that (dramatically) reduce its recall.

Soundness means that there are no false negatives: every claim of acceptability is true.
Soundness is thus unaffected by a `do not know' outcome.
This is precisely where the correspondence between soundness and recall breaks down due to `do not know' outcomes being treated as a special `third value': the two coincide only when no buggy behaviour is left unknown ($B_U = 0$) and there is at least one bug.
Soundness concerns only the claims the instrument makes, and so corresponds to recall over the judged behaviours, $TP/(TP+FN) = 1.0$;
recall over all of the bugs present, $TP/B$, is lowered further by every bug left as `do not know'.

Soundness is therefore necessary for a recall of 1.0, but not sufficient.

The dual observation also holds.
Completeness gives precision 1.0 when at least one alarm is raised, because $FP = 0$.
But precision 1.0 is not sufficient for completeness.
Correct behaviours may still be left as `do not know', so $C_U$ can be positive while precision stays 1.0.
An instrument that often times out can therefore have perfect precision when it does raise alarms, and will therefore be incomplete.

The exact connections in the presence of `do not know' outcomes are these:
If $B_U = 0$ and there is at least one bug, then soundness and a recall of 1.0 are equivalent.
If $C_U = 0$ and at least one alarm is raised, then completeness and a precision of 1.0 are equivalent.
The  `at least one alarm' constraint matters, because an instrument that raises no alarms will have an  undefined precision value (due to division by zero).

A set of tests is {\em vacuously} sound if it is never executed.
A proof system is {\em vacuously} sound if it always responds `do not know'.
In both cases precision is undefined, since no alarm is raised ($TP + FP = 0$),
and recall is zero if there are bugs ($B > 0$), since $TP = 0$.
Soundness alone is therefore trivially achievable:
an instrument that raises an alarm on every behaviour is also sound,
and has perfect recall (provided there is at least one  bug to recall; see below).
However, such an instrument also refuses every acceptable behaviour, 
and so is maximally incomplete, and its precision falls to the proportion of behaviours that are buggy.
Conversely, an instrument that certifies every behaviour is trivially complete, but maximally unsound.

Finally, consider a perfectly correct program.
Since it is perfectly correct, it contains no bugs ($B = 0$).
For such a program, recall is undefined (division by zero), whatever the instrument does, since there is nothing to recall.
Precision is undefined whenever the instrument raises no alarm, whether because it assesses everything as correct or because it always responds `do not know' ($TP + FP = 0$).
An instrument that raises an alarm on every behaviour of a perfect program has precision zero, since every alarm is false.
In general, precision is defined as soon as the instrument raises at least one alarm, correct or not.

\begin{table*}[tp]
\centering
\caption{Soundness and completeness at the model level and at the production level, and their
relationship to recall and precision. 
The model level is the sense in which programming
languages researchers usually use the terms; the production level is the sense in which the
gaps of Section~\ref{sec:testing-will-always-be-needed} matter for practicing software engineers.
$B_U$ and $C_U$ are the buggy and correct behaviours for which the instrument (testing or verification) outcome is `do not know'.}
\label{tab:levels-sound-complete}
\footnotesize
\setlength{\tabcolsep}{4pt}
\renewcommand{\arraystretch}{1.1}
\begin{tabular}{@{}>{\raggedright\arraybackslash}p{0.15\textwidth} >{\raggedright\arraybackslash}p{0.39\textwidth} >{\raggedright\arraybackslash}p{0.40\textwidth}@{}}
\toprule
 & {\bf Model level} & {\bf Production level} \\
\midrule
{\bf Soundness}, which corresponds to {\bf no false negatives} ($FN = 0$, and to recall of 1.0 only when $B_U = 0$) &
The program is proved to satisfy its specification in terms of the model. No model-level failure is
certified by the proof, and every certified claim is true at the model level. 
All bug-free proof technologies are designed to be sound by construction.  &
A {\em certified} behaviour can fail in production only through a false negative at the production level.  
Such false negatives occur when there is a gap of omission at any of the four levels: model, fidelity,
intention, and/or specification. 
Any such gap of omission means we lose soundness at the production level.
It also causes a lowering of the recall.\\
\midrule
{\bf Completeness} ($FP + C_U = 0$), which implies {\bf precision of 1.0} when at least one alarm is raised (but not conversely, since $C_U$ lowers completeness without affecting precision) &
Everything true of the model can be proved. 
Undecidability, tool limitations and finite effort
mean that completeness cannot be guaranteed in general.
There are three outcomes, including `do not know', which raises no alarm,
so $C_U$ reduces completeness and $B_U$ reduces recall (at model and production levels), while precision does not count $C_U$. &
Production-level completeness also inherits any model-level incompleteness. 
It further allows additional incompleteness through gaps of commission.
A gap of commission refuses a program that production would accept, which is a false alarm and so also lowers precision.
\\
\bottomrule
\end{tabular}
\end{table*}

\subsubsection{Model Gaps at Different Levels of Abstraction}
A model gap can lead to bugs in production for which the model-level proof nevertheless
holds.
In some sense, this is a loss of soundness (respectively recall).
However, it is only a loss of soundness at the production level, {\em not} at the model level.
These bugs do not constitute a loss of soundness at the model level, 
because proof is constructed purely in terms of the model abstraction.
Assuming only model gap, then the proof is correct ({\em is} sound) at the model level of abstraction.
The proof certifies claims that the {\em model-level} behaviours satisfy the model-level
specification. 
The proof is sound with respect to that claim.

Nevertheless, there are bugs at the production level, because the model gap means that the claim does not hold at the production level.
The model-level specification cannot express a more concrete-level production requirement.
When speaking of recall, we should therefore clarify whether we mean recall {\em at the model level} or recall {\em at production level}.
Recall at the model level may be 1.0, 
yet recall at the production level will typically be lower than 1.0.
If there is no model gap, judgements at the model level and at the production level agree, and so recall at the two levels coincides; it is the model gap that allows them to differ.

This observation about recall at abstract model and concrete production level clarifies the difference between
the model gap and the fidelity gap.
A model gap can lead to a reduction in both recall and precision (at the production level), 
but it can never make a proof certificate
itself false; with only a model gap, we will never prove things that are untrue.
By contrast, a fidelity gap can lead to reductions in precision and recall and, additionally, can make the guarantee we {\em think} the proof gave us about production  false (even though the theorem itself remains true in the formal notation in which it is proved correct).
Only a soundness bug in the proof checker itself can make the certificate itself false: then we may end up proving things which are simply not true.

\subsubsection{Mutation Can Be Used to Explore Non-Production Regions}
Testing is the only technique that can reveal gaps of omission and commission in the intention and specification, thereby helping drive up precision and recall, and contributing to the overall soundness and completeness.
Nevertheless, testing the program, as it stands, is confined to behaviours exhibited by the current version of the program.
This means we cannot explore all gaps such as gaps in the intention that are not exploited by the current 
version of the program/system in production.

This is a pity because these are some of the most pernicious gaps.
If we have an incorrect intention, then it is a misunderstanding 
that might have an impact long after the details have been forgotten.
As such, an unexploited intention gap is a potent `hostage to fortune'.

Fortunately, we can use mutation testing to probe this potential gap in understanding, 
even when the current version of the system does not exploit it.
Mutating the program gives $P'$, whose real behaviours $R'$ satisfy
$R' \not\subseteq R$, 
so the union over mutants covers a {\em neighbourhood} of $R$. 
This is
how regions 4 and 6 in Figure~\ref{fig:behaviour-sets} become reachable; 
the gaps that the current program happens not to exploit
and that neither proof nor testing of $P$ can touch.

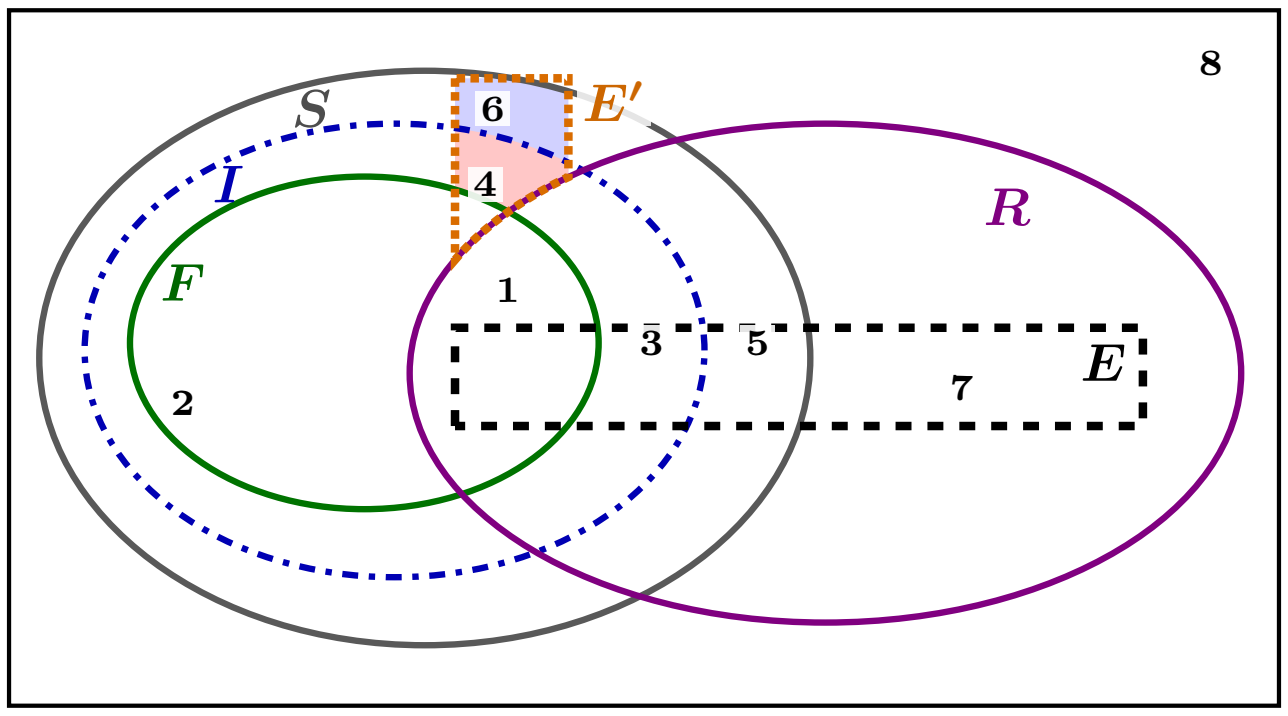
\begin{figure}[tp]
\centering
\begin{tikzpicture}[font=\scriptsize]
\def\Sell{(2.75,2.30) ellipse (2.55 and 1.90)}
\def\Iell{(2.55,2.35) ellipse (2.05 and 1.50)}
\def\Fell{(2.35,2.40) ellipse (1.55 and 1.10)}
\def\Rell{(5.40,2.20) ellipse (2.75 and 1.65)}
\def\Rect{(0,0) rectangle (8.4,4.6)}
\begin{scope}\clip (2.95,4.15) -- plot[domain=2.95:3.70,samples=40] (\x,{2.2+1.65*sqrt(1-((\x-5.4)/2.75)^2)}) -- (3.70,4.15) -- cycle; \fill[blue!18] \Sell; \fill[red!22] \Iell; \fill[white] \Fell; \end{scope}
\draw[thick] \Rect;
\draw[very thick,green!45!black] \Fell;
\draw[very thick,dashdotted,blue!70!black] \Iell;
\draw[very thick,black!65] \Sell;
\draw[very thick,violet] \Rell;
\draw[ultra thick,dashed,black] (2.95,1.85) rectangle (7.50,2.50);
\node[green!40!black,font=\normalsize] at (1.15,2.80) {$\bm{F}$};
\node[blue!70!black,font=\normalsize] at (1.45,3.45) {$\bm{I}$};
\node[black!70,font=\normalsize] at (2.00,3.95) {$\bm{S}$};
\node[violet,font=\normalsize] at (6.60,3.30) {$\bm{R}$};
\node[anchor=north east,font=\normalsize,fill=white,fill opacity=0.85,text opacity=1,inner sep=1.2pt] at (7.44,2.44) {$\bm{E}$};
\foreach \n/\x/\y in {1/3.30/2.75,2/1.15/2.00,3/4.25/2.40,4/3.15/3.45,5/4.95/2.40,6/3.20/3.95,7/6.30/2.10,8/7.95/4.25}
  \node[font=\scriptsize\bfseries,fill=white,fill opacity=0.9,text opacity=1,inner sep=1.0pt] at (\x,\y) {\n};
\draw[line width=1.6pt,densely dotted,orange!85!black] (2.95,4.15) -- plot[domain=2.95:3.70,samples=40] (\x,{2.2+1.65*sqrt(1-((\x-5.4)/2.75)^2)}) -- (3.70,4.15) -- cycle;
\node[orange!80!black,font=\normalsize,anchor=west,fill=white,fill opacity=0.85,text opacity=1,inner sep=1pt] at (3.75,4.0) {$\bm{E'}$};
\end{tikzpicture}
\caption{Testing with mutants extends the reach of testing beyond the current program's possible behaviours.
The dashed rectangle $E$ is the behaviour that testing the current program samples, 
whereas $E'$ is the additional behaviour reachable by mutation testing.}
\label{fig:mutant-reach}
\end{figure}

Figure~\ref{fig:mutant-reach} illustrates this.
Testing the current program can only ever reach behaviours inside $R$, within the sample, $E$.
This is the region that
production executes and testing can reach using sampling.
Testing mutants of the program adds $E'$; behaviour that lies outside $R$ altogether.
This allows testing to reach into
regions 4 and 6. 
These regions are respectively the intention and specification gaps that the current program does not exploit.
However, they are problematic regions because they represent potentially important aspects we forgot to specify, and even more worrying, aspects of potential future behaviours that we intended to allow, but should not.

Each gap is a misunderstanding, or a mis-specification, lying in wait for some unsuspecting future change.
Nothing in the current behaviour will reveal it.
Proof cannot find these gaps, because the specification permits them. 
Testing the {\em current} program
also cannot find them, because the current version of the program can never exhibit these behaviours.
Mutation testing is the {\em only} technique that can explore them before they are triggered.
This makes the search for mutants that reach regions 4 and 6
a highly important (yet largely unexplored) direction for mutation testing research.

Most traditional mutants will prove to be uninteresting, 
because they fall outside $S$ and the proof simply fails. 
The interesting mutants are those for which $R'$ reaches behaviour inside the specification $S$ 
but outside the currently accepted behaviours $F$, that is, $R' \cap (S \setminus F) \neq \emptyset$.
Much more research is needed on mutation testing to explore this potential

\subsection{If We Had Exhaustive Testing}
In general, exhaustive testing is clearly impossible, because it would require infinitely many
test cases.
Nevertheless, it is worth allowing ourselves the thought experiment to consider\footnote{Readers who prefer something more concrete and believable, could choose to consider an embedded system that uses a sub-Turing subset of the programming language~\cite{barr2019subturingislandswild}: it
has no loops and only finitely many behaviours, so that it could
genuinely be tested exhaustively.} a mythical exhaustive testing instrument and compare it with proof, model checking and testing.
In general, there are three levels at which all testing (including exhaustive) might be conducted:

\noindent
{\bf 1. Testing with respect to the specification.}
When it is exhaustive, this form of testing {\em is} proof, and it inherits the specification gap exactly as proof
does.
It is only because exhaustive testing is, in general, impossible that we have proof in the first place.

\noindent
{\bf 2. At the model level.}
At the model level, testing is restricted to the observations that the model allows, but not necessarily what the specification considers valid.
If it is also exhaustive, it establishes model-level properties of the program by
enumeration, and it inherits the model gap exactly as proof does.
Exhaustive model level testing suffers from the model gap, but neither the specification nor intention gap.

\noindent
{\bf 3. At the production level.}
At the production level, testing observes production directly.
Exhaustive production level testing would not suffer from any of the four `static' gaps; only the temporal mechanism can reopen them, after the testing is done.

If we had exhaustive testing at the production level of abstraction, 
we would escape all gaps completely.
We typically do not, and that is why we use proof.
Even with practical testing, which is limited to sampling, we can probe these gaps to support proof, 
which otherwise would be unreachable.
The mythical exhaustive testing at the production level 
is the best possible instrument of assessment, but sadly is usually infeasible. 
It is the upper bound of what can be achieved with practical testing.
Exhaustive testing at production level would have no static gaps at all.
Although exhaustive testing is generally not feasible, even with sampling, 
testing at the production level can yield insight into all four of the static gaps helping us overcome their impact on correctness.

\subsection{The Prime Example;  a Simple  Illustrative Scenario}
\label{sec:prime-example}
To make this discussion more tangible, 
we construct a simple scenario that allows us to illustrate 
the ways in which we might experience production bugs, despite having a fully checked formal proof.
This scenario also illustrates the way in which testing works in concert with proof and specification updates to ameliorate these problems.

\begin{table*}[tp]
\centering
\setlength{\aboverulesep}{0pt}\setlength{\belowrulesep}{0pt}
\caption{{\bf The prime Example}: episodes from the development of a simple program that prints a prime number on
a sheet of white paper. 
The specification column shows the specification at that moment.
}
\label{tab:prime-timeline}
\footnotesize
\renewcommand{\arraystretch}{0.80}
\setlength{\tabcolsep}{3pt}
\resizebox{\textwidth}{!}{%
\begin{tabular}{@{}r >{\raggedright\arraybackslash}p{2.3cm} >{\centering\arraybackslash}p{2.15cm} >{\raggedright\arraybackslash}p{2.0cm} >{\raggedright\arraybackslash}p{6.65cm} >{\raggedright\arraybackslash}p{2.05cm} >{\centering\arraybackslash}p{1.3cm}@{}}
\toprule
& {\bf Event} & {\bf Printed sheet of output} & {\bf Specification} & {\bf What the stakeholders have to say about this event}
& {\bf Gap, uncovered by the event} (Sec.~\ref{sec:testing-will-always-be-needed}) & {\bf Behav\-ioural region} (Fig.~\ref{fig:behaviour-sets}) \\
\midrule
1 & Test run.
  & $42$ & $v_1$
  & {\bf Engineer:} `$42$ is not prime, that is a bug.'\newline {\em Caught by proof.}
  & --- & 7 \\
\midrule
2 & Fix {\bf the code}; re-prove.
  & --- & $v_1$
  & {\bf The team:} `Proved correct, we are happy.'
  & --- & --- \\
\midrule
3 & Another run.
  & $17$ & $v_1$
  & {\bf Engineer:} `Prime, good.'
  & --- & 1 \\
\midrule
4 & Another run.
  & $\mathrm{e}$ & $v_1$
  & {\bf The team:} `We obviously meant it must not error.'
  & specification, {\em omission} & 5 \\
\midrule
5 & Repair {\bf the specification}; re-prove.
  & --- & $v_2 = v_1 +$ must not error
  & {\bf The team:} `Now it is right.'
  & --- & --- \\
\midrule
6 & Two more runs.
  & $5$, $3$ & $v_2$
  & {\bf Engineer:} `Fine.'
  & --- & 1 \\
\midrule
7 & Another run.
  & $2$ & $v_2$
  & {\bf Engineer:} `I thought primes had to be odd.'\newline $2$ is the special case. {\em A false alarm.}
  & --- & 1 \\
\midrule
8 & Another run.
  & $1$ & $v_2$
  & {\bf The team:} `Is $1$ prime?' Debate.
  & intention, {\em omission} & 3 \\
\midrule
9 & Repair {\bf the intention}; re-prove.
  & --- & $v_3 = v_2 + 1$ is not prime
  & {\bf The team:} `Settled.'
  & --- & --- \\
\midrule
10 & Two more runs.
  & $7$, $13$ & $v_3$
  & {\bf Engineer:} `Fine.'
  & --- & 1 \\
\midrule
11 & Another run.
  & blank & $v_3$
  & {\bf The team:} `Has the printer run out of ink?'
  & model & --- \\
\midrule
12 & Check printer toner.
  & --- & $v_3$
  & {\bf The team:} `Let us {\em test} whether there is toner.'\newline The test reports toner.
  & --- & --- \\
\midrule
13 & Run again, twice.
  & blank & $v_3$
  & {\bf The team:} `Insanity is doing the same thing three times, expecting a different outcome.'
  & --- & --- \\
\midrule
14 & Replace printer toner.
  & blank & $v_3$
  & {\bf The team:} `Let us {\em verify} it instead, by fitting a new cartridge.'\newline {\em True by construction, not by observation.}
  & --- & --- \\
\midrule 15 & Check API call.
  & blank & $v_3$
  & {\bf Junior engineer:} `On white paper the number is invisible.'\newline The API default is now white.
  & temporal model & --- \\
\midrule 16 & Update API usage.
  & $7$ & $v_3$
  & {\bf Junior engineer:} `\texttt{set\_default\_colour(\allowbreak colour=black)} stops us relying on a default we never owned.'
  & --- & 1 \\
\midrule 17 & Extend {\bf the model} and the specification; re-prove.
  & $13$ & $v_4 = v_3 +$ black ink
  & {\bf The team:} `Now it says what we meant, and there are no bugs \ldots\ until the next API change.'
  & --- & 1 \\
\midrule 18 & Change ink to red. {\em The proof fails.}
  & $7$ & $v_4$
  & {\bf Engineer:} `The proof is refusing a program that works.'
  & intention, {\em commission} & --- \\
\midrule 19 & Customer prefers red.
  & $7$ & $v_4$
  & {\bf Customer:} `We actually prefer red, it is our brand.'
  & intention, {\em commission} & --- \\
\midrule 20 & Weaken {\bf the intention} and the specification.
  & $7$ & $v_5 = v_3 +$ black, dark blue, dark green or red
  & {\bf The team:} `We wrote black when we meant readable.'\newline The first repair that {\em removes} a constraint.
  & --- & --- \\
\midrule 21 & Crimson rejected. {\em The proof fails.}
  & $7$ & $v_5$
  & {\bf Customer:} `Crimson is perfectly readable.'
  & specification, {\em commission} & --- \\
\midrule 22 & Weaken {\bf the specification} again.
  & $7$ & $v_6 = v_3 +$ sufficient contrast
  & {\bf The team:} `We listed colours when we meant a property.'
  & --- & --- \\
\midrule 23 & Request a large prime.
  & $-2147483648$ & $v_6$
  & {\bf Engineer:} `The proof says prime. The sheet says otherwise.'\newline The counter overflowed; the model gave C's \texttt{int} the unbounded naturals.
  & fidelity & --- \\
\midrule 24 & Repair {\bf the translation}; re-prove.
  & $13$ & $v_6$
  & {\bf The team:} `That repair fixes every proof we write in this language, not just this program.'
  & --- & 1 \\
\bottomrule
\end{tabular}
}
\end{table*}

Consider a simple program whose sole simple job is to print a prime number on a sheet of paper.
It uses a
third party printing interface. 
Table~\ref{tab:prime-timeline} follows the software engineering team through a sequence of events, one per row as they seek to use proof and testing to increase the assurance that the program 
works reliably in production.
This simple example allows us to speak to the very title of this paper: 

\begin{quote}
``{\it How software will get so reliable with proof}''
\end{quote}

Perhaps a slightly more accurate title might have been 
\begin{quote}
``{\it How software will get so reliable with proof and testing}''
\end{quote}

In our scenario both proof and testing  help to reduce production bugs and misunderstandings.
However, at no point is the team able to stop and say for sure 
that they are sure there are no  remaining bugs in production, even for this simplest of systems.

The journey starts with the obvious specification, which we call $v_1$: 

\begin{quote}
The program prints a prime
number on a sheet of paper. 
It can print {\em any} prime number that meets the following definition:
A prime number is a natural number whose only natural-number divisors are $1$ and itself.
\end{quote}

The engineers vibe an implementation and   also a proof of correctness with respect to the specification.
They first execute the program once.
The printed sheet shows $42$. 
Nobody needs to argue about this: $42$ is clearly not prime, and the specification
forbids it, so the behaviour is in $R \setminus S$ and lies in Region~7 of Figure~\ref{fig:behaviour-sets}. 
When they attempt to prove the theorem that the specification captures about the program, the proof fails.
This is the region
that proof would prohibit, so the attempt to prove duly catches the bug (as did testing). 

The engineers fix the code and after the fixes, the proof now goes through. 
It has been fully checked, and so we know that the program satisfies the specification (and that, as a result, Region~7 of Figure~\ref{fig:behaviour-sets} must now be empty). 
The engineers know they should continue testing, even after proof, so they continue executing the program.
The next sheet that appears shows $17$.
So far so good; the program appears to be working.
This comes as no surprise, since they have a proof that it meets the specification.

The next sheet on the printer shows the letter `e'.
At first, the engineers wonder whether Euler's (aka Napier’s) constant (approximately 2.7182) might be a prime number according to the specification.
However, when they check the specification, they see that the specification specifically requires that a prime number has to be a {\em natural} number, 
and they observe that the output letter `e' is not even a number, let alone a natural one.
Rather, it is the output the program produces when it reaches an error state (in this case, due to stack overflow).

The engineers re-investigate the specification and discover that $v_1$ {\em accepts}
this, because $v_1$ failed to say anything at all about erroring; it constrains only what a printed
number must be, when the program does not enter an error state.\footnote{The 
error was a stack overflow. An unbounded recursion never terminates in the model, so a proof of partial correctness does not constrain this behaviour.
However, on real hardware the recursion exhausts the stack and the run fails. Requiring that the program must not error therefore amounts to requiring that it terminates: total rather than partial correctness.} 

This is a common shortcoming in formulating a proof.
It is easy to forget to state the obvious.
Clearly, the engineers never intended the specification to omit this, but they just forgot to put it in the specification.
The gap between what the engineers intended and what they wrote in the specification is an example of what we call the
specification gap: $(S \setminus I) \cap R$, Region~5 of Figure~\ref{fig:behaviour-sets}. 
The engineers  repair  the specification to create $v_2$,
adding a conjunct to the original specification to state that {\em the program must terminate without error}. 
They fix the program,
and check that the updated version of the specification is certified correct.

They continue running the program several times and they see the following sheets appear on the printer: $5$, then $3$, then $2$.
When the  sheet that shows $2$ appears, 
the engineers hesitate for a moment.
Somebody asks whether it is not the case that all primes have to be {\em odd} numbers.
They recheck their specification, consult with sources of reference and convince themselves that, yes, indeed, 
two {\em is} a prime number.
It is a special case in the sense that it is the {\em only} prime number that is also even.
The episode gives the engineers greater faith in their written specification, 
the fact that it is proved, 
and the fact that the program appears to be behaving correctly (even catching out their own potential  misconceptions).

They continue testing.
The next sheet shows $1$. 
This is the most interesting case in the scenario so far.
Specification $v_2$ accepts this (the specification has been proved correct so we know it {\em must}). 
However, upon checking, one of the engineers points out that, according to their online search, 
the number one is definitely {\em not} considered to be a prime number.
Almost everyone on the team had previously thought that one {\em was} a prime number, 
and it was only when  double checking, in an abundance of caution, 
that the engineers collectively started to doubt this.

Now we have reached exactly that point at which we know that the
proof is correct, and the specification says what the engineers {\em intended}  it to say, 
yet the
production behaviour is still buggy. 
This is the `intention gap',
$(I \setminus F) \cap R$, Region~3 of Figure~\ref{fig:behaviour-sets}. 

Resolving it requires a genuine debate about what a prime
is\footnote{The engineers can be entirely forgiven for their confusion and doubt on this one example.
The question whether or not the number one should be considered to be a prime number was not always as settled, historically, as it may now appear. 
For a full discussion of the issue, the reader is referred to Caldwell et al. ~\cite{caldwell2012primality}
who collect together the discussions of this question   from its inception in Athens in the fifth century BC.
It includes well-known and highly successful mathematicians 
(including Goldbach and Hardy)
all of whom, at some time or another, considered the number one to be a prime number. 
Nevertheless, the current mathematical consensus is that the number one is non-prime.}.
The prevailing convention appears to indicate that the number one is, in fact,  {\em not} a prime number, and so the engineers decide to implement that.

{\bf Dear Reader}: be honest; if you were one of those  engineers, what would you have thought about whether the number one is prime before consulting the mathematical literature?
Can the answer even be regarded as a mathematical {\em truth} itself, or is it merely a matter of human convention?

As can be seen this simple example illustrates just how complicated it can be to 
ensure that the intention we have when specifying software behaviour is genuinely 
an assurance of freedom from bugs when that specification is proved. 
If mathematicians can disagree on whether one is a prime number, 
and this could lead to bugs in a specification of such a simple program, 
we only have to imagine what misunderstandings, disagreements and oversights in intention might be witnessed in much more complex real world systems.
 
Now the engineers continue executing the system with the corrected specification that indicates one is not a prime number. 
Sheets showing $7$ and $13$ follow.
Both reside in Region~1 of Figure~\ref{fig:behaviour-sets}; all remains well in the world.
The next day, the engineers execute the program once again.
Now, the printed sheet is simply a blank sheet of white paper.

The natural inclination is to believe that the printer has run out of ink.
One of the team suggests {\em testing} whether there is toner, and the test reports that
there is.
However, the next sheet printed is still resolutely blank.
Another suggests {\em verifying} it instead, by replacing the toner cartridge entirely, so
that the printer is known to have toner, by construction, rather than by observation.
The next sheet printed is still blank.
And the one after that.

Suspicion next falls upon the API call to the third-party code that actually does the
printing.
It turns out that the production bug was caused by
the `Third Party Code Reliance' problem; a model gap (see Section~\ref{sec:testing-will-always-be-needed}).
A junior engineer finds the third party printer call and tests it {\em in isolation}, discovering that the API was recently updated by the third party provider.
It now supports colour output and acquired a {\em default colour}, which happens to be white. 
The routine that computes prime numbers is working correctly, 
but the overall program is buggy because it prints white ink on white paper.

This is not a gap in the specification as written, nor as intended to be written. 
It is a gap in the model of production behaviour over which the proof makes claims.
This is the {\em model gap} of Section~\ref{sec:model-gap}.

The engineers update the model to include the colour  of the number sent to the printer. 
They update the code to set the default colour to black so that black ink will appear on white paper when printed.
They add a note on the printer to say that it will not print prime numbers if black paper is loaded.
They re-prove the specification and once again all is well.

Next, a developer  changes the ink colour from black to red, and this time the proof
{\em refuses to go through}: $v_4$ demands black.
The team's first instinct is that the proof has caught another bug.
It has not. The customer, shown the red output, says they {\em prefer} it, because this shade of red is their chosen brand
colour.

The engineer was, therefore,  right to implement the code change and thereby respect the customer's wishes, 
but the specification does not currently capture the customer's wishes.
Furthermore, the engineers realize that  any colour that is distinguishable on white paper should have been deemed perfectly acceptable in
production.
When they repaired the model, the engineers had genuinely intended the number to be printed in {\em black},
mistakenly believing that no other colour would be acceptable in production;
and that is exactly what they wrote down, and then proved.
They had essentially channelled Henry Ford, who is famously reputed to have said of his motorcars:
\begin{quote}
``{\em You can have any colour so long as it is black}''~\cite{ford:mylifeandwork}.
\end{quote}

The correction is therefore to the intention: this was an intention gap, and it was the customer's feedback that revealed it.
The intention now becomes that the number should be
readable, and somebody has to specify that formally.
This turns out to be unexpectedly hard. 
Readability depends on contrast, on the paper, on
the ambient light, and on the reader.
Faced with this, the team writes the specification that many  engineers might choose to write: a list
of colours known to `work', namely black, dark blue, dark green and, because the customer asked for it, red.

Sadly, and somewhat surprisingly, the engineers discovered that the proof {\em still} does {\em not} go through.
The customer's brand colour was, in fact,  {\em crimson}, which the updated specification still prohibits.
This is now a specification gap. 
The engineers had {\em intended} to allow the customer's chosen brand colour, 
but wrote that it was `red' when in fact, it was more precisely `crimson'.
The engineers add `Crimson' to the list of approved colours, and the proof goes through.

Finally, after several weeks of trouble-free prime number computation in customer-pleasing crimson ink, 
the engineers find that  the program  prints $-2147483648$.
It does this due to an arithmetic overflow.
This final surprise in our story arises because of a fidelity gap. 
The model notation handles integer overflow in a different way to the production implementation. 
The translation between production code and the formal notation in which we conduct the proof therefore has a fidelity gap that needs to be fixed.

Having fixed the problem, the engineers realize that they were rather  
lucky on this occasion because this was an {\em obvious} production failure.
Had the overflow, instead, caused a wraparound within the positive integers,
the program might have printed $53513$, rather than $-2147483648$.
That would have been far less fortunate, because, like 
$-2147483648$, the number  $53513$
is {\em not} prime ($59 \times 907 = 53{,}513$).
However, it is, nevertheless, a relatively large odd number, so the engineers
might have  {\em assumed} it was prime, thereby missing the bug and also, more importantly, the fidelity gap. 
This illustrates how human observation can turn out to be a weak test oracle 
and it is a motivation for automated oracle checking as part of the testing process.

The prime example is very simple and somewhat contrived. 
Nevertheless, even with such a simple example, 
we were able to illustrate many realistic scenarios in which all of the kinds of gap discussed in this paper could easily occur in practice. 
Nothing of what we have hypothecated in this example relies on engineers being careless or inadequate. 
Quite the contrary: for such a simple program, the engineers were {\em extremely} vigilant in our hypothetical prime example. 
The simplicity of the example magnifies the relevance of the gaps; 
if they can be surfaced by such a simple, almost trivial, programming task, 
how much more likely might they be in complex real world production systems?

With this example in mind, we think it is imperative for the software engineering community to focus 
research attention on testing techniques that can complement formal proof.
Formal proof will undoubtedly help us to uncover a great many bugs latent in  production systems.
This will get will get the sector  to the point at which proofs become prevalent. 
However, prevalent proof does not mean prevalent correct systems. 
The overall assurance of correctness rests in the complementary deployment of both testing and verification.

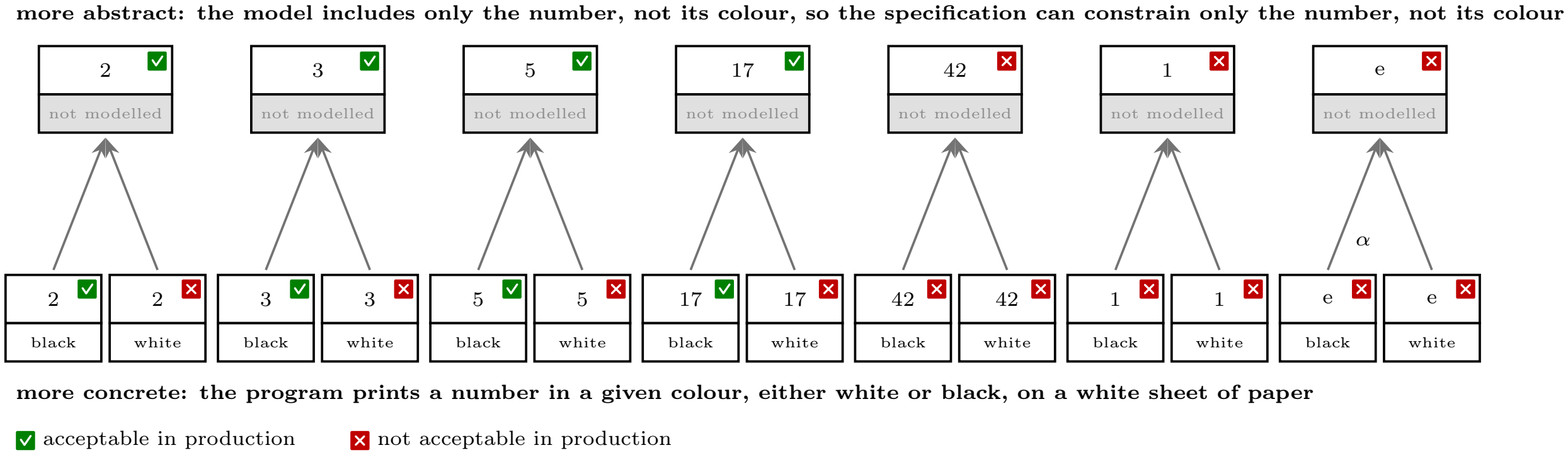
\begin{figure*}[t]

\tikzset{
  ok/.pic={\fill[green!50!black,rounded corners=0.5pt] (-0.115,-0.115) rectangle (0.115,0.115);
           \draw[white,line width=0.7pt,line cap=round,line join=round]
                (-0.055,0.01) -- (-0.012,-0.052) -- (0.062,0.055);},
  no/.pic={\fill[red!75!black,rounded corners=0.5pt] (-0.115,-0.115) rectangle (0.115,0.115);
           \draw[white,line width=0.7pt,line cap=round]
                (-0.05,-0.05) -- (0.05,0.05) (-0.05,0.05) -- (0.05,-0.05);}
}
\centering
\resizebox{\textwidth}{!}{%
\begin{tikzpicture}[font=\scriptsize]
\def\CW{1.15}\def\AW{1.6}\def\PI{2.55}\def\UH{0.58}\def\LH{0.46}
\def\AY{4.30}\def\CY{1.55}
\foreach \i/\n/\ok in {0/2/1,1/3/1,2/5/1,3/17/1,4/42/0,5/1/0,6/{\mathrm{e}}/0}{
  \pgfmathsetmacro\gx{\i*\PI}
  \pgfmathsetmacro\ax{\gx + (2*\CW+0.1-\AW)/2}
  \draw[thick,fill=white] (\ax,\AY+\LH) rectangle (\ax+\AW,\AY+\LH+\UH);
  \node at (\ax+\AW/2,\AY+\LH+\UH/2) {$\n$};
  \draw[thick,fill=black!12] (\ax,\AY) rectangle (\ax+\AW,\AY+\LH);
  \node[black!45,font=\tiny] at (\ax+\AW/2,\AY+\LH/2) {not modelled};
  \ifnum\ok=1 \pic at (\ax+\AW-0.18,\AY+\LH+\UH-0.18) {ok};
  \else       \pic at (\ax+\AW-0.18,\AY+\LH+\UH-0.18) {no}; \fi
  \foreach \j/\w/\cok in {0/black/\ok,1/white/0}{
    \pgfmathsetmacro\cx{\gx + \j*(\CW+0.1)}
    \draw[thick,fill=white] (\cx,\CY+\LH) rectangle (\cx+\CW,\CY+\LH+\UH);
    \node at (\cx+\CW/2,\CY+\LH+\UH/2) {$\n$};
    \draw[thick,fill=white] (\cx,\CY) rectangle (\cx+\CW,\CY+\LH);
    \node[font=\tiny] at (\cx+\CW/2,\CY+\LH/2) {\w};
    \ifnum\cok=1 \pic at (\cx+\CW-0.17,\CY+\LH+\UH-0.17) {ok};
    \else        \pic at (\cx+\CW-0.17,\CY+\LH+\UH-0.17) {no}; \fi
    \draw[-{Stealth},thick,black!55]
      (\cx+\CW/2,\CY+\LH+\UH+0.06) -- (\ax+\AW/2,\AY-0.06);
  }
}
\node[anchor=west,font=\scriptsize\bfseries] at (0,5.72) {more abstract: the model includes only the number, not its colour, so the specification can constrain only the number, not its colour};
\node[anchor=west,font=\scriptsize\bfseries] at (0,1.16) {more concrete: the program prints a number in a given colour, either white or black, on a white sheet of paper};
\node[anchor=west,font=\scriptsize] at (0,0.60)
  {\tikz[baseline=-0.5ex]\pic{ok}; acceptable in production \qquad
   \tikz[baseline=-0.5ex]\pic{no}; not acceptable in production};
\node[font=\scriptsize] at (16.3,3.0) {$\alpha$};
\end{tikzpicture}
}

\caption{The model gaps for the prime example. 
The program developed according to the episodes of
Table~\ref{tab:prime-timeline} prints a number on a sheet of paper through a third party
printing interface. 
The concrete behaviour has two components: the number, and the colour in which it was printed. 
The more abstract model mentions only the
number printed (not the colour). 
The  model marks $2, 3, 5$ and  $17$ as acceptable
(correctly, at the model level, because all four are prime). 
when $17$ printed in white ink on white paper.
However, none of them are acceptable at the more concrete production level when printed in white ink on white paper.
This figure instantiates Figure~\ref{fig:abstraction} box for box, with $X$ the number
printed and $Y$ the colour of the ink.
}
\label{fig:abstraction-prime}
\end{figure*}

%% file: sections/open-problems.tex
\section{Open Challenges and Research Problems}
\label{sec:open-problems}
\label{sec:open}

In this section,
we consider open problems and challenges for the research community.
In order to be concrete, where we consider an approach to proof, we use Lean~\cite{hajdu2024lean4lean} as an exemplar.
We have found it to be particularly effective in applications, such as genetic improvement and slice-based theorem coverage.
However, our comments on problems apply to any and all proof techniques.

There are far too many exciting and productive research avenues for industry teams, like ours at Meta, to be able to pursue all of them.
Furthermore, many would benefit from the kind of longer term deep research, empirical analysis, and theoretical underpinnings  that the academic research community does uniquely well.

\subsection{Proof-Preserving Genetic Improvement}
\label{sec:ppgi}

Genetic Improvement is a widely-studied technique in software engineering for automatically improving existing software systems~\cite{Petke:gisurvey,blmh:improved,Brownlee2025LLMMutationsGI,Guizzo2024GIRTS,Petke2023GinLandscapes,Blot2025BenchmarksSurvey,Callan2025GIDroid,Liou2024GPUGI,Renzullo2023MWRepair,Pinna2025GILLMCode}.
Unlike traditional optimization, the approach treats the existing software system as `genetic material' to be manipulated
(for example, using Genetic Programming).
Genetic Improvement manipulates this `genetic material' to search for improvements in operational characteristics,
such as power consumption~\cite{bbetal:approximate},
execution speed~\cite{bill:gpem17,blmh:tec1},
dynamic memory consumption~\cite{fan:gecco15},
and via (observation-based) slicing~\cite{dbetal:orbs-fse14} footprint size.
Typically, multiple objectives can be used, leading to the construction of a Pareto front of candidate alternative versions of the system, each of which maintains the semantics of the original, while optimizing for different operational characteristics~\cite{mhetal:ase12,jpetal:specialising,bill:gpem17,Rainford2022EmergentGI,Kuepper2023CryptOpt,deSouza2025Foundry}.

The original idea was to use testing, both to assure the semantic `faithfulness' of any manipulated version of the code,
while {\em also} using testing to assess, empirically, the improvement of the operational characteristic.
The advent of prevalent proof allows us to take an existing system for which we have a correctness proof
and seek genetic improvements that are Proof-Preserving.
Chlipala makes a closely related argument: formal verification makes it responsible to build and deploy new optimisations quickly,
provided proof establishes that they have not broken anything~\cite{chlipala:stng}; and once formal specifications, rather than code,
are the long-lived artefact, the code itself can be routinely regenerated~\cite{chlipala:rewrite-all-the-code}.
Essentially, rather than having to construct a {\em new} proof from scratch, we simply need to `repair' the proof, which may involve considerably less computational effort, compared to a full, {\it ab initio}, proof.

Furthermore, even where we do {\em not} have a correctness proof, we can still use proof to establish that the improved version of the program is equivalent to the original, and thereby prove that the improvement did not regress.
For example, we could use Relational Hoare Logic~\cite{benton:relational-popl04} for this purpose.

Behaviour preservation of this kind is a {\em relational} property: it concerns two runs, each taken from one of
two programs, rather than one run of one program.
Regression verification~\cite{godlin:regression-verification} is well suited to this, establishing the equivalence of two closely related programs by abstracting
matched recursive calls.
Product programs~\cite{barthe:product-programs} make such relational reasoning tractable
by constructing a single program that runs both, so that an ordinary program logic
suffices.

We use the term, `Proof-Preserving Genetic Improvement' to describe any attempt at genetic improvement that replaces test faithfulness with formal proof.
We will specify a top level theorem that captures the inherent functionality.
We  wish to preserve this top level theorem while searching 
to find mutated versions of the original program that improve performance, according to some set of desired operational characteristics.

Using genetic improvement, we may deliberately choose to use lower levels of fidelity, especially in the early stages of the proof.
When the final proof is itself the goal, it naturally makes sense to want the most {\em mature} fidelity possible.
However, when searching the space of candidate genetic improvements, it also makes sense to use `lighter touch' semantic fidelity.
Initially, one might even use testing (the original test `semantic faithfulness' of Genetic Improvement~\cite{Petke:gisurvey}) for the `exploration' phase of the overall approach.

\subsection{Deep Parameter Optimization}
\label{sec:deep}

Conventional parameter optimisation tunes settings that designers have already
exposed: command line options, configuration values, compiler flags or library
choices. 
Deep Parameter Optimisation was introduced by Wu et al., as a way to expose additional parameters deeply embedded and only implicit in the code so that they can also become tunable knobs~\cite{fan:gecco15}. 
It uses mutation to
discover previously unavailable parameters buried in the code, such as constants,
thresholds, table sizes and code decisions.
Once it has identified these, it
exposes them as tunable knobs, and
then searches their values for operational improvements. 

The key insight is  that many
consequential choices were never designed as parameters at all. 
They are simply
numbers and decisions in the source, often interacting in ways that are hard to
predict from reading the code. 
For example, some of the code we are optimising may have been implemented before bandwidth and battery life had become important
operational characteristics. 
As such, it is unlikely that they will have parameters exposed; we have to go and hunt for these parameters and explicitly do the work of exposing them so they can become tunable.

The initial literature  on Deep Parameter Optimisation shows great promise.
Wu et al. evaluated Deep Parameter Optimisation on four real world
programs, including the dlmalloc memory allocator, and reported up to 12\%
execution time improvement or 21\% memory consumption reduction in the best
cases, with significant improvement over shallow parameter tuning in three
subjects~\cite{fan:gecco15}. 

Bruce et al. reduced OpenCV Viola-Jones
face detection execution time by 48\%, at 1.9\% classification inaccuracy
rather than the original 1.0\%~\cite{bruce:ssbse16}. 
White et al. extracted embedded magic
numbers from concurrent divide and conquer algorithms in
Akka~\cite{white:evoapps17}, while Bokhari et al. showed that Android
energy could be optimised in vivo, albeit with small and noisy
signals~\cite{bokhari:gecco17}. 

The open problem for prevalent proof is to make
that search safe by construction. 
Exposing a deeply buried expression as a parameter has been established as a useful practice by previous work; knowing
which combinations preserve a top level theorem, which can be proved together
as a family, is the new frontier research problem.

All of these previous works demonstrate that there are deeply embedded suitable parameters that can be exposed and productively optimised. However, all of these results were collected before the world of prevalent proof and so they come with no guarantee that tuning the parameters will not disrupt the behaviour of the systems so-tuned.
In this paper, we want to go one step further with Provable Deep Parameter Optimization.
Section~\ref{sec:poc-deep-params} gives an initial FastLZ example, with
combinable knobs, isolated cases and tested only knobs distinguished explicitly.

\subsection{Detecting Bogus Proofs}
\label{sec:proof-hygiene}

When we use Lean, the kernel is the ultimate deterministic check for proof correctness.
However, a proof might be correct but vacuous or circular.
Furthermore, an attempt at a correctness proof for an untrue theorem might take a lot of resources to disprove, thereby consuming resources that could be better spent on attempting proofs of more important (and correct) theorems.

We therefore need techniques to quickly eliminate vacuous, circular or incorrect proof claims.
If the precondition is semantically equivalent to {\tt false}, then we can clearly prove {\em any} post condition.
One way to detect such a vacuous proof is to use a \emph{machine-checked refutation} approach:
keeping the suspect lemma's hypothesis, an agent can be set to prove the
negation of its conclusion. 
If it succeeds, then the same hypothesis implies both the
conclusion and its negation, so it can never hold, which exposes the original proof as vacuous.
A proof may also be circular, when the hypothesis already implies the conclusion.
We have already found these approaches to be helpful in our own work on Lean-based proofs. 
However, much more research is required on techniques that quickly eliminate vacuous, circular or incorrect proof claims.

\subsection{Provable Slicing}
\label{sec:provable-slicing}
\label{sec:testfail}

Program slicing removes the parts of a program that cannot affect a chosen
computation~\cite{binkley:annals}.
A static slice must retain everything that
could matter on any input.
For example, in the case of a compressor, that should be expected to be nearly everything, so a
static slice would remove almost nothing.
Static slices are known to be generally large for these reasons~\cite{dbngmh:empirical}.

A dynamic slice, by contrast, is relevant only to a {\em single} specific  execution~\cite{agrawal:dynamic-slicing}, and is
correspondingly unsound as a basis for deletion.
Conditioned slicing lies  between static and dynamic slicing.
It removes code that
a condition makes unreachable~\cite{mhetal:icsm00,ddetal:consus}.
There are several variants.
Backward
conditioning~\cite{mhetal:iwpc01} removes code irrelevant to a post condition,
while forward conditioning removes code irrelevant to a precondition.
There is also pre-/post conditioning which combines the two~\cite{mhetal:icsm01}.
Conditions can also be inserted at arbitrary points in the code, as assertions, and then conditioning simply removes code that cannot affect the outcome of the assertion.

A top level theorem
\emph{is} a pre/post pair: the precondition constrains the input,
while the postcondition constrains the output.
We can therefore use various forms of slicing such as pre-and post condition slicing to remove parts of the code that are irrelevant to the theorem.
Speculatively removing a line and then checking whether the proof still holds would be computationally very expensive 
so instead of doing that one could use a process where observation proposes deletions.
This is cheap, because observation is cheap.
It is not sound, because observation is a sample, not a proof.

In this way, proof can  be used to verify deletions proposed by observation-based slicing.
This would have the advantage that it is highly efficient, and it would also allow us to explore the relationships between testing and proof.
Because minimal slicing is undecidable~\cite{scam05minimal}, a provable slice may retain code that is in fact irrelevant.
As with traditional slicing, based on dependence analysis, we know that any removed line is definitely safe to ignore.

\subsection{Theorem Coverage}
\label{sec:theorem-coverage}

Theorem coverage is the proof-based counterpart of a long-standing question in requirements engineering: ``which parts of the code does a requirement constrain?'', which has been addressed by work on requirements traceability~\cite{spanoudakis:traceability}.

Proof-preserving slicing allows us to formulate a dependence question in terms of a proved theorem:

\begin{quote}
{\it 
``How much of the program does
the theorem provably constrain? ''
}
\end{quote}

Slicing with respect to the theorem's pre/post pair
answers that question.
That is, if we proof-preserving-slice the program on the postcondition,
under the precondition,
then
whatever is deleted must be code about which the theorem says
nothing.
This gives us a way to approximate theorem coverage.
It is necessarily approximate because of the undecidability of minimal slicing~\cite{scam05minimal}.

We can also use the different kinds of slicing to further investigate.
For example,
code that is merely
\emph{unreachable under the precondition} is unproblematic; it is exactly what
specialisation is intended to delete, because it should never be executed if the input satisfies the precondition.
We can remove it to make a specialized, reduced-size program for the particular specialization that is captured by this precondition.
This gives us a way to potentially measure the degree of specialisation.

By contrast,
code that is \emph{reachable but irrelevant to
the postcondition} is an example of the `coverage gap'.
This code can be executed, yet the theorem says nothing about what property should hold when it is executed.

We can therefore define the \emph{theorem coverage} of a specialization as
the proportion of code reachable under the precondition that lies within the
post-conditioned slice.
Code deleted by that conditioned slice reveals a blindspot in the formalization.
It would  be a natural target to tackle with testing, 
and also for further formalization to improve theorem coverage.

We have to be careful not to over claim what it means for a line to be irrelevant.
In measurement-theoretic terms, the slice-based measurement of theorem coverage is, at best, an ordinal measurement~\cite{shepperd:foundations}.
That is, if some other theorem covers far less, we might conclude that it is lower in the coverage ordering.
Taken as a relative measure, such a slice can nevertheless be useful.
For example, if we can join an additional theorem and we find that the slice does not change then maybe that theorem has not covered anything additional in the semantics we care about.
Slicing results of this kind have to be treated as guides to engineering insight rather than deep profound science, because of 
the inherent undecidability and the, at best, ordinal scale of measurement.

\subsection{Proof-Aware Testing}
Throughout the paper, we have highlighted the relationship between proof and testing.
However, almost all previous work on automated test generation has been constructed prior to the world of prevalent proof.
It therefore makes sense to revisit all of the research conducted on automated test generation in particular and testing more generally, to explore what we might call `Proof-Aware Testing'.
Many testing techniques may be significantly enhanced and extended when proof awareness is included in the formulation.
As we have seen in this paper,  there is a  rich interplay between the two.
Now that proofs are becoming more prevalent, it will be exciting (and highly industrially impactful)
to see Proof-Aware Testing Research agendas unfold.

For example, if we are searching for optimizations to code, while preserving a proof, we can use unit testing to generate tests for all of the levels and intermediate sub-theorems involved in the overall top level proof.
In the untransformed program, of course, all these tests will pass by construction. However, as we mutate the program to search for improvement, we may find that a test fails. This will be a cheap way of providing a counterexample rather than having to try and repair the proof for each improving transformation. 

This is just one example of proof aware testing.
In general, testing's ability to quickly provide counter
examples will help to make overall proof effort much more efficient.
To do that, we  require a much tighter coupling between test generation and proof. 
Specifically, we require a test generation that is {\em aware} of the theorems and lemmas relevant to the overall proof of interest.
We use the term `Proof Aware Testing' to capture this.

\subsection{Provability Transformation: Reformulating Testability Transformation for Proof}
\label{sec:provability-transformation}

Testability transformation~\cite{mhetal:tse-flag} is a technique for improving automated test generation.
A program is transformed into a different program; one that need not preserve the
original's semantics.
The aim is that test data can be generated for it more easily.
The
tests generated for the transformed program are then used to test the
original~\cite{mhetal:tse-flag}.
The transformed program may be quite different from the original.  
What matters is only
that the tests it yields remain adequate for the original with respect to the chosen test
criterion.
This has proved surprisingly effective at overcoming the limitations of test generation
tools~\cite{korel:tetra-issre,li:tetra,kalaji:tetra-state,mcminn:co-tetra,mh:sbst08,dbmhkl:flagremover,gong:tetra,cadar:tetra}.

Proof faces an analogous problem. A theorem may be true, yet the proof may not go
through, because of limitations of the proof tools or of the way the proof obligation
happens to be formulated.
We propose \emph{provability transformation} as the analogue of testability
transformation for proof.
Rather than proving the property $P$ of a program $X$ directly, we apply a transformation
$\tau$ and prove a property $Q$ of the transformed program $\tau(X)$, which need not have
the same semantics as $X$.
The key step is to prove the transformation itself correct, once and for all, by
establishing a \emph{transfer theorem}
\[
\forall X.\; Q(\tau(X)) \Rightarrow P(X).
\]
Because the transfer theorem is proved, a provability transformation cannot make us
prove something that is not true: nothing is concluded about $X$ except through the
transfer theorem.
It can, however, help us to prove things that are true but hard to prove, by moving the
obligation to a program on which the proof goes through.

In this way, we can imagine building up a library of provability transformations as tactics for proof.
Much more research needs to be done on what kinds of transformations
will help proof.
This literature will help proof efficiency and effectiveness in
the same way as the literature built upon transformations that assist testing.
This literature  has helped both
search-based~\cite{dbmhkl:flagremover,mcminn:co-tetra,li:tetra},
state-based~\cite{korel:tetra-issre},
and
symbolic-execution-based~\cite{cadar:tetra}
testing.

The same idea can also connect proofs across levels of semantic fidelity
(Table~\ref{tab:assurance-grid}).
For example, consider the programming language C, for which there is a proof-cert 
level of fidelity available through CompCert~\cite{compcert2020separate}.
We write $X \models_{C} P$ to mean that the C program $X$ satisfies $P$ under CompCert's
certified semantics of C, and $Y \models_{L} Q$ to mean that
the program $Y$, written in a simpler language $L$, satisfies $Q$ under the semantics of $L$.
Let $C_0$ be a subset of C, and let $\tau$ translate each program in $C_0$ into $L$.
A cross-fidelity transfer theorem then has exactly the form given above, with the two
satisfaction relations now taken under different semantics:
\[
\forall X \in C_0.\; \bigl(\tau(X) \models_{L} Q\bigr) \Rightarrow \bigl(X \models_{C} P\bigr).
\]
Once this theorem is proved for $C_0$, any proof conducted at the proof-special-grounded
level using $L$ becomes a proof at the proof-cert level, for every program written in
that subset.

Many programs use only a small fraction of the full C language.
For these, we could construct proofs in a quicker, cheaper and simpler semantics and
still obtain the assurance of the higher level.
This has the potential to complete proofs  faster and with far
fewer tokens than proving at the proof-cert level directly.

We might also be able to identify subsets for which proofs can be discharged, using simple static analysis.
Empirical analysis of real-world Android code revealed that there do exist, 
surprisingly large islands of code in the wild 
that can be proved using simple static analysis techniques~\cite{barr2019subturingislandswild}.

More research is needed on provability transformation in general, and in particular to develop libraries of transformations to assist with proving difficult semantic features and theorems. 
As proof becomes more prevalent, the impact of this research agenda on provability transformation will increase significantly.

\subsection{Proving Operational Improvements}
\label{sec:proving-improvement}

Proof-preserving genetic improvement would prove that each variant remains faithful to a
theorem we wish to preserve, such as a top level theorem.
However, the improvement itself, in
operational characteristics such as code size, compression ratio and execution time, is measured
empirically.
In some situations, this may be the best way to tackle operational improvements, but we can also use proof for this aspect of the overall genetic improvement as well.

More specifically, when we
have a semantics that captures the operational characteristic we care about, that semantics
is simply another model, and we can prove properties of it.
A cost semantics that counts machine instructions, or other resources, supports proofs of upper
bounds on resource usage.
Automatic amortised resource
analysis~\cite{hoffmann:multivariate-amortized} and worst-case execution-time
analysis~\cite{wilhelm:wcet-survey} are established examples of just such kind of formal reasoning about operational characteristics.
Such cost semantics can themselves be made more precise for a particular architecture, 
for example by modelling instruction pipelines and branch prediction in the semantics of execution cost~\cite{barthe:cost-pipeline}.
A probabilistic semantics, over a stated distribution of inputs, might also be used to support proofs about expected
behaviour, such as bounds on the mean run time~\cite{kaminski:expected-runtime}.

This would allow proof-preserving genetic improvement to prove not only that a variant
preserves the functional behaviour of the original,
but also that the improvement itself comes with guarantees such as bounds on performance.
Where an improvement trades one property for another, such as compression ratio for execution time,
we might prove that the degradation in the traded property is bounded above, and thereby show that the
variant is safe to deploy.

Such operational improvement proofs are a complement to, not a replacement for, measurement.
A cost proof is a claim about the cost model, not about the machine's production behaviour. 
Real execution time depends on
caches, pipelines, frequency scaling and workload.
These are precisely the details that a cost model
abstracts away.
In the case of operational properties, the model gap (Section~\ref{sec:model-gap}) might be considerable in practice.

In the FastLZ results of Section~\ref{sec:initial-proof-of-concept-results}, functional preservation is proved while byte and time improvements are measured. That is the division of labour described here. Proved cost bounds remain open.

\subsection{Specification Validation}
Since the specification gap is an inherent problem for proof, as proof becomes more prevalent, it will naturally be highly impactful and important to focus on the specification gap.
Techniques will be needed for validation of specifications. The software engineering community has a long and distinguished history of distinguishing between validation and verification.
Many sub research communities will have a great deal of previous research that is highly relevant here, including
Requirements Engineering~\cite{cheng:requirementsFoSE},
Models~\cite{brambilla2017mdse},
and
Testing~\cite{bertolino:testing}.
Each of these sub topics within software engineering has a vibrant community with many conferences and journals.
It will be exciting to see specification validation playing a greater role in these research agendas.

Complementing our account of these gaps, Bechler-Speicher et al.~\cite{bechlerspeicher2026proof} examine agent-specific manifestations of these gaps and other difficulties in specification and proof construction, 
highlighting implications for the machine learning community and improvements to models, training and tools for a world of prevalent proof.

\subsection{Extracting Understanding from Proof}
As we obtain proof for larger and larger systems, the proof will become correspondingly more complex.
It is well known that proofs are already considerably large.
Although not necessary for proof checking, it would be very valuable to use proof as a way to yield insight into program behaviour.

Proof has a role to play in understanding.
However, in order to realize this role, we need ways to render aspects of proof in a way that can be easily digested by practicing software engineers.
This would address one of the original criticisms of Demillo, Lipton, and Perlis ~\cite{demillo:social}.
At the time they were writing, automated proof checking was in its infancy, and there were no language models to construct proofs.
It was reasonable to assume that it would be impossible to yield insight from long complex case by case proof.

Fortunately, our experience with Lean proofs, 
and also that of  others~\cite{explorable2026,asher2026fuse}
is that it should be possible to gain that insight.
For example, one does not need to read the detailed Lean code,
but can inquire about what the proofs are at intermediate points in the code.
We can do this by discussing these in natural language or predicate logic.
Often the programmer can express themselves in relatively precise technical language, and the machine can respond in kind.
They do not need to resort to full formality on every occasion.

Before the widespread deployment of language models, it would be very hard for this to be a realistic interface between human and machine.
Fortunately, language models have proved very effective at translating between natural language and formal notation.
This could unlock a new communication channel that can be expressed at different levels of formality, each appropriate to the circumstances.
Much more research is needed to find ways to use proof to inform program comprehension.
Perhaps this research agenda may even find impact in helping mathematicians with the current challenges posed by large scale, automated mathematical proof~\cite{tao:machine-assisted}.

\subsection{What Is Software?}
\label{sec:what-is-sw}

As a software engineers, we probably do not often ask ourselves the fundamental question: ``what is software?''
It is a unique engineering material.
In the past we tended to think of software implicitly as residing in files:
Source code, documentation, test cases.
It is tempting in a world of prevalent proof to think that `the new source code' is simply some sort of specification notation.
That is, according to this viewpoint,  software still resides in a file; it is just expressed at a higher level of abstraction.
However, it is possible that agentic development may force us to rethink even that notion.

If we think of software operationally, in terms of the operations we want to perform then it seems that this boils down to only two fundamental operations:

\noindent {\bf 1.} We need to be able to understand what the software currently does.

\noindent {\bf 2.} We need to be able to change it with confidence.

Any representation of software that allows us to do those two things essentially supports the role of a software engineer.
This representation need not be a file, but could simply be a query engine that allows us to understand what the software does and helps us to change it with confidence, based on proof and testing.
Software is already the most ephemeral engineering material known to our species. 
With the advent of prevalent proof, together with agentic development, 
it may become even more ephemeral still; engineers may no longer read a representation of the system (such as source code, or even perhaps in some cases, the full specification).
Rather, for many situations, it may prove sufficient to be able to ask questions to help understand what the software currently does, and to use tools to help change it with confidence.

\subsection{Likely Invariant Detection as an Aid to Proof}
All areas of software engineering that rely on dynamic analysis as a surrogate for semantics may also benefit from prevalent proof.
A natural candidate would be the work on likely invariant detection~\cite{ernst:dynamically-tse,ernst:quickly,ernst:thesis}.
The connection between invariants and proofs is an obvious one.
This research agenda might use invariant detection as a `propose-verify' framework in the same way as proposed for slicing.
Testing proposes invariants, and proof checks them.
This could be a way in which testing can help proof (find needed invariants faster),
and proof can help testing (provide stronger guarantees for important discovered invariants).

\subsection{`Compiling' Agentic Rich Workflows into More Traditional Code}
Much current work is based on highly agentic exploration.
While it is easy to get early results by simply `throwing swarms of agents at problems',
a long-term durable repeatable tool requires that we produce a system that captures the insights these agents reveal.
Essentially, we need to `compile' features relied upon by agents into more cost-effective, non-agentic workflows which only require LLM calls where absolutely necessary.

This is a general problem in software engineering, but a pressing one.
The emerging software development paradigm is one in which agents are used for rapid prototyping, but there has to come a time where prototyping gives way to building a durable system.
It is simply not cost-effective to have agents tackle each next problem continually  `rediscovering the wheel'.
Much more work is needed on techniques for taking exploratory, agentic prototypes and compiling them into traditional code that can be executed with a minimum number of language model calls.

%% file: sections/initial-proof-of-concept-results.tex
\section{Initial Proof of Concept Results for Open Problems}
\label{sec:initial-proof-of-concept-results}

In this section, we aim to provide initial evidence to support our claims about some of the topics in Section~\ref{sec:open}. 
Specifically, we want to demonstrate proof of concept level results that show the excitement and possibility for topics like 
proof preserving genetic improvement, 
deep parameter optimization, 
and slice-based theorem coverage.

All of our examples are based on a single case study of the compressor FastLZ.
We first introduce FastLZ and the test corpus we constructed for it in Section~\ref{sec:poc-fastlz},
and state the round-trip theorem in Section~\ref{sec:poc-theorem}.
We then present results for proof-preserving genetic improvement (Section~\ref{sec:poc-ppgi}),
deep parameter optimisation (Section~\ref{sec:poc-deep-params}) and theorem
coverage (Section~\ref{sec:poc-theorem-coverage}).

\subsection{FastLZ and Its Test Corpus}
\label{sec:poc-fastlz}
FastLZ scans its input and uses hash
tables to find earlier occurrences of short byte sequences. 
A `good' earlier
occurrence is emitted as a match, which copies bytes already produced (thereby achieving compression when there is repetition in the input). 
The utility has two levels of compression: Level~1 is the simpler compressor. 
Level~2 also handles far-off matches, which refer back at least 8k bytes from the current cursor position. 

An automatic
entry point into the FastLZ logic makes the choice between the two levels by input size (it uses Level~1 below
64k bytes). 
We use an earlier SafeC copy of the version 0.5.0 C
source, for which we proved a top level `round-trip' theorem that essentially assures non-lossy compression (see Section~\ref{sec:poc-theorem} for details). 

In order to empirically assess improvements and to test changes to the code, we built a test corpus of input files.
This corpus has 26,000 files fixed in advance (approximately 420Mb of input).
We define seven subclasses (see Table~\ref{tab:fastlz-classes}) to cover specific types of
input such as structured records, 
small blocks, large blocks and incompressible random data. 
As a coverage check, we compiled the code using the  gcc standard coverage instrumentation and ran all 26,000 files through Level 1, Level 2 and the automatic entry point, decompressing every nonempty output. 
The corpus executed 296 of 298 executable lines (99\% line coverage) and 193 of 217 branch edges (89\% branch coverage); 
the only uncovered executable lines are the error returns for an unknown decompression level and an invalid compression level (these are not relevant to our study).
The missing branch arcs are primarily concerned with  error handling branches that valid corpus inputs do not take.

The corpus is split into 13,000 search files for guiding the search process for improvements, and
13,000 held-out files over the same sub-classes. 
Source files were partitioned
before dividing into these two sets, so each source feeds at most one split. 
Hash checks remove
shared content (apart from the empty file which is used in both training and held out sets), 
and the synthetic seed ranges are
disjoint. 

The held-out split influenced the split, so it is a `selection
held-out split' rather than an `untouched blind test'~\cite{varma2006selection,dwork2015holdout}. 
Deep-parameter finalist candidate choices
were also checked, where Table~\ref{tab:fastlz-deep-results} states a fresh
result, on a fresh 2,600-file corpus. 
Byte totals are output lengths summed overall files tested. 
The timings reported 
are paired elapsed-time ratios on the stated subset.

\begin{table*}[t]
\centering
\caption{Input classes used for specialisation.}
\label{tab:fastlz-classes}
\scriptsize
\setlength{\tabcolsep}{3pt}
\renewcommand{\arraystretch}{1.2}
\resizebox{\textwidth}{!}{%
\begin{tabular}{@{}>{\raggedright\arraybackslash}p{2.20cm} >{\raggedright\arraybackslash}p{13.20cm} r@{}}
\toprule
\textbf{Name in Figure~\ref{fig:fastlz-per-class}} & \textbf{What the files are} & \textbf{Files per split} \\
\midrule
General & Mixed material, made by shuffling blocks from local documentation, code and synthetic records. For example, one file may contain part of a manual, part of a program and some records. This class stops the results depending on one kind of input. & 2,100 \\
\midrule[0.25pt]
Text/code & Ordinary text and program source, or windows cut from local files. Words, names and syntax repeat, as they do in a document or a C or Python file, but the lines are not exact copies of each other. & 2,600 \\
\midrule[0.25pt]
Structured & Machine-made records with a repeated layout: JSON, CSV, logs and fixed-width records. For example, the same field names, commas, timestamps and column positions occur again and again, with different values between them. & 2,600 \\
\midrule[0.25pt]
Run-heavy & Data with long runs or simple repeating patterns. For example, thousands of zero bytes, a long run of the letter A, ABCABC repeated, or a sparse buffer that is mostly zeros. These files compress a great deal, and special run handling matters. & 2,100 \\
\midrule[0.25pt]
Small & Inputs of at most 4,096 bytes. They include empty and very short inputs, short pieces of text and other edge lengths. Starting the compressor and writing the first bytes matter more here than finding distant repeats. & 2,100 \\
\midrule[0.25pt]
Large & Inputs from 16,384 to 262,144 bytes, including text, records and patterns. Some sit just below or above the 65,536-byte dispatch threshold. Distant repeats and hash-table overwriting matter more at these sizes. & 750 \\
\bottomrule
\end{tabular}
}
\end{table*}

\subsection{The Round-Trip Theorem}
\label{sec:poc-theorem}

The preserved top-level theorem is deliberately high-level, in order to allow scope for optimization. 
It essentially seeks to capture what it means to be non-lossy based on  reasonable assumptions about the input. 
For the exact
SafeC text named in each result, not vanilla upstream FastLZ 0.5.0, and for a
positive input (of at most 2,082,408,383 bytes) in an initialised buffer, if
separate compression and decompression calls are each reachable and return,
then decompression of the produced block returns the original input. 

The
preconditions essentially require an output buffer of at least 1.05 times the
input length (or 66 bytes if that would be smaller than 66 bytes).\footnote{More precisely, the preconditions require an output buffer of at least $n + \lfloor n/32 \rfloor + 2$ bytes for an $n$-byte input, which any buffer sized by FastLZ's documented rule (at least 5\% larger than the input, and at least 66 bytes) satisfies.}
They also require disjoint non-wrapping buffers, and decompression capacity at
least the input length. 
Compatibility with the upstream
FastLZ 0.5.0 decoder was not checked (so the theorem does not preclude that the changes might interfere with meta data, but it does guarantee that it will not claim to have compressed a file while losing data).

The theorem also only requires partial-correctness: 
It does not prove  termination.
This is less of a problem than might be thought, 
given our application to specialization and  execution time optimization.
Targeting execution time  means that a candidate which tries to `reward hack' by introducing mutations that cause non-termination 
would be weeded out by the empirical execution time checks.

\subsection{Proof-Preserving Genetic Improvement}
\label{sec:poc-ppgi}

\begin{figure}[!tbp]
\centering
\definecolor{existingblue}{RGB}{141,169,196}
\definecolor{stockpurple}{RGB}{148,103,189}
\definecolor{provednavy}{RGB}{11,61,145}
\definecolor{bytesred}{RGB}{215,48,31}
\definecolor{testamber}{RGB}{224,130,20}
\resizebox{0.5\textwidth}{!}{
\begin{tikzpicture}[font=\scriptsize]
\begin{scope}[xshift=0.0cm]
\node[font=\footnotesize\bfseries] at (3.60,5.10) {Genetic improvement, held-out};
\draw[gray!25] (0.74,4.60) -- (0.74,0.00);\node[below] at (0.43,-0.08) {1};
\draw[gray!25] (3.61,4.60) -- (3.61,0.00);\node[below] at (2.10,-0.08) {1.5};
\draw[gray!25] (5.63,4.60) -- (5.63,0.00);\node[below] at (3.28,-0.08) {2};
\draw[gray!25] (7.20,4.60) -- (7.20,0.00);\node[below] at (7.20,-0.08) {2.5};
\draw[gray!25] (0,4.60) -- (7.2,4.60);\node[left] at (-0.08,4.60) {100};
\draw[gray!25] (0,3.64) -- (7.2,3.64);\node[left] at (-0.08,3.64) {99};
\draw[gray!25] (0,2.68) -- (7.2,2.68);\node[left] at (-0.08,2.68) {98};
\draw[gray!25] (0,1.72) -- (7.2,1.72);\node[left] at (-0.08,1.72) {97};
\draw[gray!25] (0,0.77) -- (7.2,0.77);\node[left] at (-0.08,0.77) {96};
\draw[->] (0,0) -- (7.45,0);\draw[->] (0,0) -- (0,4.80);
\node[below] at (3.60,-0.55) {Paired elapsed-time ratio vs stock level 2 (log scale)};
\node[rotate=90] at (-1.0,2.30) {Held-out output vs stock level 2 (\% of stock)};
\draw[dashed,thick,provednavy] (0.74,4.60) -- (0.82,4.30) -- (1.27,3.92) -- (4.57,3.39) -- (4.89,1.65);
\filldraw[fill=stockpurple,draw=black,thick] (0.74,4.60) circle (2.7pt);
\node[anchor=west] at (1.00,4.58) {Stock L2};
\filldraw[fill=provednavy,draw=black,line width=0.4pt] (0.82,4.30) -- ++(-3.2pt,-2.6pt) -- ++(6.4pt,0pt) -- cycle;
\node[anchor=west,font=\scriptsize\bfseries] at (1.06,4.30) {1};
\filldraw[fill=provednavy,draw=black,line width=0.4pt] (1.46,3.92) -- ++(-3.2pt,-2.6pt) -- ++(6.4pt,0pt) -- cycle;
\node[anchor=west,font=\scriptsize\bfseries] at (1.58,3.74) {2};
\filldraw[fill=provednavy,draw=black,line width=0.4pt] (1.27,3.92) -- ++(-3.2pt,-2.6pt) -- ++(6.4pt,0pt) -- cycle;
\node[anchor=west,font=\scriptsize\bfseries] at (1.55,4.10) {3};
\filldraw[fill=provednavy,draw=black,line width=0.4pt] (4.57,3.39) -- ++(-3.2pt,-2.6pt) -- ++(6.4pt,0pt) -- cycle;
\node[anchor=west,font=\scriptsize\bfseries] at (4.81,3.39) {4};
\filldraw[fill=provednavy,draw=black,line width=0.4pt] (4.89,1.65) -- ++(-3.2pt,-2.6pt) -- ++(6.4pt,0pt) -- cycle;
\node[anchor=east,font=\scriptsize\bfseries] at (4.64,1.65) {5};
\filldraw[fill=stockpurple,draw=black,thick] (0.25,-1.15) circle (2.7pt);
\node[anchor=west] at (0.42,-1.15) {Stock (existing)};
\filldraw[fill=provednavy,draw=black,line width=0.4pt] (3.35,-1.15) -- ++(-3.2pt,-2.6pt) -- ++(6.4pt,0pt) -- cycle;
\node[anchor=west] at (3.52,-1.15) {Genetic improvement};
\end{scope}
\end{tikzpicture}}
\caption{Proof-preserving genetic improvement. 
Results use the held-out evaluation set and compare against
the unmodified version of FastLZ at  Level~2. 
Numbers are the rows of Table~\ref{tab:fastlz-ppgi}. 
Points that lie towards the lower and further left are better,
and both axes are cut to focus on the differences. 
The purple
circle is the unmodified version of FastLZ, 
while triangles are genetic improvements that are proved correct.}
\label{fig:fastlz-pareto}
\end{figure}
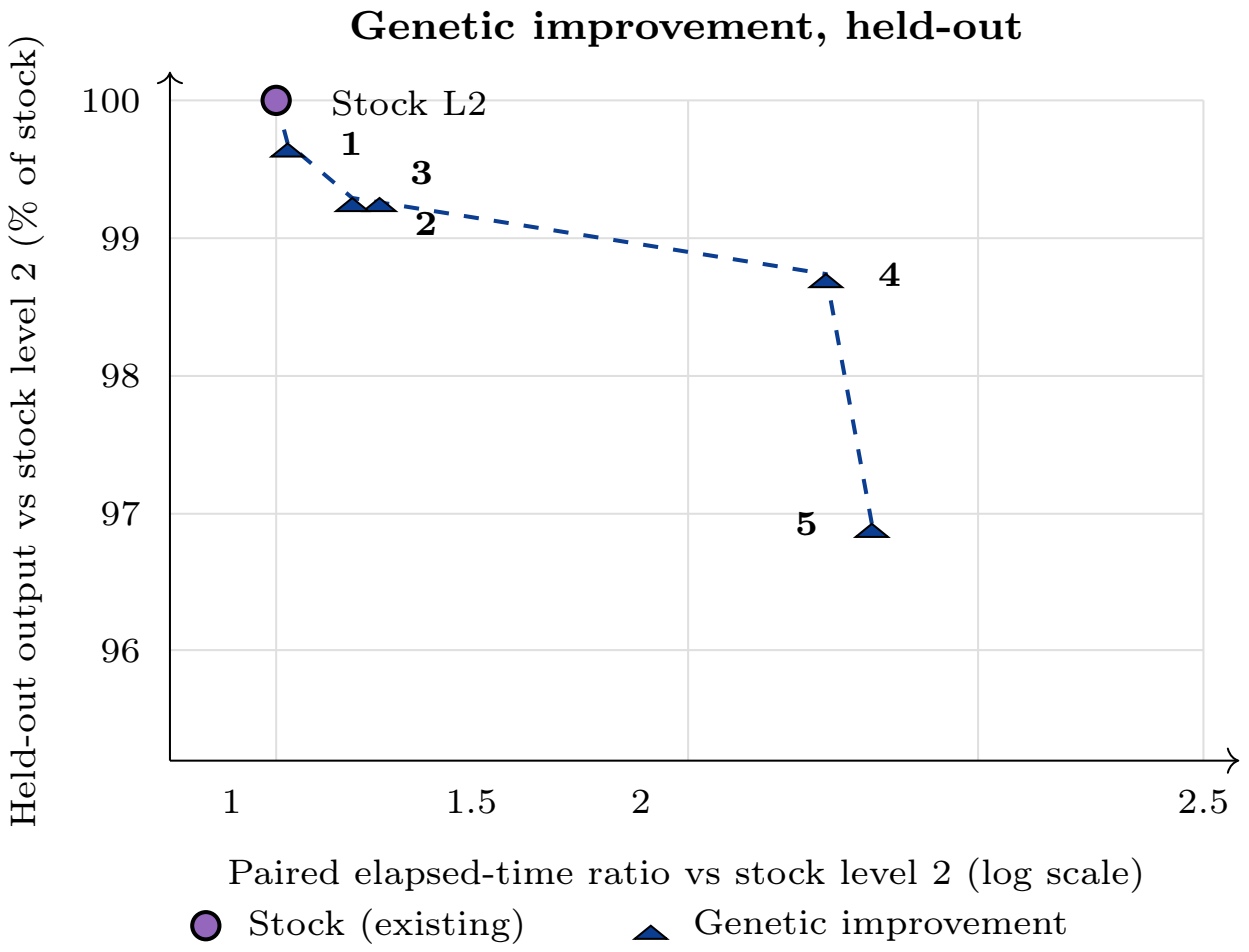

We use proof only for correctness (not performance nor any other operational characteristics).
For each proved version, the top-level round-trip theorem above was proved
for the exact changed version, while empirical measurement shows how much each version improves.
More work is required to explore which improvements can themselves be
proved, and whether useful upper bounds on output size or execution time
can be proved.

\begin{figure}[!tbp]
\centering
\definecolor{existingblue}{RGB}{141,169,196}
\definecolor{stockpurple}{RGB}{148,103,189}
\definecolor{provednavy}{RGB}{11,61,145}
\definecolor{bytesred}{RGB}{215,48,31}
\definecolor{testamber}{RGB}{224,130,20}
\resizebox{0.5\textwidth}{!}{
\begin{tikzpicture}[font=\scriptsize]
\node[font=\footnotesize\bfseries] at (3.60,5.10) {Proved specialisation by input class, held-out};
\draw[gray!25] (0.62,4.60) -- (0.62,0.00);\node[below] at (0.28,-0.08) {1};
\draw[gray!25] (3.06,4.60) -- (3.06,0.00);\node[below] at (1.38,-0.08) {1.5};
\draw[gray!25] (4.77,4.60) -- (4.77,0.00);\node[below] at (2.15,-0.08) {2};
\draw[gray!25] (7.20,4.60) -- (7.20,0.00);\node[below] at (7.20,-0.08) {3};
\draw[gray!25] (0,4.31) -- (7.2,4.31);\node[left] at (-0.08,4.31) {101};
\draw[gray!25] (0,3.74) -- (7.2,3.74);\node[left] at (-0.08,3.74) {100};
\draw[gray!25] (0,3.16) -- (7.2,3.16);\node[left] at (-0.08,3.16) {99};
\draw[gray!25] (0,2.59) -- (7.2,2.59);\node[left] at (-0.08,2.59) {98};
\draw[gray!25] (0,2.01) -- (7.2,2.01);\node[left] at (-0.08,2.01) {97};
\draw[gray!25] (0,1.44) -- (7.2,1.44);\node[left] at (-0.08,1.44) {96};
\draw[gray!25] (0,0.86) -- (7.2,0.86);\node[left] at (-0.08,0.86) {95};
\draw[gray!25] (0,0.29) -- (7.2,0.29);\node[left] at (-0.08,0.29) {94};
\draw[thick] (0,3.74) -- (7.2,3.74);
\draw[->] (0,0) -- (7.45,0);\draw[->] (0,0) -- (0,4.80);
\node[below] at (3.60,-0.55) {Paired elapsed-time ratio vs stock level 2, same class (log scale)};
\node[rotate=90] at (-1.0,2.30) {Output vs stock level 2, same class (\% of stock)};
\draw[existingblue] (0.62,3.74) -- (1.33,3.30) -- (3.88,1.49);
\filldraw[fill=provednavy,draw=black,line width=0.4pt] (1.33,3.30) -- ++(-2.0pt,-1.6pt) -- ++(4.0pt,0pt) -- cycle;
\filldraw[fill=provednavy,draw=black,line width=0.4pt] (3.88,1.49) -- ++(-2.0pt,-1.6pt) -- ++(4.0pt,0pt) -- cycle;
\draw[gray,thin] (3.88,1.49) -- (5.00,1.72);
\node[anchor=west] at (5.05,1.72) {General 96\%};
\draw[existingblue] (0.62,3.74) -- (1.20,3.41) -- (4.01,1.21);
\filldraw[fill=provednavy,draw=black,line width=0.4pt] (1.20,3.41) -- ++(-2.0pt,-1.6pt) -- ++(4.0pt,0pt) -- cycle;
\filldraw[fill=provednavy,draw=black,line width=0.4pt] (4.01,1.21) -- ++(-2.0pt,-1.6pt) -- ++(4.0pt,0pt) -- cycle;
\draw[gray,thin] (4.01,1.21) -- (5.00,1.06);
\node[anchor=west] at (5.05,1.06) {Text/code 96\%};
\draw[existingblue] (0.62,3.74) -- (1.26,3.06) -- (4.50,1.64);
\filldraw[fill=provednavy,draw=black,line width=0.4pt] (1.26,3.06) -- ++(-2.0pt,-1.6pt) -- ++(4.0pt,0pt) -- cycle;
\filldraw[fill=provednavy,draw=black,line width=0.4pt] (4.50,1.64) -- ++(-2.0pt,-1.6pt) -- ++(4.0pt,0pt) -- cycle;
\draw[gray,thin] (4.50,1.64) -- (5.00,2.05);
\node[anchor=west] at (5.05,2.05) {Structured 96\%};
\draw[existingblue] (0.62,3.74) -- (1.06,4.49) -- (3.93,0.85);
\filldraw[fill=provednavy,draw=black,line width=0.4pt] (1.06,4.49) -- ++(-2.0pt,-1.6pt) -- ++(4.0pt,0pt) -- cycle;
\filldraw[fill=provednavy,draw=black,line width=0.4pt] (3.93,0.85) -- ++(-2.0pt,-1.6pt) -- ++(4.0pt,0pt) -- cycle;
\draw[gray,thin] (3.93,0.85) -- (5.00,0.73);
\node[anchor=west] at (5.05,0.73) {Run-heavy 95\%};
\draw[existingblue] (0.62,3.74) -- (0.98,3.71) -- (4.28,3.09);
\filldraw[fill=provednavy,draw=black,line width=0.4pt] (0.98,3.71) -- ++(-2.0pt,-1.6pt) -- ++(4.0pt,0pt) -- cycle;
\filldraw[fill=provednavy,draw=black,line width=0.4pt] (4.28,3.09) -- ++(-2.0pt,-1.6pt) -- ++(4.0pt,0pt) -- cycle;
\node[anchor=west] at (4.59,3.09) {Small 99\%};
\draw[existingblue] (0.62,3.74) -- (1.20,2.92) -- (4.68,1.27);
\filldraw[fill=provednavy,draw=black,line width=0.4pt] (1.20,2.92) -- ++(-2.0pt,-1.6pt) -- ++(4.0pt,0pt) -- cycle;
\filldraw[fill=provednavy,draw=black,line width=0.4pt] (4.68,1.27) -- ++(-2.0pt,-1.6pt) -- ++(4.0pt,0pt) -- cycle;
\draw[gray,thin] (4.68,1.27) -- (5.00,1.39);
\node[anchor=west] at (5.05,1.39) {Large 96\%};
\filldraw[fill=stockpurple,draw=black,thick] (0.62,3.74) circle (2.4pt);
\draw[existingblue] (0.25,-2.05) -- (0.85,-2.05);
\node[anchor=west] at (0.95,-2.05) {lineage for one class};
\filldraw[fill=provednavy,draw=black,line width=0.4pt] (3.55,-2.05) -- ++(-2.0pt,-1.6pt) -- ++(4.0pt,0pt) -- cycle;
\node[anchor=west] at (3.72,-2.05) {2 then 5};
\end{tikzpicture}}
\caption{Proof-preserving genetic improvement. 
Proved specialisation by
input class on held-out files. 
Each pale line is a lineage for one class,
normalised within that class: unmodified FastLZ at Level~2, 
then rows 2 and 5 of
Table~\ref{tab:fastlz-ppgi}. Table~\ref{tab:fastlz-classes} defines the specialization classes. Labels give the
row 5 output in each class.
Points that lie to the lower and further left are better, 
and both axes are cut to show the
differences. 
The purple circle at the left is unmodified FastLZ at Level~2 (time ratio
1.0, and output 100\%). 
All triangles here are new proved genetic-
improvement solutions.}
\label{fig:fastlz-per-class}
\end{figure}
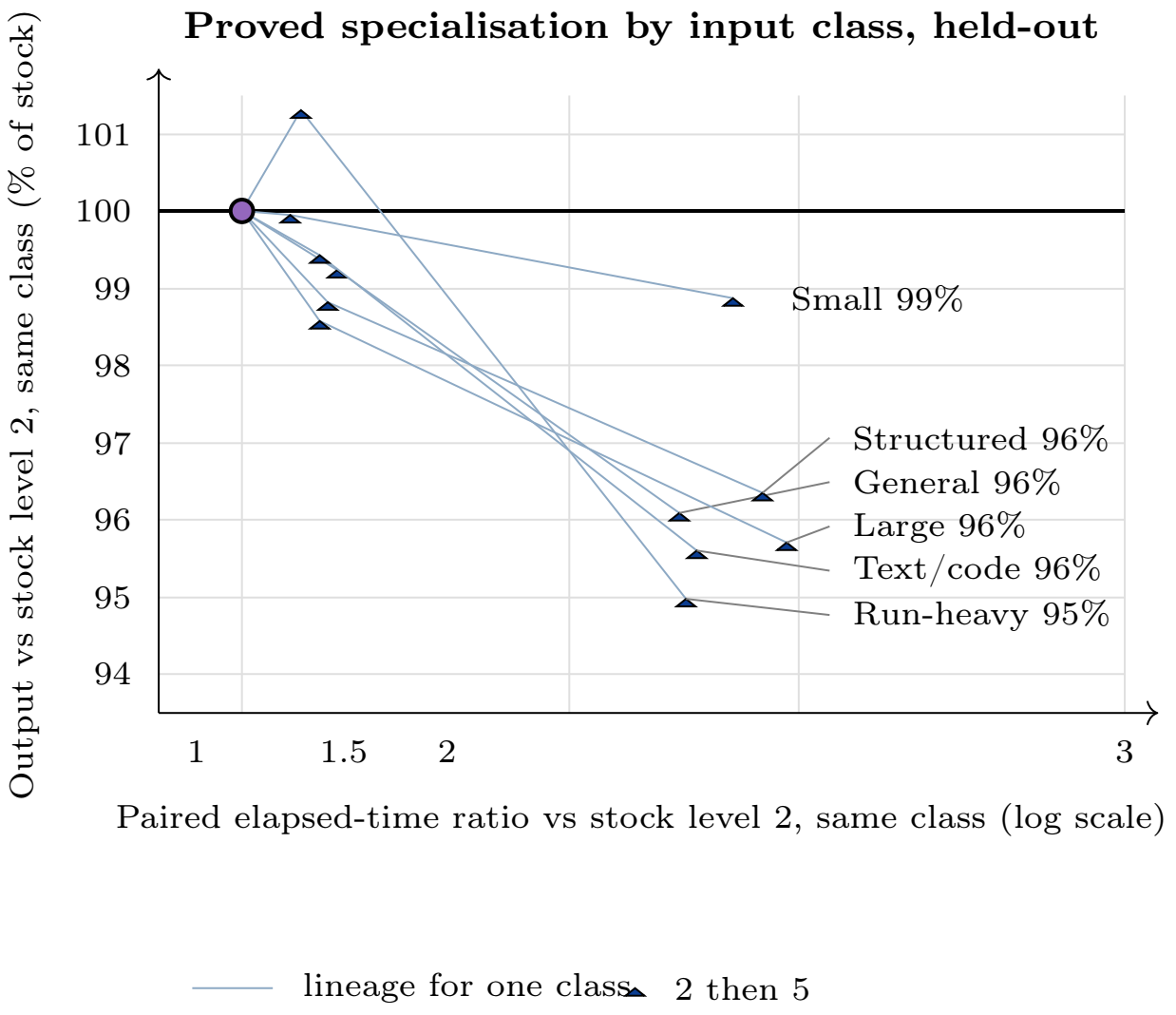

Table~\ref{tab:fastlz-ppgi} gives the Level-2 results and C code size change. 
Figure~\ref{fig:fastlz-pareto} plots the Pareto front for the held-out
data. 
Figure~\ref{fig:fastlz-per-class} shows the same results, but grouped by input sub-class (to assess the degree of improvement for each possible candidate for specialization). 
Overall, these results indicate that it is possible to find  Pareto optimal changes to the code and to 
perform proof repairs to assure that each candidate Pareto  optimal solution maintains the overall top level round-trip theorem.

\begin{table*}[!tp]
\centering
\caption{Genetic improvement results.
The last four rows are separate alternatives built
on the Combined row. 
``Vs stock'' means compared with the original FastLZ level~2, with no
improvement. 
``Vs combined'' means compared with the Combined row, so it
shows the effect of the one further change on its own. }
\label{tab:fastlz-ppgi}
\scriptsize
\setlength{\tabcolsep}{3pt}
\renewcommand{\arraystretch}{1.2}
\resizebox{\textwidth}{!}{%
\begin{tabular}{@{}>{\raggedright\arraybackslash}p{0.55cm} >{\raggedright\arraybackslash}p{1.95cm} >{\raggedright\arraybackslash}p{2.25cm} >{\raggedright\arraybackslash}p{5.10cm} >{\raggedright\arraybackslash}p{2.25cm} >{\raggedright\arraybackslash}p{2.30cm} >{\raggedright\arraybackslash}p{2.45cm}@{}}
\toprule
\textbf{No.} & \textbf{Program} & \textbf{One change or combined?} & \textbf{What changes, in plain terms} & \textbf{Held-out bytes} & \textbf{Held-out time ratio} & \textbf{C change} \\
\midrule
1 & Boundary insertion & Single change to stock & Remember one more place where text occurred: one byte after the start of each repeat found. A later repeat starting there can now be found & -0.31\% vs stock & 1.012 vs stock & C +4/-0 \\
\midrule[0.25pt]
2 & Combined & Several changes combined & Keep Boundary insertion. Also use different arithmetic to spread short pieces through the index, and use an 8,192-slot index & -0.71\% vs stock & 1.107 vs stock & C +6/-3 \\
\midrule[0.25pt]
3 & Combined plus far gate & Combined, plus one further change & Skip a repeat that lies at least 8,192 bytes back when it is no more than 5 bytes long. Such short distant copies are poor value & -0.71\% vs stock & 0.975 vs combined & C +1/-0 \\
\midrule[0.25pt]
4 & Lazy matching & Combined, plus one further change & Look one byte ahead before taking a repeat. Wait when the next repeat is at least 2 bytes longer. The rule is not used to switch from a nearby to a distant copy & -1.3\% vs stock & 1.553 vs combined & C +32/-0 \\
\midrule[0.25pt]
5 & Two-candidate hashing & Combined, plus one further change & The index remembers the last two places for each short piece, not just one. Check both, and use the longer repeat that really matches & -3.1\% vs stock & 1.627 vs combined & C +36/-1 \\
\midrule[0.25pt]
6 & Hash table 16,384 slots & Combined, plus one further change & Make the index larger, with 16,384 slots, by doubling both hash tables. Fewer remembered places are overwritten. This row is measured on large-block files only & -0.29\% vs combined, large-block only & 1.019 vs combined, large-block only & C +1/-1 \\
\bottomrule
\end{tabular}
}
\end{table*}

\subsection{Deep Parameter Optimisation}
\label{sec:poc-deep-params}

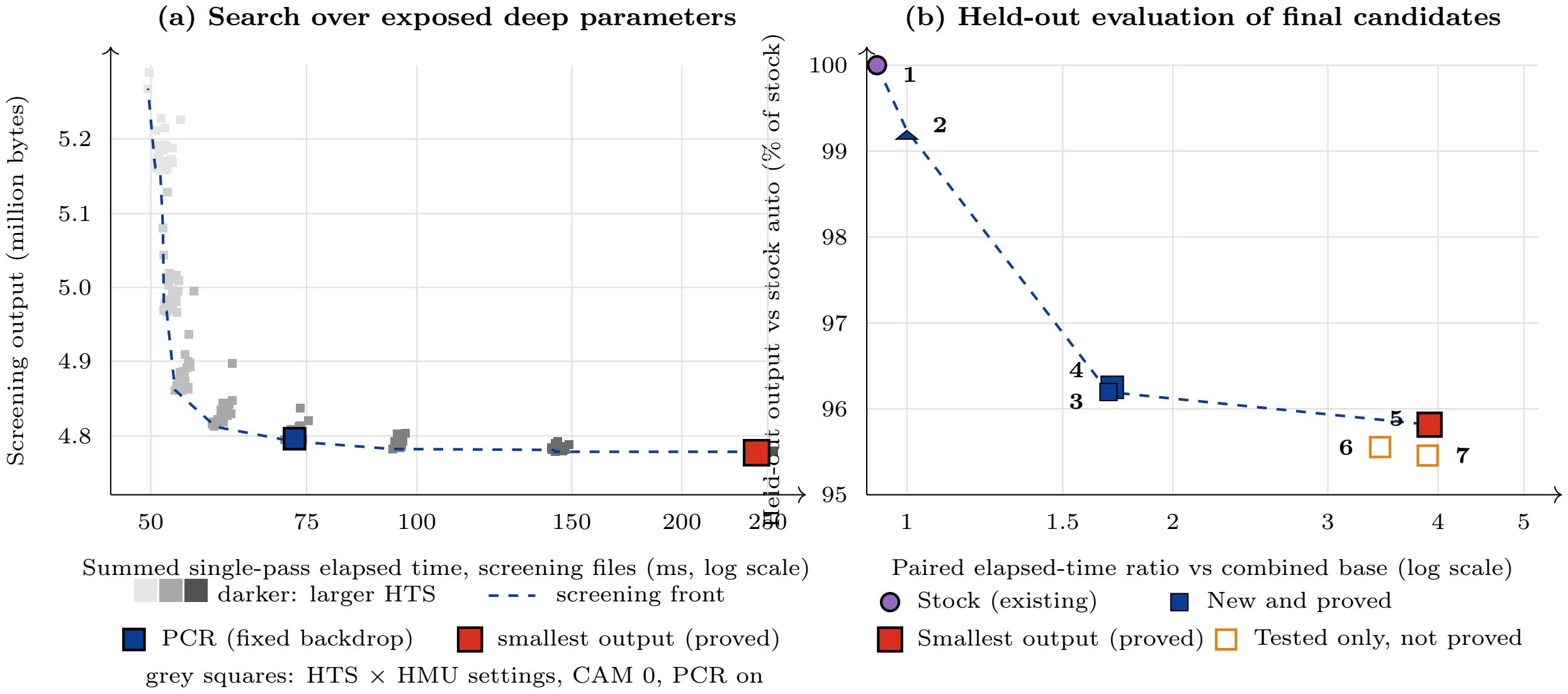
\begin{figure*}[!tp]
\centering
\definecolor{existingblue}{RGB}{141,169,196}
\definecolor{stockpurple}{RGB}{148,103,189}
\definecolor{provednavy}{RGB}{11,61,145}
\definecolor{bytesred}{RGB}{215,48,31}
\definecolor{testamber}{RGB}{224,130,20}
\resizebox{\textwidth}{!}{%
\begin{tikzpicture}[font=\scriptsize]
\begin{scope}[xshift=8.1cm]
\node[font=\footnotesize\bfseries] at (3.60,5.10) {(b) Held-out evaluation of final candidates};
\draw[gray!25] (0.43,4.60) -- (0.43,0.00);\node[below] at (0.43,-0.08) {1};
\draw[gray!25] (2.10,4.60) -- (2.10,0.00);\node[below] at (2.10,-0.08) {1.5};
\draw[gray!25] (3.28,4.60) -- (3.28,0.00);\node[below] at (3.28,-0.08) {2};
\draw[gray!25] (4.94,4.60) -- (4.94,0.00);\node[below] at (4.94,-0.08) {3};
\draw[gray!25] (6.12,4.60) -- (6.12,0.00);\node[below] at (6.12,-0.08) {4};
\draw[gray!25] (7.04,4.60) -- (7.04,0.00);\node[below] at (7.04,-0.08) {5};
\draw[gray!25] (0,4.60) -- (7.2,4.60);\node[left] at (-0.08,4.60) {100};
\draw[gray!25] (0,3.68) -- (7.2,3.68);\node[left] at (-0.08,3.68) {99};
\draw[gray!25] (0,2.76) -- (7.2,2.76);\node[left] at (-0.08,2.76) {98};
\draw[gray!25] (0,1.84) -- (7.2,1.84);\node[left] at (-0.08,1.84) {97};
\draw[gray!25] (0,0.92) -- (7.2,0.92);\node[left] at (-0.08,0.92) {96};
\draw[gray!25] (0,0.00) -- (7.2,0.00);\node[left] at (-0.08,0.00) {95};
\draw[->] (0,0) -- (7.45,0);\draw[->] (0,0) -- (0,4.80);
\node[below] at (3.60,-0.55) {Paired elapsed-time ratio vs combined base (log scale)};
\node[rotate=90] at (-1.0,2.30) {Held-out output vs stock auto (\% of stock)};
\draw[dashed,thick,provednavy] (0.11,4.60) -- (0.43,3.90) -- (2.59,1.10) -- (6.03,0.75);
\filldraw[fill=stockpurple,draw=black,thick] (0.11,4.60) circle (2.7pt);
\node[anchor=west,font=\scriptsize\bfseries] at (0.26,4.50) {1};
\filldraw[fill=provednavy,draw=black,line width=0.4pt] (0.43,3.90) -- ++(-3.2pt,-2.6pt) -- ++(6.4pt,0pt) -- cycle;
\node[anchor=west,font=\scriptsize\bfseries] at (0.58,3.96) {2};
\filldraw[fill=provednavy,draw=black,line width=0.4pt] ($(2.63,1.15)+(-3.4pt,-3.4pt)$) rectangle ++(6.8pt,6.8pt);
\filldraw[fill=provednavy,draw=black,line width=0.4pt] ($(2.59,1.10)+(-2.6pt,-2.6pt)$) rectangle ++(5.2pt,5.2pt);
\node[anchor=east,font=\scriptsize\bfseries] at (2.45,1.00) {3};
\node[anchor=east,font=\scriptsize\bfseries] at (2.45,1.34) {4};
\filldraw[fill=white,draw=testamber,thick] ($(5.50,0.51)+(-3pt,-3pt)$) rectangle ++(6pt,6pt);
\node[anchor=east,font=\scriptsize\bfseries] at (5.34,0.51) {6};
\filldraw[fill=bytesred,draw=black,thick] ($(6.03,0.75)+(-3.6pt,-3.6pt)$) rectangle ++(7.2pt,7.2pt);
\node[anchor=east,font=\scriptsize\bfseries] at (5.88,0.82) {5};
\filldraw[fill=white,draw=testamber,thick] ($(6.01,0.42)+(-3pt,-3pt)$) rectangle ++(6pt,6pt);
\node[anchor=west,font=\scriptsize\bfseries] at (6.18,0.42) {7};
\filldraw[fill=stockpurple,draw=black,thick] (0.25,-1.15) circle (2.7pt);
\node[anchor=west] at (0.42,-1.15) {Stock (existing)};
\filldraw[fill=provednavy,draw=black,line width=0.4pt] ($(3.35,-1.15)+(-2.6pt,-2.6pt)$) rectangle ++(5.2pt,5.2pt);
\node[anchor=west] at (3.52,-1.15) {New and proved};
\filldraw[fill=bytesred,draw=black,thick] ($(0.25,-1.55)+(-3.6pt,-3.6pt)$) rectangle ++(7.2pt,7.2pt);
\node[anchor=west] at (0.42,-1.55) {Smallest output (proved)};
\filldraw[fill=white,draw=testamber,thick] ($(3.85,-1.55)+(-3pt,-3pt)$) rectangle ++(6pt,6pt);
\node[anchor=west] at (4.02,-1.55) {Tested only, not proved};
\end{scope}
\begin{scope}[xshift=0.0cm]
\node[font=\footnotesize\bfseries] at (3.60,5.10) {(a) Search over exposed deep parameters};
\draw[gray!25] (0.43,0) -- (0.43,4.6);\node[below] at (0.43,-0.08) {50};
\draw[gray!25] (2.10,0) -- (2.10,4.6);\node[below] at (2.10,-0.08) {75};
\draw[gray!25] (3.28,0) -- (3.28,4.6);\node[below] at (3.28,-0.08) {100};
\draw[gray!25] (4.94,0) -- (4.94,4.6);\node[below] at (4.94,-0.08) {150};
\draw[gray!25] (6.12,0) -- (6.12,4.6);\node[below] at (6.12,-0.08) {200};
\draw[gray!25] (7.04,0) -- (7.04,4.6);\node[below] at (7.04,-0.08) {250};
\draw[gray!25] (0,0.63) -- (7.2,0.63);\node[left] at (-0.08,0.63) {4.8};
\draw[gray!25] (0,1.43) -- (7.2,1.43);\node[left] at (-0.08,1.43) {4.9};
\draw[gray!25] (0,2.22) -- (7.2,2.22);\node[left] at (-0.08,2.22) {5.0};
\draw[gray!25] (0,3.01) -- (7.2,3.01);\node[left] at (-0.08,3.01) {5.1};
\draw[gray!25] (0,3.81) -- (7.2,3.81);\node[left] at (-0.08,3.81) {5.2};
\draw[->] (0,0) -- (7.45,0);\draw[->] (0,0) -- (0,4.80);
\node[below] at (3.60,-0.55) {Summed single-pass elapsed time, screening files (ms, log scale)};
\node[rotate=90] at (-1.0,2.30) {Screening output (million bytes)};
\fill[black!10!white] ($(0.54,3.57)+(-1.3pt,-1.3pt)$) rectangle ++(2.6pt,2.6pt);
\fill[black!10!white] ($(0.48,3.50)+(-1.3pt,-1.3pt)$) rectangle ++(2.6pt,2.6pt);
\fill[black!10!white] ($(0.51,3.74)+(-1.3pt,-1.3pt)$) rectangle ++(2.6pt,2.6pt);
\fill[black!10!white] ($(0.60,3.55)+(-1.3pt,-1.3pt)$) rectangle ++(2.6pt,2.6pt);
\fill[black!10!white] ($(0.60,3.56)+(-1.3pt,-1.3pt)$) rectangle ++(2.6pt,2.6pt);
\fill[black!10!white] ($(0.58,3.48)+(-1.3pt,-1.3pt)$) rectangle ++(2.6pt,2.6pt);
\fill[black!10!white] ($(0.49,3.90)+(-1.3pt,-1.3pt)$) rectangle ++(2.6pt,2.6pt);
\fill[black!10!white] ($(0.57,3.55)+(-1.3pt,-1.3pt)$) rectangle ++(2.6pt,2.6pt);
\fill[black!10!white] ($(0.53,3.55)+(-1.3pt,-1.3pt)$) rectangle ++(2.6pt,2.6pt);
\fill[black!10!white] ($(0.52,3.68)+(-1.3pt,-1.3pt)$) rectangle ++(2.6pt,2.6pt);
\fill[black!10!white] ($(0.55,3.70)+(-1.3pt,-1.3pt)$) rectangle ++(2.6pt,2.6pt);
\fill[black!10!white] ($(0.58,3.93)+(-1.3pt,-1.3pt)$) rectangle ++(2.6pt,2.6pt);
\fill[black!10!white] ($(0.53,3.48)+(-1.3pt,-1.3pt)$) rectangle ++(2.6pt,2.6pt);
\fill[black!10!white] ($(0.51,3.61)+(-1.3pt,-1.3pt)$) rectangle ++(2.6pt,2.6pt);
\fill[black!10!white] ($(0.55,3.55)+(-1.3pt,-1.3pt)$) rectangle ++(2.6pt,2.6pt);
\fill[black!10!white] ($(0.65,3.59)+(-1.3pt,-1.3pt)$) rectangle ++(2.6pt,2.6pt);
\fill[black!10!white] ($(0.61,3.73)+(-1.3pt,-1.3pt)$) rectangle ++(2.6pt,2.6pt);
\fill[black!10!white] ($(0.56,3.69)+(-1.3pt,-1.3pt)$) rectangle ++(2.6pt,2.6pt);
\fill[black!10!white] ($(0.66,3.56)+(-1.3pt,-1.3pt)$) rectangle ++(2.6pt,2.6pt);
\fill[black!10!white] ($(0.66,3.71)+(-1.3pt,-1.3pt)$) rectangle ++(2.6pt,2.6pt);
\fill[black!10!white] ($(0.47,3.57)+(-1.3pt,-1.3pt)$) rectangle ++(2.6pt,2.6pt);
\fill[black!10!white] ($(0.58,3.75)+(-1.3pt,-1.3pt)$) rectangle ++(2.6pt,2.6pt);
\fill[black!10!white] ($(0.54,3.69)+(-1.3pt,-1.3pt)$) rectangle ++(2.6pt,2.6pt);
\fill[black!10!white] ($(0.75,4.02)+(-1.3pt,-1.3pt)$) rectangle ++(2.6pt,2.6pt);
\fill[black!10!white] ($(0.54,4.03)+(-1.3pt,-1.3pt)$) rectangle ++(2.6pt,2.6pt);
\fill[black!10!white] ($(0.60,3.50)+(-1.3pt,-1.3pt)$) rectangle ++(2.6pt,2.6pt);
\fill[black!10!white] ($(0.51,3.60)+(-1.3pt,-1.3pt)$) rectangle ++(2.6pt,2.6pt);
\fill[black!10!white] ($(0.58,3.57)+(-1.3pt,-1.3pt)$) rectangle ++(2.6pt,2.6pt);
\fill[black!10!white] ($(0.40,4.35)+(-1.3pt,-1.3pt)$) rectangle ++(2.6pt,2.6pt);
\fill[black!10!white] ($(0.53,3.57)+(-1.3pt,-1.3pt)$) rectangle ++(2.6pt,2.6pt);
\fill[black!10!white] ($(0.61,3.53)+(-1.3pt,-1.3pt)$) rectangle ++(2.6pt,2.6pt);
\fill[black!10!white] ($(0.41,4.52)+(-1.3pt,-1.3pt)$) rectangle ++(2.6pt,2.6pt);
\fill[black!18!white] ($(0.64,2.03)+(-1.3pt,-1.3pt)$) rectangle ++(2.6pt,2.6pt);
\fill[black!18!white] ($(0.61,1.98)+(-1.3pt,-1.3pt)$) rectangle ++(2.6pt,2.6pt);
\fill[black!18!white] ($(0.73,2.30)+(-1.3pt,-1.3pt)$) rectangle ++(2.6pt,2.6pt);
\fill[black!18!white] ($(0.71,1.95)+(-1.3pt,-1.3pt)$) rectangle ++(2.6pt,2.6pt);
\fill[black!18!white] ($(0.70,2.07)+(-1.3pt,-1.3pt)$) rectangle ++(2.6pt,2.6pt);
\fill[black!18!white] ($(0.70,2.10)+(-1.3pt,-1.3pt)$) rectangle ++(2.6pt,2.6pt);
\fill[black!18!white] ($(0.66,2.19)+(-1.3pt,-1.3pt)$) rectangle ++(2.6pt,2.6pt);
\fill[black!18!white] ($(0.57,1.97)+(-1.3pt,-1.3pt)$) rectangle ++(2.6pt,2.6pt);
\fill[black!18!white] ($(0.63,2.09)+(-1.3pt,-1.3pt)$) rectangle ++(2.6pt,2.6pt);
\fill[black!18!white] ($(0.62,2.24)+(-1.3pt,-1.3pt)$) rectangle ++(2.6pt,2.6pt);
\fill[black!18!white] ($(0.66,2.06)+(-1.3pt,-1.3pt)$) rectangle ++(2.6pt,2.6pt);
\fill[black!18!white] ($(0.63,2.37)+(-1.3pt,-1.3pt)$) rectangle ++(2.6pt,2.6pt);
\fill[black!18!white] ($(0.60,1.96)+(-1.3pt,-1.3pt)$) rectangle ++(2.6pt,2.6pt);
\fill[black!18!white] ($(0.66,2.14)+(-1.3pt,-1.3pt)$) rectangle ++(2.6pt,2.6pt);
\fill[black!18!white] ($(0.59,2.01)+(-1.3pt,-1.3pt)$) rectangle ++(2.6pt,2.6pt);
\fill[black!18!white] ($(0.58,2.06)+(-1.3pt,-1.3pt)$) rectangle ++(2.6pt,2.6pt);
\fill[black!18!white] ($(0.67,2.12)+(-1.3pt,-1.3pt)$) rectangle ++(2.6pt,2.6pt);
\fill[black!18!white] ($(0.65,2.31)+(-1.3pt,-1.3pt)$) rectangle ++(2.6pt,2.6pt);
\fill[black!18!white] ($(0.66,2.00)+(-1.3pt,-1.3pt)$) rectangle ++(2.6pt,2.6pt);
\fill[black!18!white] ($(0.73,2.29)+(-1.3pt,-1.3pt)$) rectangle ++(2.6pt,2.6pt);
\fill[black!18!white] ($(0.61,2.09)+(-1.3pt,-1.3pt)$) rectangle ++(2.6pt,2.6pt);
\fill[black!18!white] ($(0.70,2.35)+(-1.3pt,-1.3pt)$) rectangle ++(2.6pt,2.6pt);
\fill[black!18!white] ($(0.72,2.18)+(-1.3pt,-1.3pt)$) rectangle ++(2.6pt,2.6pt);
\fill[black!18!white] ($(0.61,2.30)+(-1.3pt,-1.3pt)$) rectangle ++(2.6pt,2.6pt);
\fill[black!18!white] ($(0.57,2.57)+(-1.3pt,-1.3pt)$) rectangle ++(2.6pt,2.6pt);
\fill[black!18!white] ($(0.65,1.99)+(-1.3pt,-1.3pt)$) rectangle ++(2.6pt,2.6pt);
\fill[black!18!white] ($(0.67,2.13)+(-1.3pt,-1.3pt)$) rectangle ++(2.6pt,2.6pt);
\fill[black!18!white] ($(0.63,2.00)+(-1.3pt,-1.3pt)$) rectangle ++(2.6pt,2.6pt);
\fill[black!18!white] ($(0.56,2.86)+(-1.3pt,-1.3pt)$) rectangle ++(2.6pt,2.6pt);
\fill[black!18!white] ($(0.58,2.03)+(-1.3pt,-1.3pt)$) rectangle ++(2.6pt,2.6pt);
\fill[black!18!white] ($(0.65,2.00)+(-1.3pt,-1.3pt)$) rectangle ++(2.6pt,2.6pt);
\fill[black!18!white] ($(0.61,3.24)+(-1.3pt,-1.3pt)$) rectangle ++(2.6pt,2.6pt);
\fill[black!26!white] ($(0.80,1.20)+(-1.3pt,-1.3pt)$) rectangle ++(2.6pt,2.6pt);
\fill[black!26!white] ($(0.83,1.13)+(-1.3pt,-1.3pt)$) rectangle ++(2.6pt,2.6pt);
\fill[black!26!white] ($(0.85,1.37)+(-1.3pt,-1.3pt)$) rectangle ++(2.6pt,2.6pt);
\fill[black!26!white] ($(0.76,1.12)+(-1.3pt,-1.3pt)$) rectangle ++(2.6pt,2.6pt);
\fill[black!26!white] ($(0.73,1.17)+(-1.3pt,-1.3pt)$) rectangle ++(2.6pt,2.6pt);
\fill[black!26!white] ($(0.79,1.28)+(-1.3pt,-1.3pt)$) rectangle ++(2.6pt,2.6pt);
\fill[black!26!white] ($(0.74,1.18)+(-1.3pt,-1.3pt)$) rectangle ++(2.6pt,2.6pt);
\fill[black!26!white] ($(0.69,1.12)+(-1.3pt,-1.3pt)$) rectangle ++(2.6pt,2.6pt);
\fill[black!26!white] ($(0.78,1.19)+(-1.3pt,-1.3pt)$) rectangle ++(2.6pt,2.6pt);
\fill[black!26!white] ($(0.74,1.29)+(-1.3pt,-1.3pt)$) rectangle ++(2.6pt,2.6pt);
\fill[black!26!white] ($(0.73,1.20)+(-1.3pt,-1.3pt)$) rectangle ++(2.6pt,2.6pt);
\fill[black!26!white] ($(0.84,1.41)+(-1.3pt,-1.3pt)$) rectangle ++(2.6pt,2.6pt);
\fill[black!26!white] ($(0.77,1.17)+(-1.3pt,-1.3pt)$) rectangle ++(2.6pt,2.6pt);
\fill[black!26!white] ($(0.80,1.21)+(-1.3pt,-1.3pt)$) rectangle ++(2.6pt,2.6pt);
\fill[black!26!white] ($(0.71,1.17)+(-1.3pt,-1.3pt)$) rectangle ++(2.6pt,2.6pt);
\fill[black!26!white] ($(0.76,1.28)+(-1.3pt,-1.3pt)$) rectangle ++(2.6pt,2.6pt);
\fill[black!26!white] ($(0.73,1.21)+(-1.3pt,-1.3pt)$) rectangle ++(2.6pt,2.6pt);
\fill[black!26!white] ($(0.83,1.41)+(-1.3pt,-1.3pt)$) rectangle ++(2.6pt,2.6pt);
\fill[black!26!white] ($(0.83,1.43)+(-1.3pt,-1.3pt)$) rectangle ++(2.6pt,2.6pt);
\fill[black!26!white] ($(0.82,1.36)+(-1.3pt,-1.3pt)$) rectangle ++(2.6pt,2.6pt);
\fill[black!26!white] ($(0.78,1.30)+(-1.3pt,-1.3pt)$) rectangle ++(2.6pt,2.6pt);
\fill[black!26!white] ($(0.85,1.41)+(-1.3pt,-1.3pt)$) rectangle ++(2.6pt,2.6pt);
\fill[black!26!white] ($(0.79,1.21)+(-1.3pt,-1.3pt)$) rectangle ++(2.6pt,2.6pt);
\fill[black!26!white] ($(0.74,1.31)+(-1.3pt,-1.3pt)$) rectangle ++(2.6pt,2.6pt);
\fill[black!26!white] ($(0.80,1.50)+(-1.3pt,-1.3pt)$) rectangle ++(2.6pt,2.6pt);
\fill[black!26!white] ($(0.74,1.15)+(-1.3pt,-1.3pt)$) rectangle ++(2.6pt,2.6pt);
\fill[black!26!white] ($(0.78,1.32)+(-1.3pt,-1.3pt)$) rectangle ++(2.6pt,2.6pt);
\fill[black!26!white] ($(0.75,1.19)+(-1.3pt,-1.3pt)$) rectangle ++(2.6pt,2.6pt);
\fill[black!26!white] ($(0.84,1.72)+(-1.3pt,-1.3pt)$) rectangle ++(2.6pt,2.6pt);
\fill[black!26!white] ($(0.83,1.15)+(-1.3pt,-1.3pt)$) rectangle ++(2.6pt,2.6pt);
\fill[black!26!white] ($(0.75,1.20)+(-1.3pt,-1.3pt)$) rectangle ++(2.6pt,2.6pt);
\fill[black!26!white] ($(0.89,2.18)+(-1.3pt,-1.3pt)$) rectangle ++(2.6pt,2.6pt);
\fill[black!34!white] ($(1.21,0.78)+(-1.3pt,-1.3pt)$) rectangle ++(2.6pt,2.6pt);
\fill[black!34!white] ($(1.16,0.78)+(-1.3pt,-1.3pt)$) rectangle ++(2.6pt,2.6pt);
\fill[black!34!white] ($(1.29,0.87)+(-1.3pt,-1.3pt)$) rectangle ++(2.6pt,2.6pt);
\fill[black!34!white] ($(1.17,0.75)+(-1.3pt,-1.3pt)$) rectangle ++(2.6pt,2.6pt);
\fill[black!34!white] ($(1.19,0.80)+(-1.3pt,-1.3pt)$) rectangle ++(2.6pt,2.6pt);
\fill[black!34!white] ($(1.25,0.94)+(-1.3pt,-1.3pt)$) rectangle ++(2.6pt,2.6pt);
\fill[black!34!white] ($(1.15,0.77)+(-1.3pt,-1.3pt)$) rectangle ++(2.6pt,2.6pt);
\fill[black!34!white] ($(1.18,0.78)+(-1.3pt,-1.3pt)$) rectangle ++(2.6pt,2.6pt);
\fill[black!34!white] ($(1.15,0.80)+(-1.3pt,-1.3pt)$) rectangle ++(2.6pt,2.6pt);
\fill[black!34!white] ($(1.15,0.78)+(-1.3pt,-1.3pt)$) rectangle ++(2.6pt,2.6pt);
\fill[black!34!white] ($(1.19,0.79)+(-1.3pt,-1.3pt)$) rectangle ++(2.6pt,2.6pt);
\fill[black!34!white] ($(1.21,0.89)+(-1.3pt,-1.3pt)$) rectangle ++(2.6pt,2.6pt);
\fill[black!34!white] ($(1.10,0.78)+(-1.3pt,-1.3pt)$) rectangle ++(2.6pt,2.6pt);
\fill[black!34!white] ($(1.19,0.84)+(-1.3pt,-1.3pt)$) rectangle ++(2.6pt,2.6pt);
\fill[black!34!white] ($(1.18,0.82)+(-1.3pt,-1.3pt)$) rectangle ++(2.6pt,2.6pt);
\fill[black!34!white] ($(1.20,0.90)+(-1.3pt,-1.3pt)$) rectangle ++(2.6pt,2.6pt);
\fill[black!34!white] ($(1.16,0.80)+(-1.3pt,-1.3pt)$) rectangle ++(2.6pt,2.6pt);
\fill[black!34!white] ($(1.23,0.93)+(-1.3pt,-1.3pt)$) rectangle ++(2.6pt,2.6pt);
\fill[black!34!white] ($(1.30,1.01)+(-1.3pt,-1.3pt)$) rectangle ++(2.6pt,2.6pt);
\fill[black!34!white] ($(1.11,0.78)+(-1.3pt,-1.3pt)$) rectangle ++(2.6pt,2.6pt);
\fill[black!34!white] ($(1.24,0.98)+(-1.3pt,-1.3pt)$) rectangle ++(2.6pt,2.6pt);
\fill[black!34!white] ($(1.25,0.85)+(-1.3pt,-1.3pt)$) rectangle ++(2.6pt,2.6pt);
\fill[black!34!white] ($(1.11,0.73)+(-1.3pt,-1.3pt)$) rectangle ++(2.6pt,2.6pt);
\fill[black!34!white] ($(1.25,0.95)+(-1.3pt,-1.3pt)$) rectangle ++(2.6pt,2.6pt);
\fill[black!34!white] ($(1.18,0.91)+(-1.3pt,-1.3pt)$) rectangle ++(2.6pt,2.6pt);
\fill[black!34!white] ($(1.09,0.76)+(-1.3pt,-1.3pt)$) rectangle ++(2.6pt,2.6pt);
\fill[black!34!white] ($(1.27,0.97)+(-1.3pt,-1.3pt)$) rectangle ++(2.6pt,2.6pt);
\fill[black!34!white] ($(1.15,0.81)+(-1.3pt,-1.3pt)$) rectangle ++(2.6pt,2.6pt);
\fill[black!34!white] ($(1.20,0.98)+(-1.3pt,-1.3pt)$) rectangle ++(2.6pt,2.6pt);
\fill[black!34!white] ($(1.14,0.76)+(-1.3pt,-1.3pt)$) rectangle ++(2.6pt,2.6pt);
\fill[black!34!white] ($(1.14,0.77)+(-1.3pt,-1.3pt)$) rectangle ++(2.6pt,2.6pt);
\fill[black!34!white] ($(1.30,1.41)+(-1.3pt,-1.3pt)$) rectangle ++(2.6pt,2.6pt);
\fill[black!42!white] ($(1.97,0.60)+(-1.3pt,-1.3pt)$) rectangle ++(2.6pt,2.6pt);
\fill[black!42!white] ($(1.99,0.60)+(-1.3pt,-1.3pt)$) rectangle ++(2.6pt,2.6pt);
\fill[black!42!white] ($(1.96,0.61)+(-1.3pt,-1.3pt)$) rectangle ++(2.6pt,2.6pt);
\fill[black!42!white] ($(1.91,0.60)+(-1.3pt,-1.3pt)$) rectangle ++(2.6pt,2.6pt);
\fill[black!42!white] ($(1.94,0.60)+(-1.3pt,-1.3pt)$) rectangle ++(2.6pt,2.6pt);
\fill[black!42!white] ($(2.04,0.74)+(-1.3pt,-1.3pt)$) rectangle ++(2.6pt,2.6pt);
\fill[black!42!white] ($(1.97,0.65)+(-1.3pt,-1.3pt)$) rectangle ++(2.6pt,2.6pt);
\fill[black!42!white] ($(2.06,0.59)+(-1.3pt,-1.3pt)$) rectangle ++(2.6pt,2.6pt);
\fill[black!42!white] ($(1.97,0.57)+(-1.3pt,-1.3pt)$) rectangle ++(2.6pt,2.6pt);
\fill[black!42!white] ($(1.92,0.59)+(-1.3pt,-1.3pt)$) rectangle ++(2.6pt,2.6pt);
\fill[black!42!white] ($(1.93,0.58)+(-1.3pt,-1.3pt)$) rectangle ++(2.6pt,2.6pt);
\fill[black!42!white] ($(2.01,0.68)+(-1.3pt,-1.3pt)$) rectangle ++(2.6pt,2.6pt);
\fill[black!42!white] ($(1.95,0.62)+(-1.3pt,-1.3pt)$) rectangle ++(2.6pt,2.6pt);
\fill[black!42!white] ($(1.98,0.65)+(-1.3pt,-1.3pt)$) rectangle ++(2.6pt,2.6pt);
\fill[black!42!white] ($(1.97,0.60)+(-1.3pt,-1.3pt)$) rectangle ++(2.6pt,2.6pt);
\fill[black!42!white] ($(1.99,0.64)+(-1.3pt,-1.3pt)$) rectangle ++(2.6pt,2.6pt);
\fill[black!42!white] ($(1.93,0.61)+(-1.3pt,-1.3pt)$) rectangle ++(2.6pt,2.6pt);
\fill[black!42!white] ($(1.93,0.70)+(-1.3pt,-1.3pt)$) rectangle ++(2.6pt,2.6pt);
\fill[black!42!white] ($(1.97,0.70)+(-1.3pt,-1.3pt)$) rectangle ++(2.6pt,2.6pt);
\fill[black!42!white] ($(1.95,0.66)+(-1.3pt,-1.3pt)$) rectangle ++(2.6pt,2.6pt);
\fill[black!42!white] ($(2.12,0.79)+(-1.3pt,-1.3pt)$) rectangle ++(2.6pt,2.6pt);
\fill[black!42!white] ($(2.00,0.68)+(-1.3pt,-1.3pt)$) rectangle ++(2.6pt,2.6pt);
\fill[black!42!white] ($(1.86,0.59)+(-1.3pt,-1.3pt)$) rectangle ++(2.6pt,2.6pt);
\fill[black!42!white] ($(2.02,0.73)+(-1.3pt,-1.3pt)$) rectangle ++(2.6pt,2.6pt);
\fill[black!42!white] ($(1.98,0.63)+(-1.3pt,-1.3pt)$) rectangle ++(2.6pt,2.6pt);
\fill[black!42!white] ($(1.96,0.59)+(-1.3pt,-1.3pt)$) rectangle ++(2.6pt,2.6pt);
\fill[black!42!white] ($(2.02,0.69)+(-1.3pt,-1.3pt)$) rectangle ++(2.6pt,2.6pt);
\fill[black!42!white] ($(2.00,0.60)+(-1.3pt,-1.3pt)$) rectangle ++(2.6pt,2.6pt);
\fill[black!42!white] ($(1.97,0.69)+(-1.3pt,-1.3pt)$) rectangle ++(2.6pt,2.6pt);
\fill[black!42!white] ($(1.94,0.59)+(-1.3pt,-1.3pt)$) rectangle ++(2.6pt,2.6pt);
\fill[black!42!white] ($(1.97,0.59)+(-1.3pt,-1.3pt)$) rectangle ++(2.6pt,2.6pt);
\fill[black!42!white] ($(2.03,0.93)+(-1.3pt,-1.3pt)$) rectangle ++(2.6pt,2.6pt);
\fill[black!50!white] ($(3.10,0.54)+(-1.3pt,-1.3pt)$) rectangle ++(2.6pt,2.6pt);
\fill[black!50!white] ($(3.04,0.51)+(-1.3pt,-1.3pt)$) rectangle ++(2.6pt,2.6pt);
\fill[black!50!white] ($(3.13,0.57)+(-1.3pt,-1.3pt)$) rectangle ++(2.6pt,2.6pt);
\fill[black!50!white] ($(3.11,0.51)+(-1.3pt,-1.3pt)$) rectangle ++(2.6pt,2.6pt);
\fill[black!50!white] ($(3.06,0.51)+(-1.3pt,-1.3pt)$) rectangle ++(2.6pt,2.6pt);
\fill[black!50!white] ($(3.10,0.63)+(-1.3pt,-1.3pt)$) rectangle ++(2.6pt,2.6pt);
\fill[black!50!white] ($(3.04,0.57)+(-1.3pt,-1.3pt)$) rectangle ++(2.6pt,2.6pt);
\fill[black!50!white] ($(3.10,0.51)+(-1.3pt,-1.3pt)$) rectangle ++(2.6pt,2.6pt);
\fill[black!50!white] ($(3.09,0.51)+(-1.3pt,-1.3pt)$) rectangle ++(2.6pt,2.6pt);
\fill[black!50!white] ($(3.09,0.50)+(-1.3pt,-1.3pt)$) rectangle ++(2.6pt,2.6pt);
\fill[black!50!white] ($(3.09,0.50)+(-1.3pt,-1.3pt)$) rectangle ++(2.6pt,2.6pt);
\fill[black!50!white] ($(3.12,0.54)+(-1.3pt,-1.3pt)$) rectangle ++(2.6pt,2.6pt);
\fill[black!50!white] ($(3.09,0.53)+(-1.3pt,-1.3pt)$) rectangle ++(2.6pt,2.6pt);
\fill[black!50!white] ($(3.08,0.53)+(-1.3pt,-1.3pt)$) rectangle ++(2.6pt,2.6pt);
\fill[black!50!white] ($(3.10,0.53)+(-1.3pt,-1.3pt)$) rectangle ++(2.6pt,2.6pt);
\fill[black!50!white] ($(3.11,0.55)+(-1.3pt,-1.3pt)$) rectangle ++(2.6pt,2.6pt);
\fill[black!50!white] ($(3.09,0.52)+(-1.3pt,-1.3pt)$) rectangle ++(2.6pt,2.6pt);
\fill[black!50!white] ($(3.05,0.51)+(-1.3pt,-1.3pt)$) rectangle ++(2.6pt,2.6pt);
\fill[black!50!white] ($(3.09,0.54)+(-1.3pt,-1.3pt)$) rectangle ++(2.6pt,2.6pt);
\fill[black!50!white] ($(3.12,0.58)+(-1.3pt,-1.3pt)$) rectangle ++(2.6pt,2.6pt);
\fill[black!50!white] ($(3.16,0.66)+(-1.3pt,-1.3pt)$) rectangle ++(2.6pt,2.6pt);
\fill[black!50!white] ($(3.08,0.58)+(-1.3pt,-1.3pt)$) rectangle ++(2.6pt,2.6pt);
\fill[black!50!white] ($(3.07,0.51)+(-1.3pt,-1.3pt)$) rectangle ++(2.6pt,2.6pt);
\fill[black!50!white] ($(3.10,0.56)+(-1.3pt,-1.3pt)$) rectangle ++(2.6pt,2.6pt);
\fill[black!50!white] ($(3.04,0.53)+(-1.3pt,-1.3pt)$) rectangle ++(2.6pt,2.6pt);
\fill[black!50!white] ($(3.08,0.51)+(-1.3pt,-1.3pt)$) rectangle ++(2.6pt,2.6pt);
\fill[black!50!white] ($(3.06,0.54)+(-1.3pt,-1.3pt)$) rectangle ++(2.6pt,2.6pt);
\fill[black!50!white] ($(3.02,0.49)+(-1.3pt,-1.3pt)$) rectangle ++(2.6pt,2.6pt);
\fill[black!50!white] ($(3.09,0.58)+(-1.3pt,-1.3pt)$) rectangle ++(2.6pt,2.6pt);
\fill[black!50!white] ($(3.10,0.51)+(-1.3pt,-1.3pt)$) rectangle ++(2.6pt,2.6pt);
\fill[black!50!white] ($(3.08,0.53)+(-1.3pt,-1.3pt)$) rectangle ++(2.6pt,2.6pt);
\fill[black!50!white] ($(3.07,0.65)+(-1.3pt,-1.3pt)$) rectangle ++(2.6pt,2.6pt);
\fill[black!58!white] ($(4.82,0.51)+(-1.3pt,-1.3pt)$) rectangle ++(2.6pt,2.6pt);
\fill[black!58!white] ($(4.79,0.48)+(-1.3pt,-1.3pt)$) rectangle ++(2.6pt,2.6pt);
\fill[black!58!white] ($(4.76,0.55)+(-1.3pt,-1.3pt)$) rectangle ++(2.6pt,2.6pt);
\fill[black!58!white] ($(4.78,0.48)+(-1.3pt,-1.3pt)$) rectangle ++(2.6pt,2.6pt);
\fill[black!58!white] ($(4.77,0.48)+(-1.3pt,-1.3pt)$) rectangle ++(2.6pt,2.6pt);
\fill[black!58!white] ($(4.79,0.57)+(-1.3pt,-1.3pt)$) rectangle ++(2.6pt,2.6pt);
\fill[black!58!white] ($(4.77,0.51)+(-1.3pt,-1.3pt)$) rectangle ++(2.6pt,2.6pt);
\fill[black!58!white] ($(4.83,0.48)+(-1.3pt,-1.3pt)$) rectangle ++(2.6pt,2.6pt);
\fill[black!58!white] ($(4.83,0.48)+(-1.3pt,-1.3pt)$) rectangle ++(2.6pt,2.6pt);
\fill[black!58!white] ($(4.80,0.47)+(-1.3pt,-1.3pt)$) rectangle ++(2.6pt,2.6pt);
\fill[black!58!white] ($(4.76,0.46)+(-1.3pt,-1.3pt)$) rectangle ++(2.6pt,2.6pt);
\fill[black!58!white] ($(4.76,0.47)+(-1.3pt,-1.3pt)$) rectangle ++(2.6pt,2.6pt);
\fill[black!58!white] ($(4.74,0.49)+(-1.3pt,-1.3pt)$) rectangle ++(2.6pt,2.6pt);
\fill[black!58!white] ($(4.73,0.48)+(-1.3pt,-1.3pt)$) rectangle ++(2.6pt,2.6pt);
\fill[black!58!white] ($(4.80,0.49)+(-1.3pt,-1.3pt)$) rectangle ++(2.6pt,2.6pt);
\fill[black!58!white] ($(4.72,0.50)+(-1.3pt,-1.3pt)$) rectangle ++(2.6pt,2.6pt);
\fill[black!58!white] ($(4.74,0.48)+(-1.3pt,-1.3pt)$) rectangle ++(2.6pt,2.6pt);
\fill[black!58!white] ($(4.81,0.48)+(-1.3pt,-1.3pt)$) rectangle ++(2.6pt,2.6pt);
\fill[black!58!white] ($(4.82,0.48)+(-1.3pt,-1.3pt)$) rectangle ++(2.6pt,2.6pt);
\fill[black!58!white] ($(4.86,0.52)+(-1.3pt,-1.3pt)$) rectangle ++(2.6pt,2.6pt);
\fill[black!58!white] ($(4.79,0.54)+(-1.3pt,-1.3pt)$) rectangle ++(2.6pt,2.6pt);
\fill[black!58!white] ($(4.86,0.50)+(-1.3pt,-1.3pt)$) rectangle ++(2.6pt,2.6pt);
\fill[black!58!white] ($(4.78,0.47)+(-1.3pt,-1.3pt)$) rectangle ++(2.6pt,2.6pt);
\fill[black!58!white] ($(4.79,0.51)+(-1.3pt,-1.3pt)$) rectangle ++(2.6pt,2.6pt);
\fill[black!58!white] ($(4.87,0.49)+(-1.3pt,-1.3pt)$) rectangle ++(2.6pt,2.6pt);
\fill[black!58!white] ($(4.83,0.48)+(-1.3pt,-1.3pt)$) rectangle ++(2.6pt,2.6pt);
\fill[black!58!white] ($(4.84,0.47)+(-1.3pt,-1.3pt)$) rectangle ++(2.6pt,2.6pt);
\fill[black!58!white] ($(4.82,0.47)+(-1.3pt,-1.3pt)$) rectangle ++(2.6pt,2.6pt);
\fill[black!58!white] ($(4.91,0.54)+(-1.3pt,-1.3pt)$) rectangle ++(2.6pt,2.6pt);
\fill[black!58!white] ($(4.87,0.48)+(-1.3pt,-1.3pt)$) rectangle ++(2.6pt,2.6pt);
\fill[black!58!white] ($(4.84,0.49)+(-1.3pt,-1.3pt)$) rectangle ++(2.6pt,2.6pt);
\fill[black!58!white] ($(4.85,0.50)+(-1.3pt,-1.3pt)$) rectangle ++(2.6pt,2.6pt);
\fill[black!68!white] ($(7.00,0.49)+(-1.3pt,-1.3pt)$) rectangle ++(2.6pt,2.6pt);
\fill[black!68!white] ($(6.95,0.47)+(-1.3pt,-1.3pt)$) rectangle ++(2.6pt,2.6pt);
\fill[black!68!white] ($(6.97,0.52)+(-1.3pt,-1.3pt)$) rectangle ++(2.6pt,2.6pt);
\fill[black!68!white] ($(7.00,0.47)+(-1.3pt,-1.3pt)$) rectangle ++(2.6pt,2.6pt);
\fill[black!68!white] ($(6.94,0.47)+(-1.3pt,-1.3pt)$) rectangle ++(2.6pt,2.6pt);
\fill[black!68!white] ($(6.97,0.49)+(-1.3pt,-1.3pt)$) rectangle ++(2.6pt,2.6pt);
\fill[black!68!white] ($(6.94,0.46)+(-1.3pt,-1.3pt)$) rectangle ++(2.6pt,2.6pt);
\fill[black!68!white] ($(6.91,0.46)+(-1.3pt,-1.3pt)$) rectangle ++(2.6pt,2.6pt);
\fill[black!68!white] ($(6.90,0.46)+(-1.3pt,-1.3pt)$) rectangle ++(2.6pt,2.6pt);
\fill[black!68!white] ($(6.92,0.46)+(-1.3pt,-1.3pt)$) rectangle ++(2.6pt,2.6pt);
\fill[black!68!white] ($(6.89,0.46)+(-1.3pt,-1.3pt)$) rectangle ++(2.6pt,2.6pt);
\fill[black!68!white] ($(7.02,0.46)+(-1.3pt,-1.3pt)$) rectangle ++(2.6pt,2.6pt);
\fill[black!68!white] ($(6.89,0.46)+(-1.3pt,-1.3pt)$) rectangle ++(2.6pt,2.6pt);
\fill[black!68!white] ($(6.92,0.47)+(-1.3pt,-1.3pt)$) rectangle ++(2.6pt,2.6pt);
\fill[black!68!white] ($(6.93,0.48)+(-1.3pt,-1.3pt)$) rectangle ++(2.6pt,2.6pt);
\fill[black!68!white] ($(6.97,0.47)+(-1.3pt,-1.3pt)$) rectangle ++(2.6pt,2.6pt);
\fill[black!68!white] ($(6.94,0.46)+(-1.3pt,-1.3pt)$) rectangle ++(2.6pt,2.6pt);
\fill[black!68!white] ($(6.95,0.46)+(-1.3pt,-1.3pt)$) rectangle ++(2.6pt,2.6pt);
\fill[black!68!white] ($(7.07,0.46)+(-1.3pt,-1.3pt)$) rectangle ++(2.6pt,2.6pt);
\fill[black!68!white] ($(6.93,0.50)+(-1.3pt,-1.3pt)$) rectangle ++(2.6pt,2.6pt);
\fill[black!68!white] ($(6.92,0.45)+(-1.3pt,-1.3pt)$) rectangle ++(2.6pt,2.6pt);
\fill[black!68!white] ($(6.88,0.47)+(-1.3pt,-1.3pt)$) rectangle ++(2.6pt,2.6pt);
\fill[black!68!white] ($(6.89,0.46)+(-1.3pt,-1.3pt)$) rectangle ++(2.6pt,2.6pt);
\fill[black!68!white] ($(7.10,0.47)+(-1.3pt,-1.3pt)$) rectangle ++(2.6pt,2.6pt);
\fill[black!68!white] ($(6.96,0.46)+(-1.3pt,-1.3pt)$) rectangle ++(2.6pt,2.6pt);
\fill[black!68!white] ($(6.89,0.46)+(-1.3pt,-1.3pt)$) rectangle ++(2.6pt,2.6pt);
\fill[black!68!white] ($(6.87,0.46)+(-1.3pt,-1.3pt)$) rectangle ++(2.6pt,2.6pt);
\fill[black!68!white] ($(6.90,0.46)+(-1.3pt,-1.3pt)$) rectangle ++(2.6pt,2.6pt);
\fill[black!68!white] ($(6.92,0.51)+(-1.3pt,-1.3pt)$) rectangle ++(2.6pt,2.6pt);
\fill[black!68!white] ($(6.91,0.46)+(-1.3pt,-1.3pt)$) rectangle ++(2.6pt,2.6pt);
\fill[black!68!white] ($(6.93,0.48)+(-1.3pt,-1.3pt)$) rectangle ++(2.6pt,2.6pt);
\fill[black!68!white] ($(6.93,0.46)+(-1.3pt,-1.3pt)$) rectangle ++(2.6pt,2.6pt);
\draw[dashed,thick,provednavy] (6.92,0.45) -- (6.91,0.46) -- (6.87,0.46) -- (4.76,0.46) -- (4.76,0.47) -- (4.74,0.48) -- (4.73,0.48) -- (3.02,0.49) -- (1.97,0.57) -- (1.93,0.58) -- (1.92,0.59) -- (1.86,0.59) -- (1.11,0.73) -- (1.09,0.76) -- (0.69,1.12) -- (0.60,1.96) -- (0.57,1.97) -- (0.56,2.86) -- (0.53,3.48) -- (0.48,3.50) -- (0.47,3.57) -- (0.40,4.35);
\filldraw[fill=bytesred,draw=black,thick] ($(6.92,0.45)+(-3.8pt,-3.8pt)$) rectangle ++(7.6pt,7.6pt);
\filldraw[fill=provednavy,draw=black,thick] ($(1.97,0.60)+(-3.2pt,-3.2pt)$) rectangle ++(6.4pt,6.4pt);
\fill[black!10!white] (0.25,-1.15) rectangle ++(7pt,7pt);
\fill[black!34!white] (0.52,-1.15) rectangle ++(7pt,7pt);
\fill[black!68!white] (0.79,-1.15) rectangle ++(7pt,7pt);
\node[anchor=west] at (1.02,-1.08) {darker: larger HTS};
\draw[dashed,thick,provednavy] (4.05,-1.08) -- (4.55,-1.08);
\node[anchor=west] at (4.65,-1.08) {screening front};
\filldraw[fill=provednavy,draw=black,thick] ($(0.25,-1.55)+(-3.2pt,-3.2pt)$) rectangle ++(6.4pt,6.4pt);
\node[anchor=west] at (0.42,-1.55) {PCR (fixed backdrop)};
\filldraw[fill=bytesred,draw=black,thick] ($(3.85,-1.55)+(-3.6pt,-3.6pt)$) rectangle ++(7.2pt,7.2pt);
\node[anchor=west] at (4.02,-1.55) {smallest output (proved)};
\node[anchor=west] at (0.25,-1.95) {grey squares: HTS $\times$ HMU settings, CAM 0, PCR on};
\end{scope}
\end{tikzpicture}
}

\caption{Deep parameter optimisation. 
Sub-figure (a) is a `screening' search over the exposed deep
parameters. 
Numbers in sub-figure (b) refer to  the rows of Table~\ref{tab:fastlz-deep-results}.
Three-letter knob codes for the exposed parameters  are taken from Table~\ref{tab:fastlz-knobs};
Solid squares were extracted and proved. 
The dashed line joins the non-dominated proved points. 
Hollow
amber squares  are tested only. 
Solid blue squares are proved points
and the solid red square is the smallest proved output. 
The grey
squares are other proved combinable settings. }
\label{fig:fastlz-deep-params}
\end{figure*}

As we explained in Section~\ref{sec:deep}, Deep Parameter Optimisation (DPO) finds settings buried inside code, turns
them into adjustable knobs, and searches their values. 
In this section, we apply {\em Provable} Deep Parameter Optimisation (PDPO) to the FastLZ utility.
We started from the
proved combined compressor. 
Small code-decision changes exposed 53 candidate
parameters, from which 7 were ultimately found to be useful as tunable knobs (see Table~\ref{tab:fastlz-knobs}).

The table uses three terms. {\em Combinable} means that the knobs can be
changed together, in every combination in their combined range, while retaining correctness of the round-trip theorem. 
{\em Isolated cases only} means that proof covers
the named separate cases, not the whole range and not combinations with
the combinable knobs. 
{\em Tested only} means that screened settings
passed tests, but turning the knob is not covered by our proof repair\footnote{Absence of proof is not proof of absence. These results are tested thoroughly, but that is no substitute for formal proof. 
We gave 10 agents (one coordinator and 9 subagents) an overnight `sprint' (10 hours) to find proof repairs. 
The results we report here are based on that single 10-agent overnight sprint. 
If we gave them longer they may have proved the remaining Pareto optimal settings.
We only intend these results as proof of concept. 
We report them here to demonstrate the possibilities, rather than to make claims about specific advances in compression technology (which are relatively modest in this case anyway). 
Indeed, we believe our results demonstrate that with very limited resources, the reader will be able to produce much better results than these, and so we offer them merely to give colour and texture to the future research directions we set out in this paper.}, 
so any optimisation based on them would be 
a case of DPO not PDPO.

We give each exposed knob a three-letter acronym to define it.
In the search reported here, HTS, HMU and CAM are the combinable knobs\footnote{More specifically, our agents were able to 
prove a round-trip theorem, under the stated preconditions, for the internal level-2 compressor represented in Lean using CompCert's abstract syntax. Hash-table size, hash multiplier and candidate margin are (extracted) parameters to this Lean representation. 
The theorem therefore covers all 584,115,552,256 combinations of their stated values in the model. 
We further machine-checked that the internal level-2 function extracted from generated C matches the corresponding Lean instance at selected settings, including the endpoints of each parameter's range. 
Establishing that correspondence for {\em every} setting would remain an open obligation, 
If there were concerns that the model may not be accurate and thereby have model gaps or the fidelity of the translation may not be accurate.
Fortunately, in the case of parameter extractions like these, the extracted parameters are often very small, simple expressions. 
While that does not {\em guarantee} there are no gaps, 
it does minimize their likelihood relative to more complex model-level transformations.}. 
Under a fixed baseline, with
Level~2 fixed, PCR on, LZM off and EBI off, they define
a search space of approximately 584 billion values ($8 \times 4{,}294{,}967{,}296 \times 17 = 584{,}115{,}552{,}256$), 
all of which are proved correct at the model level, once and for all, by a single upfront proof that can be completed before any search takes place.\footnote{Rather than translating each of the 584 billion C source files separately, we wrote the compressor once in the abstract syntax on which CompCert's C semantics operates, with the hash-table size, hash multiplier and candidate margin left as variables, and proved the round-trip theorem for every value of those variables in range. The source files we compile and measure are produced by a script that writes the chosen values into the C text. That each such file translates to exactly this parameterised program, with the same values substituted, has been machine-checked for individual settings, including the extreme values of each knob, but is not itself proved for all 584 billion settings.}

This is the significant advantage of PDPO; a single upfront proof establishes the correctness of the entire search space, which could be enormous. 
This allows any subsequent search for optimal parameter tuning to proceed with great confidence, modulo the need for testing to cover the gaps mentioned in Section~\ref{sec:gaps}.

We searched the exposed parameter space in stages. Mutation sensitivity
screening first reduced the candidate parameters to a small set of sensitive
knobs. Factorial composition then combined the promising families,
nearby-variant neighbourhood search explored values around the resulting
solutions, and finalists were retained as a Pareto archive over bytes, time
and memory, before exhaustive confirmation. Of course, we could have used
{\em any} of the many search techniques traditionally associated with Search
Based Software Engineering (SBSE)~\cite{mhetal:sbse-tutorial}. This is the
beauty of DPO: it transforms a program into one highly amenable to search.
PDPO takes this a significant step further, by producing a search space in
which every setting is proved correct upfront, whichever search algorithm
then explores it.

\begin{table*}[!tp]
\centering
\caption{The seven FastLZ knobs. The proof status is a claim about turning
the knob in this family.}
\label{tab:fastlz-knobs}
\scriptsize
\setlength{\tabcolsep}{3pt}
\renewcommand{\arraystretch}{1.2}
\resizebox{\textwidth}{!}{%
\begin{tabular}{@{}>{\raggedright\arraybackslash}p{2.55cm} >{\raggedright\arraybackslash}p{4.25cm} >{\raggedright\arraybackslash}p{2.65cm} >{\raggedright\arraybackslash}p{4.35cm} >{\raggedright\arraybackslash}p{2.05cm}@{}}
\toprule
\textbf{Knob} & \textbf{What it controls} & \textbf{Values} & \textbf{Excluded from the proved search} & \textbf{Proof status} \\
\midrule
Hash-table size (HTS) & Slots in each hash table. More slots reduce overwriting, at higher initialisation and stack cost & 512 to 65,536 slots, powers of two & None by proof. Values above 16,384 slots exceed the 256~KiB two-table budget & Combinable \\
\midrule[0.25pt]
Hash multiplier (HMU) & Number mixed with three input bytes to choose a slot & Any  unsigned 32-bit number & None. The stock multiplier is one value in the range & Combinable \\
\midrule[0.25pt]
Candidate margin (CAM) & Previous match must be at least margin+1 bytes longer than the current candidate to replace it & 0 to 16 bytes & None by proof. Margins above 0 were measured at hash log 9 to 15, and margin 0 was smallest in all 56 tested groups & Combinable \\
\midrule[0.25pt]
Dispatcher threshold (DTH) & Input size where auto switches from level~1 to level~2 & 0 to 2,147,483,647 bytes & Only 4,096 and 8,192 bytes at the stated settings are proved. All other values, and using this knob with changed combinable knobs, are excluded. The combinable proof covers level~2 only, while this knob chooses between levels~1 and~2 & Isolated cases only \\
\midrule[0.25pt]
Previous-candidate rescue (PCR) & Try the previous slot position when the latest fails the three-byte check, and switch to a longer previous candidate after successful extension & Off or on & Off with combinable settings. On is a fixed condition of the combinable search; the separate proof is at stock constants & Isolated cases only \\
\midrule[0.25pt]
Lazy margin (LZM) & Gain needed before deferring to a match one byte later & 0 to 64 bytes in the generator & The whole knob. A fixed lazy-margin-2 program was proved separately; the lazy-8 proof snapshot was not preserved & Tested only \\
\midrule[0.25pt]
Extra boundary insertion (EBI) & Also insert match start plus two into the hash table & Off or on & The whole knob in this family & Tested only \\
\bottomrule
\end{tabular}
}
\end{table*}

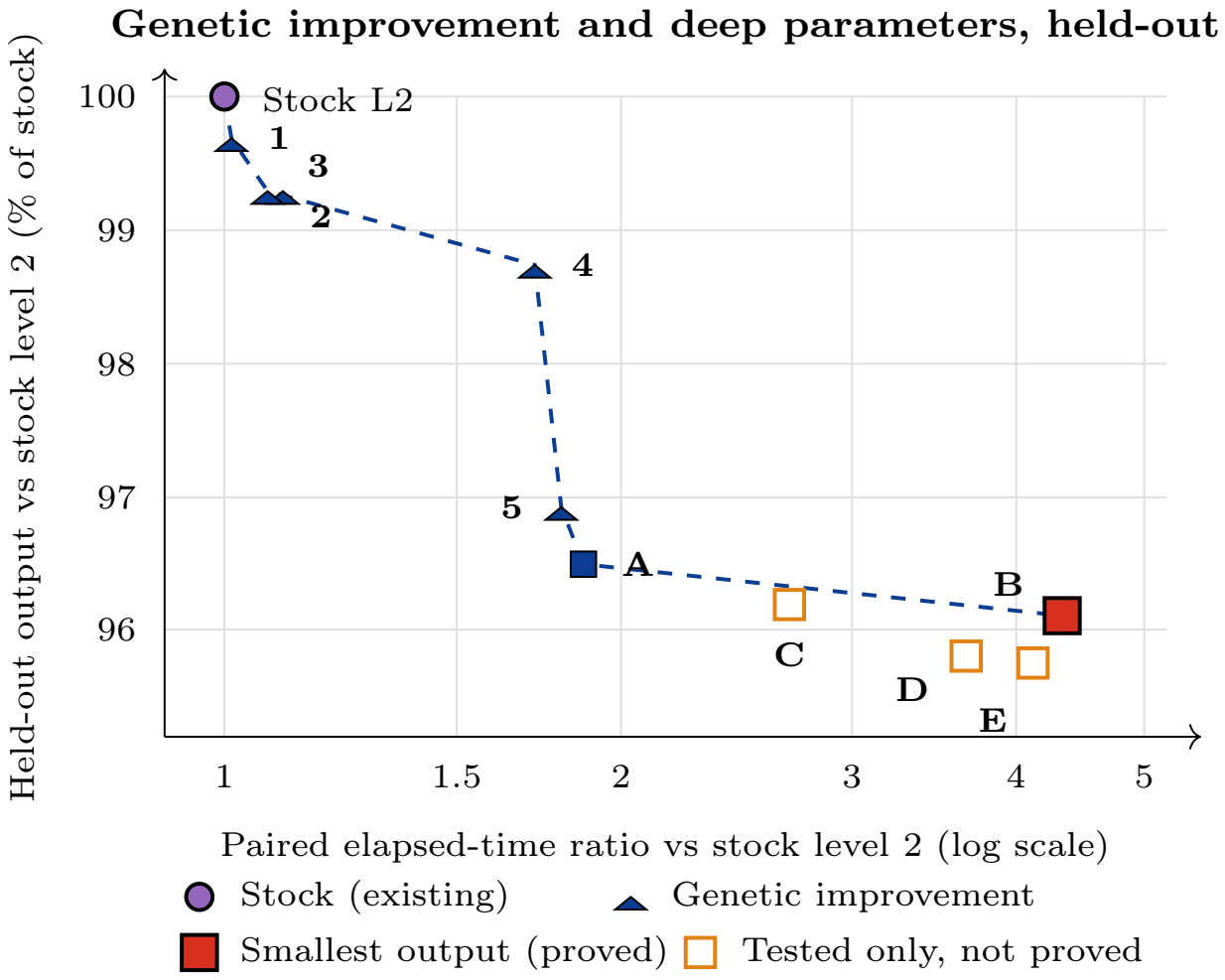
\begin{figure}[t]
\centering
\definecolor{existingblue}{RGB}{141,169,196}
\definecolor{stockpurple}{RGB}{148,103,189}
\definecolor{provednavy}{RGB}{11,61,145}
\definecolor{bytesred}{RGB}{215,48,31}
\definecolor{testamber}{RGB}{224,130,20}
\resizebox{0.5\textwidth}{!}{
\begin{tikzpicture}[font=\scriptsize]
\begin{scope}[xshift=0.0cm]
\node[font=\footnotesize\bfseries] at (3.60,5.10) {Genetic improvement and deep parameters, held-out};
\draw[gray!25] (0.43,4.60) -- (0.43,0.00);\node[below] at (0.43,-0.08) {1};
\draw[gray!25] (2.10,4.60) -- (2.10,0.00);\node[below] at (2.10,-0.08) {1.5};
\draw[gray!25] (3.28,4.60) -- (3.28,0.00);\node[below] at (3.28,-0.08) {2};
\draw[gray!25] (4.94,4.60) -- (4.94,0.00);\node[below] at (4.94,-0.08) {3};
\draw[gray!25] (6.12,4.60) -- (6.12,0.00);\node[below] at (6.12,-0.08) {4};
\draw[gray!25] (7.04,4.60) -- (7.04,0.00);\node[below] at (7.04,-0.08) {5};
\draw[gray!25] (0,4.60) -- (7.2,4.60);\node[left] at (-0.08,4.60) {100};
\draw[gray!25] (0,3.64) -- (7.2,3.64);\node[left] at (-0.08,3.64) {99};
\draw[gray!25] (0,2.68) -- (7.2,2.68);\node[left] at (-0.08,2.68) {98};
\draw[gray!25] (0,1.72) -- (7.2,1.72);\node[left] at (-0.08,1.72) {97};
\draw[gray!25] (0,0.77) -- (7.2,0.77);\node[left] at (-0.08,0.77) {96};
\draw[->] (0,0) -- (7.45,0);\draw[->] (0,0) -- (0,4.80);
\node[below] at (3.60,-0.55) {Paired elapsed-time ratio vs stock level 2 (log scale)};
\node[rotate=90] at (-1.0,2.30) {Held-out output vs stock level 2 (\% of stock)};
\draw[dashed,thick,provednavy] (0.43,4.60) -- (0.48,4.30) -- (0.74,3.92) -- (2.66,3.39) -- (2.85,1.65) -- (3.01,1.24) -- (6.45,0.87);
\filldraw[fill=stockpurple,draw=black,thick] (0.43,4.60) circle (2.7pt);
\node[anchor=west] at (0.58,4.58) {Stock L2};
\filldraw[fill=provednavy,draw=black,line width=0.4pt] (0.48,4.30) -- ++(-3.2pt,-2.6pt) -- ++(6.4pt,0pt) -- cycle;
\node[anchor=west,font=\scriptsize\bfseries] at (0.62,4.30) {1};
\filldraw[fill=provednavy,draw=black,line width=0.4pt] (0.85,3.92) -- ++(-3.2pt,-2.6pt) -- ++(6.4pt,0pt) -- cycle;
\node[anchor=west,font=\scriptsize\bfseries] at (0.92,3.74) {2};
\filldraw[fill=provednavy,draw=black,line width=0.4pt] (0.74,3.92) -- ++(-3.2pt,-2.6pt) -- ++(6.4pt,0pt) -- cycle;
\node[anchor=west,font=\scriptsize\bfseries] at (0.90,4.10) {3};
\filldraw[fill=provednavy,draw=black,line width=0.4pt] (2.66,3.39) -- ++(-3.2pt,-2.6pt) -- ++(6.4pt,0pt) -- cycle;
\node[anchor=west,font=\scriptsize\bfseries] at (2.80,3.39) {4};
\filldraw[fill=provednavy,draw=black,line width=0.4pt] (2.85,1.65) -- ++(-3.2pt,-2.6pt) -- ++(6.4pt,0pt) -- cycle;
\node[anchor=east,font=\scriptsize\bfseries] at (2.70,1.65) {5};
\filldraw[fill=provednavy,draw=black,line width=0.4pt] ($(3.01,1.24)+(-2.6pt,-2.6pt)$) rectangle ++(5.2pt,5.2pt);
\node[anchor=west,font=\scriptsize\bfseries] at (3.16,1.24) {A};
\filldraw[fill=white,draw=testamber,thick] ($(4.49,0.95)+(-3pt,-3pt)$) rectangle ++(6pt,6pt);
\node[anchor=north,font=\scriptsize\bfseries] at (4.49,0.80) {C};
\filldraw[fill=white,draw=testamber,thick] ($(5.76,0.58)+(-3pt,-3pt)$) rectangle ++(6pt,6pt);
\node[anchor=east,font=\scriptsize\bfseries] at (5.62,0.34) {D};
\filldraw[fill=bytesred,draw=black,thick] ($(6.45,0.87)+(-3.6pt,-3.6pt)$) rectangle ++(7.2pt,7.2pt);
\node[anchor=east,font=\scriptsize\bfseries] at (6.30,1.10) {B};
\filldraw[fill=white,draw=testamber,thick] ($(6.24,0.53)+(-3pt,-3pt)$) rectangle ++(6pt,6pt);
\node[anchor=east,font=\scriptsize\bfseries] at (6.18,0.12) {E};
\filldraw[fill=stockpurple,draw=black,thick] (0.25,-1.15) circle (2.7pt);
\node[anchor=west] at (0.42,-1.15) {Stock (existing)};
\filldraw[fill=provednavy,draw=black,line width=0.4pt] (3.35,-1.15) -- ++(-3.2pt,-2.6pt) -- ++(6.4pt,0pt) -- cycle;
\node[anchor=west] at (3.52,-1.15) {Genetic improvement};
\filldraw[fill=bytesred,draw=black,thick] ($(0.25,-1.55)+(-3.6pt,-3.6pt)$) rectangle ++(7.2pt,7.2pt);
\node[anchor=west] at (0.42,-1.55) {Smallest output (proved)};
\filldraw[fill=white,draw=testamber,thick] ($(3.85,-1.55)+(-3pt,-3pt)$) rectangle ++(6pt,6pt);
\node[anchor=west] at (4.02,-1.55) {Tested only, not proved};
\end{scope}
\end{tikzpicture}}
\caption{Genetic improvement and deep parameter optimisation together.
Numbers refer to the rows of genetic improvements in Table~\ref{tab:fastlz-ppgi}. 
Letters refer to deep parameter choices: 
A is PCR, B is the smallest proved deep point, and C, D and
E are the tested-only budget, hash-15 and three-candidate combined choices. 
Lower
and further left is better, and both axes are cut to show the
differences. 
Hollow amber squares are tested
only, not proved. 
The purple circle is the unmodified FastLZ outcome. 
Triangles are genetic improvement,
and squares are deep parameter choices.}
\label{fig:fastlz-combined}
\end{figure}

A fresh corpus of 2,600 separate files with no
overlap with the training or evaluation sets was used to evaluate the deep parameters' impact on compression ratio and execution time. 
It checks that the gains were not an artefact of selecting on
the held-out files. 
Figure~\ref{fig:fastlz-deep-params}
separates that screening search from the held-out evaluation, and
Table~\ref{tab:fastlz-deep-results} gives the byte, time, memory and
guarantee for each selected setting. 
The red point gives the smallest proved output at the highest time and
memory cost.\footnote{The theorem for this setting's public entry points, which the measurements call, additionally assumes that the input and output buffers are separate allocations, rather than two non-overlapping parts of one allocation.}
The
hollow squares yield even better compression, but they are tested only and are not (yet) proved. 
Finally, Figure~\ref{fig:fastlz-combined} depicts the genetic-improvement and deep
parameter results together on a single front, so that the results for each  technique can be compared.

\begin{table*}[!tp]
\centering
\caption{Deep-parameter results. The best proved setting (row 5) yields 4.2\% additional compression over stock.}
\label{tab:fastlz-deep-results}
\scriptsize
\setlength{\tabcolsep}{3pt}
\renewcommand{\arraystretch}{1.2}
\resizebox{\textwidth}{!}{%
\begin{tabular}{@{}>{\raggedright\arraybackslash}p{0.55cm} >{\raggedright\arraybackslash}p{3.00cm} >{\raggedright\arraybackslash}p{1.70cm} >{\raggedright\arraybackslash}p{2.70cm} >{\raggedright\arraybackslash}p{2.10cm} >{\raggedright\arraybackslash}p{2.70cm} >{\raggedright\arraybackslash}p{1.30cm} >{\raggedright\arraybackslash}p{2.20cm}@{}}
\toprule
\textbf{No.} & \textbf{Setting} & \textbf{Entry point} & \textbf{Held-out bytes} & \textbf{Fresh corpus} & \textbf{Time cost} & \textbf{Memory} & \textbf{Guarantee} \\
\midrule
1 & Stock (original baseline) & Auto (65,536) & 84,335,237, reference & Reference where stated & 1.00, reference & 64~KiB & Original proved program \\
\midrule[0.25pt]
2 & Combined base (GI, Table~\ref{tab:fastlz-ppgi}) & Auto (65,536) & 83,696,282, -0.76\% & Reference for fresh rows & 1.083 vs stock auto & 64~KiB & Proved program \\
\midrule[0.25pt]
3 & PCR(on) & Level~2 always & 81,124,039, -3.8\%; -2.8\% vs combined level~2 & --- & 1.692 vs combined level~2 & 128~KiB & Proved program; point under the fixed backdrop \\
\midrule[0.25pt]
4 & PCR(on) + DTH(4,096) & Auto (4,096) & 81,176,726, -3.8\%; -3.0\% vs combined auto & --- & 1.708 vs combined auto & 128~KiB & DTH certificate \\
\midrule[0.25pt]
5 & PCR(on) + HTS(65,536)+ HMU(3,530,916,271) & Level~2 always & 80,804,559, -4.2\%; -0.39\% vs PCR & --- & 3.912 vs combined, subset; 2.26 vs PCR, full split (summed-median total) & About 1~MiB & Proved exact program, and a combinable-settings point \\
\midrule[0.25pt]
6 & PCR(on) + HTS(32,768)+ LZM(8)+ STR(4)+ DTH(8,192) (T) & Auto (8,192) & 80,582,451, -4.5\%; -3.7\% vs combined auto & -4.5\% vs combined auto & 3.434 vs combined auto & 512~KiB & \textbf{Not proved} as one program \\
\midrule[0.25pt]
7 & PCR(on) + THC(on)+ HTS(32,768)+ LZM(8)+ STR(4)+ DTH(8,192) (T) & Auto (8,192) & 80,508,191, -4.5\%; -3.8\% vs combined auto & -4.6\% vs combined auto & 3.895 vs combined auto & 768~KiB & \textbf{Not proved} as one program \\
\bottomrule
\end{tabular}
}
\end{table*}

\subsection{Theorem Coverage for the Round-Trip Theorem}
\label{sec:poc-theorem-coverage}

We found that it was possible to delete  156 of the 402 code lines in the nine function definitions of a
pinned SafeC snapshot of the version 0.5.0 C source, without compromising the round-trip theorem. 
This snapshot is distinct from the SafeC code used for the measured results above; the slice is derived from it alone. 
These are 39\% of those 402 code lines. 
The deleted lines
implemented hash-table match finding, run detection, distance and length
calculations, and match encoding. 
All of that logical machinery is associated with computing smaller
output, rather than with the functionality itself.
Although, in common with many systems, the functionality and the operational characteristics are tightly bound together within the code, using theorem coverage we can disentangle them.

As expected, the use of slicing helps us to  understand the {\em amount} of code relevant to the theorem we prove. 
However, it is also interesting to see how it also has a {\em qualitative} aspect. 
That is, it identifies the code that is irrelevant, which is also {\em precisely} the code that is concerned with how fast and how much data is compressed rather than functional correctness.
This is  the flexibility we want the round-trip theorem to give us to allow us to expose parameters and tune them, and to do mutations which will improve operational characteristics.
Therefore, another way of thinking of theorem coverage is as a process that helps us to identify the parts of the code
we can manipulate in order to improve operational characteristics.

Notice that the lines we delete in the proof-preserving slice were  {\em covered} by tests, so test coverage cannot help us to understand which lines of code are relevant to the behaviour of interest. 
These lines are deleted when considering relevance to the proof because they have no {\em semantic} bearing on the behaviour the proof describes. 
This does not mean they are not {\em executed} of course nor, more importantly, that there is no dependence chain between them and the code that denotes this behaviour. 

This is the essential difference between structural coverage (as used in testing), dependence coverage (as used in traditional dependence analysis~\cite{aho:dragon}), and theorem coverage. 
That is, two statements $p$ and $q$  can be executed, {\em and} there can be a definition-use  chain~\cite{aho:dragon} from $p$ to $q$, yet, $p$ may have no semantic bearing on the outcome of interest at $q$. 
In this way, theorem coverage gives us a powerful new technique to understand the {\em fundamental} properties of software systems and which parts of the code contribute to  {\em meaning}.

The connection between theorems and code provides a rich seam of future research. 
The results presented here on proof-preserving slicing merely scratch the surface.
For example, suppose we have many theorems, arranged in a hierarchy from coarse properties down to fine-grained conjuncts. Now  every region of the code acquires a {\em semantic}  profile: the set of (parts of) theorems to which it is irrelevant. Code that  resides in every slice is an approximation to `the semantic core'.

By  choosing how fine a  granularity we consider, we can choose the resolution of this mapping between the structure of the program (statements, branches and methods), and the semantics we care about (sub-theorems). 
We can then explore which code is irrelevant to which meaning, and what does the irrelevance pattern itself tell us about how the program is put together.
In a world where developers no longer read code in detail, 
this semantic mapping (or something like it), 
might just prove to be the level of abstraction that helps us to understand the relationship between semantics and code components.

Once again, testing and verification are tightly bound in the practical deployment of such an approach. For example, it would be grossly inefficient to try deleting each line and then checking  which theorems still hold. 
Rather, one would use testing (starting with small test suites and moving up to larger ones) to check deletions first.
Testing can efficiently weed out those proposed deletions that clearly break a test, much faster than we can check for a theorem. 
We then use proof to focus only on those that appear deletable even with respect to a large suite of tests.

\subsection{Red-Team Check of These Results}
\label{sec:poc-redteam}

An independent `red team' of AI agents was deployed to audit the genetic improvement and
deep parameter results using a `falsification' stance.
That is, they were tasked with treating prior reports
as {\em claims} rather than {\em evidence} and checking the theorems and builds, corpus and timing data, and claimed numbers.
Throughout this work, the agents were directed to adopt an
adversarial reading of all results, to flush out issues.

The core proofs and main measurements
survived this red team process. 
However, some of the (now removed or reworded) initial  claims went beyond the evidence: 
claims for Pareto optimality should be read in the context of the evaluation sets, 
deep parameters need their baseline settings to be explicit, 
some timing and exact totals needed
bucketing to cater for empirical experiment noise.

%% file: sections/conclusion.tex
\section{Conclusion}
\label{sec:conclusion}

In this paper we argued that, after its long confinement to toy programs and specialist applications since its inception in the late 1960s, program proof will now rapidly become prevalent.
Software engineers need to swiftly adapt, and 
to recognize the change in seasons: 
the six-decade-long verification winter is rapidly coming to an end.

No paper, this one included, can do full justice to the opportunities that lie immediately within our reach, nor the many more that will accrue as a result of prevalent proof.
Nevertheless, we have attempted to  cover a wide range of previous software engineering techniques that relied upon test faithfulness,
showing how they can  become so much stronger when relying upon proof instead of merely testing.
This was not previously possible, because proof was simply too immature and unscalable.

We are very excited by the opportunities to combine testing and proof-based verification in new ways.
These hybrid approaches can now, finally,  draw on the separate 
strengths of testing and of proof.
We outlined the theoretical and practical connections between the kinds of  bugs that can be revealed and those that can be excluded, using combinations of these  two techniques.

Although the techniques are individually widely known, they have been developed by largely independent communities that seldom communicate with one another let alone collaborate.
The result of this lack of scientific interchange is that tools currently operate in silos, without exploiting these theoretical and practical connections.
We hope this paper goes some way towards overcoming this.